%% file: bgt-poly-approx.tex
	\documentclass[
		paper=a4,11pt,american,pagesize,%
		abstract=true,headinclude=true,headlines=0,footinclude=true,footlines=-5,twoside=semi,%
		DIV=12,%
	]{scrartcl}
	\def\docclass{koma}
	\def\version{arxiv}
	\def\draftmode{false} %
\usepackage[utf8]{inputenc}
\input{preamble}

\usepackage{hyperref}
\usepackage{bookmark}
\newcommand\papertitle{Better Perpetual Scheduling}
\newcommand\papersubtitle{5/4-Approximate Bamboo Garden Trimming and 15/4-Approximate Polyamorous Scheduling}

\hypersetup{
	pdftitle={\papertitle: \papersubtitle},
	pdfauthor={Pinwheelhouse Group, Sebastian Wild},
}

\usepackage{longtable}
\newcommand\airy{\small\renewcommand\arraystretch{1.22}} %

\providecommand\thmemph[1]{\emph{#1}}
\ifcsname definition\endcsname\else \newtheorem{definition}{Definition}\fi
\ifcsname example\endcsname\else \newtheorem{example}{Example}\fi

\newcommand\proofend{\hfill\raisebox{-.25ex}{$\Box$}}

\newcommand\OPT{\mathrm{OPT}}
\newcommand\Gs{G^{*}}                       %
\newcommand\Dmax{D_{\max}}                 %
\DeclareMathOperator\capa{cap}              %
\DeclareMathOperator\idle{idle}
\newcommand\rx[1]{\bigl\lfloor\tfrac54#1\bigr\rfloor}
\newcommand\none{\bot}                      %
\newcommand\free{\mathsf{free}}             %
\newcommand\old{\mathsf{old}}
\newcommand\cC{\mathcal{C}}
\newcommand\cs{c^{*}}                       %
\newcommand\Lo{\Theta}
\newcommand\dd{\,\mathrm{d}}
\newcommand\lean[1]{\texttt{#1}}
\newcommand\YB{Yuriy Biktairov}

\newcommand\repourl{\url{https://gitlab.uni-marburg.de/wilds/perpetual-scheduling-approx}}

\DeclareUnicodeCharacter{2115}{\ensuremath{\mathbb N}}
\DeclareUnicodeCharacter{211A}{\ensuremath{\mathbb Q}}
\DeclareUnicodeCharacter{211D}{\ensuremath{\mathbb R}}
\DeclareUnicodeCharacter{2124}{\ensuremath{\mathbb Z}}
\DeclareUnicodeCharacter{2192}{\ensuremath{\to}}
\DeclareUnicodeCharacter{2194}{\ensuremath{\leftrightarrow}}
\DeclareUnicodeCharacter{2200}{\ensuremath{\forall}}
\DeclareUnicodeCharacter{2203}{\ensuremath{\exists}}
\DeclareUnicodeCharacter{2208}{\ensuremath{\in}}
\DeclareUnicodeCharacter{2211}{\ensuremath{\sum}}
\DeclareUnicodeCharacter{2227}{\ensuremath{\wedge}}
\DeclareUnicodeCharacter{2228}{\ensuremath{\vee}}
\DeclareUnicodeCharacter{2260}{\ensuremath{\ne}}
\DeclareUnicodeCharacter{2264}{\ensuremath{\le}}
\DeclareUnicodeCharacter{03B9}{\ensuremath{\iota}}
\DeclareUnicodeCharacter{039B}{\ensuremath{\mathrm{\Lambda}}}

\ifacm{
		\title[\papertitle]{\papertitle: \papersubtitle}
}{}
\ifspringerjournal{
	\title[\papertitle]{\papertitle: \papersubtitle}
}{
	\title{\papertitle:\\[.25ex]
		\papersubtitle}
	\shorttitle{\papertitle} %
}

\newcommand\groupnote{The members of the group who want to be listed as authors will be named in a later version of this paper.}
\newif\ifnamedbyline \namedbylinetrue
\iflipics{
	\author{Pinwheelhouse Group}{(members to be named in a later version)}{}{}{}
	\author{Sebastian Wild}{University of Marburg, Germany}{wild@informatik.uni-marburg.de}{https://orcid.org/0000-0002-6061-9177}{}

	\authorrunning{Pinwheelhouse Group and S. Wild}
	\Copyright{Pinwheelhouse Group and Sebastian Wild}

}{}

\ifacm{
	\author{Pinwheelhouse Group}
	\authornote{\groupnote}
	\affiliation{\country{Germany}}
	\author{Sebastian Wild}
	\orcid{0000-0002-6061-9177} %
	\affiliation{%
		\institution{University of Marburg}
		\city{Marburg}
		\country{Germany}
	}
	\email{wild@informatik.uni-marburg.de}

	\setcopyright{rightsretained} %
	\copyrightyear{2022}
	\acmYear{2022}
	\acmDOI{XXXXXXX.XXXXXXX}

	\acmJournal{JACM}



}{}
\ifspringerjournal{

	\author[1]{\sur{Pinwheelhouse Group}}
	\author*[1]{\fnm{Sebastian} \sur{Wild}}\email{wild@informatik.uni-marburg.de}

	\affil*[1]{\orgname{University of Marburg}, \orgaddress{\city{Marburg}, \country{Germany}}}
}{}
\iflncs{
	\author{%
		Pinwheelhouse Group
		\and
		Sebastian Wild%
		\inst{1}%
		\orcidID{0000-0002-6061-9177}%
	}
	\authorrunning{Pinwheelhouse Group and S. Wild}
	\institute{%
		University of Marburg, Germany
		\email{wild@informatik.uni-marburg.de}
	}
	
}{}
\ifthenelse{\NOT \equal{\docclass}{lipics} \AND \NOT \equal{\docclass}{acm} \AND \NOT \equal{\docclass}{springer-journal} \AND \NOT \equal{\docclass}{lncs} }{
	\newcommand\email[1]{\texttt{#1}}
	\newcommand\group{%
		Pinwheelhouse Group%
			\footnote{\groupnote}%
	}
	\newcommand\contact{%
		Sebastian Wild%
			\footnote{%
				University of Marburg, Germany,
				\email{wild\,@\,informatik.uni-marburg.de} (contact for this paper)%
			}%
	}
	\author{%
		\ifnamedbyline
			\contact, for the \group
		\else
			\group
			\and
			\contact
		\fi
	}
	
	\ifarxiv{%
		\date{\small December 31, 2026}%
	}{%
		\date{\small\today}%
	}
}{}

\ifsiam{
	\ifsubmission{\date{}}{}

	\fancyfoot[R]{\scriptsize{Copyright \textcopyright\ 20XX\\
	Copyright for this paper is retained by authors}}

	\ifsubmission{}{\setcounter{page}{1}}
	\let\oldabstract\abstract\let\oldendabstract\endabstract
	\renewenvironment{abstract}{%
		\noindent\begin{minipage}{\linewidth}%
		\small\setlength{\baselineskip}{9pt}\oldabstract%
	}{%
		\oldendabstract\end{minipage}%
	}
}{}

\begin{document}

\ifacm{}{\maketitle} %

\begin{abstract}
	We give a polynomial-time $\frac54$-approximation algorithm for Bamboo Garden Trimming and a polynomial-time $\frac{15}4$-approximation for Polyamorous Scheduling, its generalization from stars to arbitrary multigraphs.
	The second algorithm is greedy, and its schedules have heat at most $\frac{15}4\,\Gs$, where $\Gs$ is the largest sum of growth rates at a vertex.
	In the decision version, every instance of local density at most $\frac4{15}\approx0.267$ is feasible, and, by a computer-assisted proof, every instance of local density at most $0.2796$.
	Both approximation guarantees and the bound $\frac4{15}$ are formally verified in Lean.
\end{abstract}

\ifacm{%
	\maketitle%
}{}

	\bigskip
	\setcounter{tocdepth}{2}
	\ifkoma{%
		\RedeclareSectionCommand[tocnumwidth=1.9em]{section}
		\RedeclareSectionCommand[tocindent=1.9em,tocnumwidth=2.6em]{subsection}
	}{}
	\noindent\plaincenter{\fbox{\resizebox{.9\linewidth}!{\begin{minipage}{1.8\linewidth}
		\sffamily\setlength\columnsep{5em}%
		\begin{multicols}{3}
		\tableofcontents
		\end{multicols}
	\end{minipage}}}}

\input{introduction}
\input{related-work}

\part{Bamboo Garden Trimming}\label{part:bgt}
\input{bamboo-garden}

\part{Poly Scheduling}\label{part:poly}
\input{poly-scheduling}

	\myacknowledgements
\bibliography{references}

\clearpage
\appendix
\ifkoma{\addpart{Appendix}}{}

\input{appendix}

\end{document}

%% file: preamble.tex
\makeatletter

\usepackage{xifthen}

\newcommand\iflipics[2]{\ifthenelse{\equal{\docclass}{lipics}}{#1}{#2}}
\newcommand\ifkoma[2]{\ifthenelse{\equal{\docclass}{koma}}{#1}{#2}}
\newcommand\ifieee[2]{\ifthenelse{\equal{\docclass}{ieee}}{#1}{#2}}
\newcommand\ifsiam[2]{\ifthenelse{\equal{\docclass}{siam}}{#1}{#2}}
\newcommand\ifsiamsingle[2]{\ifthenelse{\equal{\docclass}{siam-single}}{#1}{#2}}
\newcommand\ifmysiam[2]{\ifthenelse{\equal{\docclass}{my-siam}}{#1}{#2}}
\newcommand\ifacm[2]{\ifthenelse{\equal{\docclass}{acm}}{#1}{#2}}
\newcommand\ifdcc[2]{\ifthenelse{\equal{\docclass}{dcc}}{#1}{#2}}
\newcommand\ifspringerjournal[2]{\ifthenelse{\equal{\docclass}{springer-journal}}{#1}{#2}}
\newcommand\iflncs[2]{\ifthenelse{\equal{\docclass}{lncs}}{#1}{#2}}
\ifthenelse{ \equal{\docclass}{lipics} \OR \equal{\docclass}{koma} \OR \equal{\docclass}{ieee} \OR \equal{\docclass}{siam} \OR \equal{\docclass}{my-siam} \OR \equal{\docclass}{acm} \OR \equal{\docclass}{dcc} \OR \equal{\docclass}{springer-journal} \OR \equal{\docclass}{lncs} }{
	\PackageInfo{paper}{Building paper with docclass = \docclass} %
}{
	\PackageWarning{paper}{docclass = "\docclass", but must be one of "lipics", "koma", "ieee", "siam", "siam-single", "my-siam", "acm", "dcc", "springer-journal", "lncs"}
}

\newcommand\ifmanuscript[2]{\ifthenelse{\equal{\version}{manuscript}}{#1}{#2}}
\newcommand\ifarxiv[2]{\ifthenelse{\equal{\version}{arxiv}}{#1}{#2}}
\newcommand\ifsubmission[2]{\ifthenelse{\equal{\version}{submission}}{#1}{#2}}
\newcommand\ifproceedings[2]{\ifthenelse{\equal{\version}{proceedings}}{#1}{#2}}
\ifthenelse{ 
	\equal{\version}{manuscript} 
	\OR \equal{\version}{arxiv} 
	\OR \equal{\version}{submission} 
	\OR \equal{\version}{proceedings} 
}{
	\PackageInfo{paper}{Building paper version = \version} %
}{
	\PackageWarning{paper}{version = "\version", but must be one of "manuscript", "arxiv", "submission", "proceedings"}
}

\newcommand\ifdraft[2]{\ifthenelse{\equal{\draftmode}{true}}{#1}{#2}}
\ifthenelse{ \equal{\draftmode}{true} \OR \equal{\draftmode}{false} }{
	\PackageInfo{paper}{Building paper with draftmode = \draftmode} %
}{
	\PackageWarning{paper}{draftmode = "\draftmode", but must be "true" or "false"}
}

\usepackage[T1]{fontenc}
\ifsiam{
	\usepackage{lmodern}
	\usepackage{slantsc}
}{}
\ifsiamsingle{
	\usepackage{lmodern}
	\usepackage{slantsc}
}{}
\ifmysiam{
	\usepackage{lmodern}
	\usepackage{slantsc}
}{}
\ifkoma{
	\usepackage{lmodern}
	\usepackage{slantsc}
}{}
\iflipics{
	\usepackage{lmodern}
	\usepackage{slantsc}
}{}
\ifdcc{
	\usepackage{lmodern}
	\usepackage{slantsc}
}{}
\ifspringerjournal{
	\usepackage{lmodern}
	\usepackage{slantsc}
	\usepackage{xcolor}
}{}
\iflncs{
	\usepackage{lmodern}
	\usepackage{slantsc}
	\usepackage{xcolor}
}{}

\usepackage{babel}
\input{ushyphex.tex} %

\usepackage{array,multicol,multirow}
\ifieee{
	\usepackage[cmex10]{amsmath,mathtools}
	\usepackage{amsfonts,amssymb}
}{}
\ifkoma{
	\usepackage{amsmath,amsfonts,amssymb,mathtools}
}{}
\iflipics{
	\usepackage{amsmath,amsfonts,amssymb,mathtools}
}{}
\ifsiam{
	\usepackage{amsmath,amsfonts,amssymb,mathtools}
}{}
\ifsiamsingle{
	\usepackage{amsmath,amsfonts,amssymb,mathtools}
}{}
\ifmysiam{
	\usepackage{amsmath,amsfonts,amssymb,mathtools}
}{}
\ifacm{
	\usepackage{mathtools}
}{}
\ifdcc{
	\usepackage{amsmath,amsfonts,amssymb,mathtools}
}{}
\ifspringerjournal{
	\usepackage{amsmath,amsfonts,amssymb,mathtools}
}{}
\iflncs{
	\usepackage{amsmath,amsfonts,amssymb,mathtools}
}{}

\usepackage{mleftright}\mleftright %
\usepackage{relsize,xspace,booktabs,adjustbox,needspace,pbox,relsize,makecell}
\ifieee{
		
		\usepackage{enumitem}
}{
	\ifspringerjournal{
		\usepackage{enumitem}
		\setlist{topsep=\medskipamount}
	}{
		\usepackage{enumitem}
	}
}
\usepackage{graphicx}

\ifacm{}{
	\usepackage{colonequals}
}

\usepackage{wref}

\ifsiam{
	\usepackage{ltexpprt}
}{}
\ifsiamsingle{
	\usepackage{ltexpprt}
}{}

\newdimen\makeboxdimen

\newcommand\plaincenter[1]{%
	\mbox{}\hfill#1\hfill\mbox{}%
}

\ifthenelse{\equal{\docclass}{koma} \OR \equal{\docclass}{my-siam}}{
	\setlength\parindent{1.5em}
	\usepackage[headsepline]{scrlayer-scrpage}
	\pagestyle{scrheadings}
	\clearscrheadfoot
	\AtBeginDocument{%
		\automark[section]{}%
	}
	\ohead{\pagemark}
	\rehead{\mytitle}
	\lohead{\headmark}
	\addtokomafont{caption}{\sffamily\small}
	\addtokomafont{captionlabel}{\sffamily\textbf}
	\setcapmargin{2em}
}{}
\ifmysiam{
	\setcapmargin{1em}
	\setcapindent{0em}
}{}
\ifmysiam{
	\setlength\parskip{0pt}
	\RedeclareSectionCommand[
		beforeskip=-1.25\baselineskip,
		afterskip=0.75\baselineskip,
	]{section}
	\RedeclareSectionCommand[
		beforeskip=-1\baselineskip,
		afterskip=-1.5em,
	]{subsection}
	\RedeclareSectionCommand[
		beforeskip=-1\baselineskip,
		afterskip=-1.5em,
	]{subsubsection}
	\RedeclareSectionCommand[
		beforeskip=-.25\baselineskip,
		indent=1.5em,
		afterskip=-1em,
	]{paragraph}
}{}
\ifdcc{
	\ifproceedings{}{
		\pagestyle{plain}
		\setlength{\footskip}{5ex}
	}
}{}

\AtBeginDocument{%
	\let\mytitle\@title%
}

\newcommand\shorttitle[1]{%
	\ifacm{%
		\FAIL
	}{}
	\ifspringerjournal{%
		\FAIL
	}{}
	\iflipics{%
		\titlerunning{#1}%
	}{}%
	\iflncs{%
		\titlerunning{#1}%
	}{}%
	\AtBeginDocument{%
		\def\mytitle{#1}%
	}%
}

\ifsiam{
	\usepackage[bibtex-alpha]{url-doi-arxiv}
}{}
\ifsiamsingle{
	\usepackage[bibtex-alpha]{url-doi-arxiv}
}{}
\ifmysiam{
	\usepackage[bibtex-alpha]{url-doi-arxiv}
}{}
\ifkoma{
	\usepackage[bibtex-alpha]{url-doi-arxiv}
}{}
\iflipics{
	\usepackage[bibtex]{url-doi-arxiv}
}{}
\ifdcc{
	\usepackage[bibtex-alpha]{url-doi-arxiv}
}{}
\ifspringerjournal{
	\usepackage[bibtex-alpha]{url-doi-arxiv}
}{}
\iflncs{
	\usepackage[bibtex-alpha]{url-doi-arxiv}
}{}

\let\oldthebibliography\thebibliography
\renewcommand\thebibliography[1]{%
	\oldthebibliography{#1}%
	\pdfbookmark[1]{References}{}%
}

\usepackage{lscape} %

\ifkoma{
	\usepackage{float}
	\floatstyle{plain}
	\usepackage{newfloat}
	\DeclareFloatingEnvironment[%
			name=Algorithm,%
			placement=thb,%
		]{algorithm}
}{}
\iflipics{
	\usepackage{newfloat}
	\DeclareFloatingEnvironment[%
			name=Algorithm,%
			placement=thb,%
		]{algorithm}
}{}
\ifmysiam{
	\usepackage{newfloat}
	\DeclareFloatingEnvironment[%
			name=Algorithm,%
			placement=thb,%
		]{algorithm}
}

\ifdcc{
	\usepackage{float}
	\usepackage[font={small},labelfont=bf]{caption}
}{}
\ifmysiam{
	\setcounter{topnumber}{3}
	\setcounter{bottomnumber}{3}
	\setcounter{totalnumber}{3}     %
	\setcounter{dbltopnumber}{3}    %

}{}
\ifsiam{

	\setcounter{topnumber}{3}
	\setcounter{bottomnumber}{3}
	\setcounter{totalnumber}{3}     %
	\setcounter{dbltopnumber}{3}    %

}{}
\ifsiamsingle{

	\setcounter{topnumber}{3}
	\setcounter{bottomnumber}{3}
	\setcounter{totalnumber}{3}     %
}{}

\usepackage{dcolumn}

\usepackage{wclrscode}

\usepackage{textcomp} %
\usepackage{listings}

\usepackage{tikz}

\usetikzlibrary{positioning,arrows.meta,fit}
\usetikzlibrary{backgrounds,calc,trees,graphs}
\usetikzlibrary{shapes.geometric,shapes.misc}
\usetikzlibrary{decorations,decorations.pathreplacing}
\usetikzlibrary{scopes}

\pgfdeclarelayer{background}
\pgfsetlayers{background,main}

\usetikzlibrary{external}
\tikzsetexternalprefix{pics/externalized/}
\tikzset{
	external/system call={%
		lualatex \tikzexternalcheckshellescape -halt-on-error %
			-interaction=batchmode -jobname "\image" "\texsource"%
	},
}
\tikzset{external/export=false} %

\iflipics{
	\newtheorem{fact}[theorem]{Fact}
	\newcommand\thmemph[1]{\emph{#1}}
	\newenvironment{proofof}[1]{%
		\begin{proof}[{{Proof of #1{}}}]%
	}{%
		\end{proof}%
	}
}{}
\ifacm{
	\AtEndPreamble{
		\theoremstyle{acmdefinition}
		\newtheorem{remark}[theorem]{Remark}
		\newtheorem{fact}[theorem]{Fact}
	}
	\newcommand\thmemph[1]{\emph{#1}}
	\newenvironment{proofof}[1]{%
		\begin{proof}[{{Proof of #1{}}}]%
	}{%
		\end{proof}%
	}
}{}
\ifsiam{
	\newtheorem{remark}{Remark}
	\newenvironment{proofof}[1]{%
		\begin{proof}[{{#1{}}}]%
	}{%
		\end{proof}%
	}
}{}
\ifsiamsingle{
	\newtheorem{remark}{Remark}
	\newenvironment{proofof}[1]{%
		\begin{proof}[{{#1{}}}]%
	}{%
		\end{proof}%
	}
}{}
\iflncs{
	\spnewtheorem{fact}[theorem]{Fact}{\itshape}{}
	\newcommand\thmemph[1]{\emph{#1}}
	\let\orig@endproof\endproof
	\def\endproof{\qed\orig@endproof}
	\newenvironment{proofof}[1]{%
		\begin{proof}[{{#1{}}}]%
	}{%
		\end{proof}%
	}
}{}
\ifthenelse{%
		\equal{\docclass}{lipics} \OR \equal{\docclass}{siam} \OR 
		\equal{\docclass}{siam-single} \OR \equal{\docclass}{acm} \OR
		\equal{\docclass}{lncs}%
}{}{
	\usepackage[amsmath,hyperref,thmmarks]{ntheorem}
	
	\theoremheaderfont{\sffamily\upshape\bfseries}
	\theorembodyfont{\slshape}
	\theoremseparator{:}
	\newtheoremstyle{proofstyle}%
	  {\item[\theorem@headerfont\hskip\labelsep ##1\theorem@separator]}%
	  {\item[\theorem@headerfont\hskip\labelsep ##3\theorem@separator]}
	
	\theorempreskip{\topsep} %

	\theoremsymbol{\adjustbox{scale=.8}{$\triangleleft\mkern-1mu$}}

	\newtheorem{theorem}{Theorem}[section]
	
	\theoremstyle{plain}
	\theorempreskip{\topsep}
	
	\newtheorem{proposition}[theorem]{Proposition}
	\newtheorem{lemma}[theorem]{Lemma}
	
	\newtheorem{corollary}[theorem]{Corollary}
	\newtheorem{definition}[theorem]{Definition}
	
	\theoremstyle{plain}
	\theorembodyfont{\upshape}

	\newtheorem{remark}[theorem]{Remark}
	\newtheorem{example}[theorem]{Example}

	\theoremsymbol{\raisebox{-.25ex}{$\Box$}}
	\qedsymbol{\raisebox{-.25ex}{$\Box$}}
	
	\theoremstyle{proofstyle}
	\theoremheaderfont{\sffamily\slshape}
	\newtheorem{proof}{Proof}
	\newenvironment{proofof}[1]{%
		\begin{proof}[{{Proof of #1{}}}]%
	}{%
		\end{proof}%
	}
	
	\newcommand\thmemph[1]{\textit{#1}}
}

\iflipics{
		\newenvironment{thmenumerate}[2][]{%
			\begin{enumerate}[
				label={\textsf{\textbf{\color{darkgray}{\makebox[\widthof{(a)}][c]{\textup{(\alph*)}}}}}},
				ref={\ref{#2}\kern.1em--\kern.1em(\alph*)},
				itemsep=0pt,
				topsep=.5ex,
				leftmargin=1.75em,
				#1
			]%
		}{%
			\end{enumerate}%
		}
}{
	\ifspringerjournal{
		\newenvironment{thmenumerate}[2][]{%
			\begin{enumerate}[
				label={\makebox[\widthof{(a)}][c]{\textup{(\alph*)}}},
				ref={\ref{#2}\kern.1em--\kern.1em(\alph*)},
				itemsep=0pt,
				topsep=\smallskipamount,
				leftmargin=1.75em,
				#1
			]%
		}{%
			\end{enumerate}%
		}
	}{
		\newenvironment{thmenumerate}[2][]{%
			\begin{enumerate}[
				label={\makebox[\widthof{(a)}][c]{\textup{(\alph*)}}},
				ref={\ref{#2}\kern.1em--\kern.1em(\alph*)},
				itemsep=0pt,
				#1
			]%
		}{%
			\end{enumerate}%
		}
	}
}

\newcommand*\ie{\mbox{i.\hspace{.2ex}e.}}

\newcommand\R{\mathbb R}
\newcommand\N{\mathbb N}
\newcommand\Z{\mathbb Z}

\usepackage{fixmath}

\newcommand{\ESymbol}{\mathbb{E}}

\newcommand{\ProbSymbol}{\ensuremath{\mathbb{P}}}

\DeclarePairedDelimiterXPP\Prob[1]{\ProbSymbol}[]{}{%
	#1%
}
\DeclarePairedDelimiterXPP\E[1]{\ESymbol}[]{}{%
	#1%
}
\DeclarePairedDelimiterXPP\Eover[2]{\ESymbol_{#1}}[]{}{%
	#2%
}
\DeclarePairedDelimiterXPP\ProbIn[2]{\ProbSymbol_{#1}}[]{}{%
	#2%
}
\providecommand{\Prob}{} %
\providecommand{\ProbIn}{} %
\providecommand{\E}{} %
\providecommand{\Eover}{} %

\iflipics{}{
	\makeatletter
	\let\oldalign\align
	\let\endoldalign\endalign
	\renewenvironment{align}{%
		\begingroup%
		\let\oldhalign\halign
		\def\halign{%
			\let\oldbreak\\%
			\def\nonnumberbreak{\nonumber\oldbreak*}%
			\def\\{%
				\@ifstar{\nonnumberbreak}{\oldbreak}%
			}%
			\oldhalign%
		}
		\oldalign%
	}{%
		\endoldalign%
		\endgroup%
	}
}
\newcommand*\numberthis[1][]{\stepcounter{equation}\tag{\theequation}}

\allowdisplaybreaks[3]

\newcommand\splitaftercomma[1]{%
  \begingroup
  \begingroup\lccode`~=`, \lowercase{\endgroup
    \edef~{\mathchar\the\mathcode`, \penalty0 \noexpand\hspace{0pt plus .25em}}%
  }\mathcode`,="8000 #1%
  \endgroup
}

\def\mydots{\xleaders\hbox to.5em{\hfill.\hfill}\hfill}
\newlength\tmpLenNotations
\newenvironment{notations}[1][10em]{%
	\small%
	\newcommand\notationentry[1]{%
		\settowidth\tmpLenNotations{##1}%
		\ifthenelse{\lengthtest{\tmpLenNotations > \labelwidth}}{%
			\parbox[b]{\labelwidth}{%
				\makebox[0pt][l]{##1}\\%
			}%
		}{%
			\mbox{##1}%
		}%
		\mydots\relax%
	}%
	\begin{list}{}{%
		\setlength\labelsep{0em}%
		\setlength\labelwidth{#1}%
		\setlength\leftmargin{\labelwidth+\labelsep+1em}%
	}
	\ifdraft{%
		\newcommand\notation[1]{%
			\item[{##1}] \marginpar{%
				\adjustbox{scale={.55}{1},outer}{%
					\color{brown!80}%
					\scriptsize$\triangleright$\;\tiny\texttt{\detokenize{##1}}%
				}%
			}%
		}%
	}{%
		\newcommand\notation[1]{\item[{##1}]}%
	}%
	\raggedright%
}{%
	\end{list}%
}

\ifdraft{%
	\iflipics{
		\usepackage{lineno} 
	}{
		\usepackage[switch]{lineno} 
	}
	\linenumbers
	\overfullrule=6mm

	\usepackage[color,notref,notcite]{showkeys}
	\definecolor{refkey}{gray}{.99}
	\colorlet{labelkey}{green!60!black!60}
	
	\usepackage[inline,nolabel]{showlabels}

	\showlabels{cite}
	\showlabels{citealt}
	\showlabels{citealp}
	\showlabels{citet}
	\showlabels{Citet}
	\showlabels{citep}
	\showlabels{citeauthor}
	\showlabels{Citeauthor}
	\showlabels{citefullauthor}
	\showlabels{citeyear}
	\showlabels{citeyearpar}
	\showlabels{wref}
	\showlabels{wpref}
	\showlabels{wtpref}
	\showlabels{wildref}
	\showlabels{wildpageref}
	\showlabels{wildtpageref}
}{}

\iflipics{
	\ifmanuscript{\hideLIPIcs}{}
	\ifarxiv{\hideLIPIcs}{}
	\ifsubmission{}{\nolinenumbers}
}{}

\ifdraft{}{%
	\usepackage{microtype}
}

\hypersetup{
	final,
	unicode=true, 
	bookmarks=true,
	bookmarksnumbered=true,
	bookmarksdepth=2,
	bookmarksopen=true,
	breaklinks=true,
	hidelinks,
}

\newsavebox\tmpbox

\ifdcc{
	\renewcommand\paragraph{\@startsection{paragraph}{4}{\parindent}%
	                                      {\smallskipamount}%
	                                      {-1em}%
	                                      {\normalfont\normalsize\bfseries}}
}{}
\iflipics{
	\let\oldparagraph\paragraph
	\renewcommand\paragraph[1]{%
		\oldparagraph*{#1}
	}
}{
	\let\oldparagraph\paragraph
	\renewcommand\paragraph[1]{%
		\oldparagraph{#1.}
	}
}

\ifmysiam{
	\let\oldsubsection\subsection
	\renewcommand\subsection[1]{%
		\oldsubsection{#1.}%
	}
	\let\oldsubsubsection\subsubsection
	\renewcommand\subsubsection[1]{%
		\oldsubsubsection{#1.}%
	}
}{}
\ifsiam{
	\let\oldsubsection\subsection
	\renewcommand\subsection[1]{%
		\oldsubsection{#1.}%
	}
	\let\oldsubsubsection\subsubsection
	\renewcommand\subsubsection[1]{%
		\oldsubsubsection{#1.}%
	}
}{}
\ifsiamsingle{
	\let\oldsubsection\subsection
	\renewcommand\subsection[1]{%
		\oldsubsection{#1.}%
	}
	\let\oldsubsubsection\subsubsection
	\renewcommand\subsubsection[1]{%
		\oldsubsubsection{#1.}%
	}
}{}

\let\epsilon\varepsilon

\def\myacknowledgements{}
\ifkoma{
	
}{}
\ifieee{
	
}{}
\ifsiam{
	
}{}
\ifsiamsingle{
	
}{}
\ifmysiam{
	
}{}
\ifdcc{
	
}{}
\ifacm{
	
}{}
\ifspringerjournal{
	
}{}
\iflncs{
	
}{}

\setlist[description]{font=\boldmath}

\makeatother

%% file: introduction.tex
\section{Introduction}\label{sec:intro}

In problems of \emph{perpetual scheduling}, tasks come back forever, each with its own urgency,
and we try to find a perpetual schedule optimizing a minimax objective over the tasks.
We give better approximation algorithms for two such problems (defined below): a $\frac54$-approximation for Bamboo Garden Trimming, where a single gardener has to keep a garden of bamboos short, and a $\frac{15}4$-approximation for Polyamorous Scheduling, where pairs of people want to meet regularly and nobody can be on two dates at once.
The first problem is the special case of the second in which everybody is dating the gardener.
Both problems are PSPACE-complete, as follows from a recent result of Fotakis et al.~\cite{FotakisEtAl2026} (see \wref{sec:previous}), so we look for approximate solutions.

\subsection{Problem Definitions}\label{sec:problems}

We follow the terminology of~\cite{GasieniecSmithWild2024}.
Let $\N=\{1,2,\dots\}$ and $\N_0=\N\cup\{0\}$.

\begin{definition}[Schedules]\label{def:schedule}
	Let $G=(V,E)$ be a finite multigraph without loops.
	A \thmemph{schedule} for $G$ is a map $S\colon\N_0\to2^E$ such that $S(t)$ is a matching for every day $t\in\N_0$.
	The edge $e$ \thmemph{meets} (or is \thmemph{served}) on day $t$ if $e\in S(t)$.
	The \thmemph{recurrence time} $r_S(e)\in\N\cup\{\infty\}$ is the smallest $r$ such that $e$ meets at least once in any $r$ consecutive days.
\end{definition}

\begin{definition}[Poly Scheduling]\label{def:poly}
	Polyamorous Scheduling comes in two versions.
	\begin{thmenumerate}{def:poly}
		\item \label{def:poly-a} An instance $(G,g)$ of \thmemph{Optimization Polyamorous Scheduling (OPS)} consists of a multigraph $G=(V,E)$ and \thmemph{growth rates} $g\colon E\to\R_{>0}$.
			The \thmemph{heat} of a schedule $S$ is $h(S)=\max_{e\in E}\,g(e)\cdot r_S(e)$.
			The task is to find a schedule of minimum heat $\OPT(G,g)$.
		\item \label{def:poly-b} An instance $(G,f)$ of \thmemph{Decision Polyamorous Scheduling (DPS)} consists of a multigraph $G=(V,E)$ and \thmemph{frequencies} $f\colon E\to\N$.
			It is \thmemph{feasible} if there is a schedule $S$ with $r_S(e)\le f(e)$ for all $e\in E$.
	\end{thmenumerate}
\end{definition}

The vertices are persons, the edges are pairs of persons who want to meet, and each person meets at most one partner per day.
The heat of $e$ grows by $g(e)$ every day and drops to~$0$ when $e$ meets.
So $h(S)$ is the largest heat at the end of a day, just before the meetings, where an edge that has not met yet counts as if it had met on the day before day~$0$.
A schedule has heat at most~$H$ if and only if it is a schedule for the DPS instance with frequencies $\lfloor H/g(e)\rfloor$.

\paragraph{Stars}
If all edges share a vertex, at most one of them can meet per day.
In this case, OPS is \emph{Bamboo Garden Trimming} (BGT)~\cite{GasieniecEtAl2017}: the edges are bamboos, heat is height, and the gardener in the center cuts one bamboo per day.
As usual, BGT always means this discrete version of the problem.
DPS on stars is \emph{Pinwheel Scheduling}~\cite{HolteMokRosierTulchinskyVarvel1989}.
There, the frequencies are called \emph{periods}, and an instance is a list $A=(a_1,\dots,a_n)\in\N^n$.

\paragraph{Local quantities}
We compare with two simple bounds, the largest personal growth rate $\Gs$ and the largest \emph{local density} $\Dmax$:
\[
	\Gs\;=\;\max_{v\in V}\,\sum_{e\ni v}g(e)\,,\qquad\qquad
	\Dmax\;=\;\max_{v\in V}D(v)\quad\text{with}\quad D(v)\;=\;\sum_{e\ni v}\frac1{f(e)}\,.
\]
For stars, $\Gs$ is the sum of all growth rates, and $\Dmax$ is the \emph{density} $D(A)=\sum_i1/a_i$.
In a schedule of heat~$H$, the edge $e$ meets on at least a fraction $g(e)/H$ of all days in the long run, and the edges at one vertex meet on different days.
Hence $\OPT(G,g)\ge\Gs$~\cite[Theorem~3.3]{BiktairovGasieniecJiamjitrakNamrataSmithWild2025}, and feasible DPS instances have $\Dmax\le1$.

\begin{figure}[t]
	\centering
	\adjustbox{max width=\linewidth}{\includegraphics{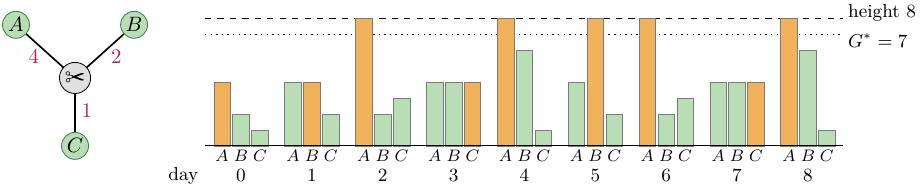}}
	\caption{%
		A bamboo garden with growth rates $4$, $2$ and $1$, as a star and under the schedule $ABAC\,ABAC\dots$ Bars are the heights at the end of each day; the orange bamboo is cut that evening.%
	}
	\label{fig:garden}
\end{figure}

\begin{figure}[t]
	\centering
	\adjustbox{max width=\linewidth}{\includegraphics{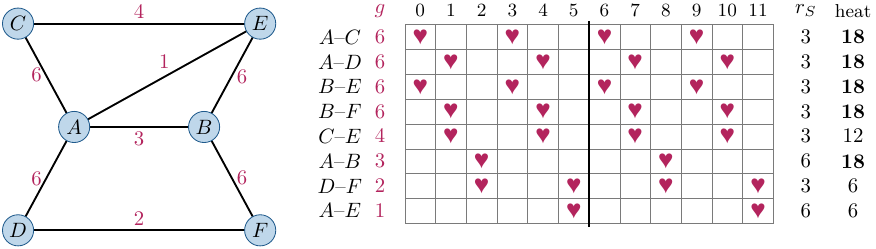}}
	\caption{%
		A polycule with its growth rates $g(e)$, and an optimal schedule with a period of $6$ days.
		The largest heat of an edge is its growth rate times its recurrence time.
		This polycule is our running example for Poly Scheduling.%
	}
	\label{fig:polycule}
\end{figure}

\begin{example}[A garden and a polycule]\label{exm:intro}
	\wref{fig:garden} shows a garden with growth rates $(4,2,1)$.
	Here $\Gs=7$, but height~$7$ would require the periods $(1,3,7)$, and a bamboo with period~$1$ takes all of the gardener's time.
	So the schedule in the figure, with height~$8$, is optimal.

	\wref{fig:polycule} shows a polycule with $\Gs=16$, attained at~$A$, and a schedule of heat~$18$.
	It is optimal, too: with heat at most~$17$, both $A$--$C$ and $A$--$D$ would have to meet every other day, and $A$ would have no time for~$B$.
\end{example}

\subsection{Previous Work}\label{sec:previous}

\wref{tab:state} summarizes the state of the art; \wref{sec:related} contains a detailed comparison with all earlier results.

Both BGT and Poly Scheduling are PSPACE-complete in the following sense: given growth rates and a number~$H$ in binary, it is PSPACE-complete to decide whether there is a schedule of heat at most~$H$, already on stars.
This follows from the recent theorem of Fotakis et al.~\cite{FotakisEtAl2026} that Pinwheel Scheduling with periods in binary is PSPACE-complete.
A pinwheel instance $(a_1,\dots,a_n)$ is feasible if and only if the garden with growth rates $g_i=P/a_i$, where $P=a_1\cdots a_n$, has a schedule of height at most~$P$.
In the other direction, the question for $(G,g)$ and~$H$ is a DPS instance, as we saw above, and DPS is in PSPACE~\cite[Section~4]{GasieniecSmithWild2024}.

For BGT, a sequence of papers has reduced the approximation ratio from $2$ to~$\frac97\approx1.286$ (\wref{tab:history}).
All of them solve a gap version of Pinwheel Scheduling: given $A$, they correctly report that $A$ is infeasible or that the relaxed instance $\lfloor\alpha A\rfloor=(\lfloor\alpha a_1\rfloor,\dots,\lfloor\alpha a_n\rfloor)$ is feasible.
Bisection over the height then gives an $\alpha$-approximation for BGT.
On the other side, we only know that BGT has no fully polynomial approximation scheme (FPTAS) unless $\mathrm P=\mathrm{NP}$ (\wref{sec:rel-hard}).

For Poly Scheduling, Gąsieniec, Smith, and Wild~\cite{GasieniecSmithWild2024} gave an $O(\log\Delta)$-approximation, where $\Delta$ is the maximum degree.
The first constant ratio, $3+\sqrt5\approx5.24$, is due to the strategy Reduce-Fastest~\cite{BiktairovGasieniecJiamjitrakNamrataSmithWild2025}.
The proof of the density bound in the same paper implicitly contains a $4$-approximation: round the numbers $4\Gs/g(e)$ down to powers of two and insert the edges greedily.
Written down day by day, the schedule can be exponentially long, but an offset and a period for every edge describe it completely.
This has been known since spring of 2026 to \YB{}; it has not been published before, so we include it in \wref{sec:rel-poly}.
As for hardness of approximation, Nakajima, Smith, and Wild~\cite{NakajimaSmithWild2026} recently showed that no polynomial-time algorithm has a ratio below~$\frac32=1.5$, even on bipartite graphs, unless $\mathrm P=\mathrm{NP}$.

For the decision versions, the central question is which density guarantees a schedule.
For Pinwheel Scheduling, the answer is~$\frac56\approx0.833$~\cite{Kawamura2024}.
For DPS, \cite{GasieniecSmithWild2024} introduced the \emph{poly density}, a weighted fractional chromatic index that is at least~$\Dmax$ (\wref{sec:rel-poly}).
Poly density at most $\frac14=0.25$ suffices~\cite[Theorem~1.2]{BiktairovGasieniecJiamjitrakNamrataSmithWild2025}, and the proof only uses that $\Dmax\le\frac14$.

\begin{table}[t]
	\centering\airy
	\begin{tabular}{@{}lll@{}}
		\toprule
		& before & here\\
		\midrule
		\multicolumn{3}{@{}l}{\textsf{\textbf{Stars:} Bamboo Garden Trimming and Pinwheel Scheduling}}\\
		\quad exact solution & PSPACE-complete \cite{FotakisEtAl2026} & \\
		\quad approximation ratio & $\frac97\approx1.286$ \cite{Mishra2026} & $\mathbf{\frac54}=1.25$\\
		\quad height that is always possible & $2\,\Gs$ (optimal) \cite{LiuLayland1973,Kuszmaul2022} & \\
		\quad hardness of approximation & no FPTAS unless $\mathrm P=\mathrm{NP}$ (\wref{sec:rel-hard}) & \\
		\quad sufficient density & $\frac56\approx0.833$ (optimal) \cite{Kawamura2024} & \\
		\midrule
		\multicolumn{3}{@{}l}{\textsf{\textbf{Multigraphs:} Polyamorous Scheduling}}\\
		\quad exact solution & PSPACE-complete \cite{FotakisEtAl2026,GasieniecSmithWild2024} & \\
		\quad approximation ratio & $3+\sqrt5\approx5.24$ \cite{BiktairovGasieniecJiamjitrakNamrataSmithWild2025}, \ $4$ (\wref{sec:rel-poly}) & $\mathbf{\frac{15}4}=3.75$\\
		\quad heat that is always possible & $4\,\Gs$ (implicit in \cite{BiktairovGasieniecJiamjitrakNamrataSmithWild2025}) & $\mathbf{\frac{15}4}\,\Gs=3.75\,\Gs$\\
		\quad hardness of approximation & no ratio below $\frac32=1.5$ unless $\mathrm P=\mathrm{NP}$ \cite{NakajimaSmithWild2026} & \\
		\quad sufficient local density & $\frac14=0.25$ \cite{BiktairovGasieniecJiamjitrakNamrataSmithWild2025} & $\mathbf{\frac4{15}}\approx0.267$\\
		& & $\mathbf{0.2796}$\\
		\quad infeasible instances with & $\Dmax=\frac23+\epsilon\approx0.667$ (\wref{sec:rel-poly}) & \\
		& poly density $\frac34+\epsilon\approx0.75$ \cite{Mack2026} & \\
		\bottomrule
	\end{tabular}
	\caption{%
		State of the art and our results.
		The bound $0.2796$ has a computer-assisted proof.%
	}
	\label{tab:state}
\end{table}

\subsection{Our Results}\label{sec:results}

\paragraph{Bamboo Garden Trimming}
Here we assume that the growth rates are positive integers; rational rates can be scaled.

\begin{theorem}[5/4-Approximation for BGT]\label{thm:main}
	There is a polynomial-time $\frac54$-approximation for BGT.
	Given growth rates $g$ in binary, the algorithm computes an integer $H'$ with $\OPT(g)\le H'\le\frac54\,\OPT(g)$ and a data structure of polynomial size that returns, for every day~$d$, the bamboo to be cut on day~$d$ in a schedule of height at most~$H'$.
	One such query takes time polynomial in the input length and in $\log d$.
\end{theorem}

In the terminology of Holte et al.~\cite{HolteMokRosierTulchinskyVarvel1989}, the data structure is a fast online scheduler.
\wref{thm:main} follows from an algorithm for the gap version of Pinwheel Scheduling.

\begin{theorem}[Gap Pinwheel Scheduling]\label{thm:gapalg}
	There is a polynomial-time algorithm that, given a pinwheel instance $A$ in binary, correctly reports that $A$ is infeasible or that $\lfloor\frac54A\rfloor$ is feasible.
\end{theorem}

The algorithm depends on a constant that is a tower of exponentials of height about $2080$, so this result is of purely theoretical interest.

Our algorithm inspects the exact list of all periods up to a constant~$\Lambda$, but of the longer periods it only uses the density.
The ratio $\frac54=1.25$ is the limit of this approach, whatever $\Lambda$ is.
Let $A_{\le\Lambda}$ and $A_{>\Lambda}$ denote the sub-instances of all periods at most~$\Lambda$ and larger than~$\Lambda$.

\begin{theorem}[Limit of Density-Based Tests]\label{thm:limit}
	Let $\Lambda\ge8$ be an integer and let $1\le\alpha<\frac54$.
	There are pinwheel instances $A$ and $A'$, both without periods $2$ and~$3$, such that $A_{\le\Lambda}=A'_{\le\Lambda}$ and $D(A_{>\Lambda})=D(A'_{>\Lambda})$, but $A'$ is feasible and $\lfloor\alpha A\rfloor$ is infeasible.
\end{theorem}

A test that depends only on $A_{\le\Lambda}$ and $D(A_{>\Lambda})$ treats $A$ and $A'$ alike, so it cannot solve the gap problem for a ratio $\alpha<\frac54$.
This yields a barrier better approximation algorithms must circumvent.
Our investigation in this direction is underway.

\paragraph{Poly Scheduling}
All our bounds hold for multigraphs.

\begin{theorem}[15/4-Approximation for Poly Scheduling]\label{thm:heat}
	Every OPS instance has a schedule of heat at most $\frac{15}4\,\Gs=3.75\,\Gs$.
	A compact description of such a schedule can be computed in polynomial time, and from this description, the meetings of any day $t$ can be computed in time polynomial in the input length and $\log t$.
	In particular, OPS has a polynomial-time $\frac{15}4$-approximation.
\end{theorem}

The description gives every edge a period $p$ and an offset $s$, and the edge meets on the days $s,\,s+p,\,s+2p,\dots$
The only exceptions are edges $e$ with a very large growth rate, $g(e)>\frac{15}{16}\,\Gs\approx0.94\,\Gs$.
No two of them share a vertex, and such an edge simply meets on every day on which no other edge at its two ends meets.

\begin{theorem}[Local Density 4/15]\label{thm:two}
	Every DPS instance with $\Dmax\le\frac4{15}\approx0.267$ is feasible.
\end{theorem}

\begin{theorem}[Local Density 0.2796]\label{thm:word}
	Every DPS instance with $\Dmax\le0.2796$ is feasible.
\end{theorem}

\wref{thm:two} has a short proof by hand, and \wref{thm:heat} follows from the same proof.
\wref{thm:word} is computer-assisted; the computation takes a few seconds.
All three schedules come from the same greedy algorithm, which goes through the edges in the order of their frequencies and gives every edge a periodic set of days.
It runs in polynomial time even if the frequencies are given in binary.
It can also be run as a \emph{daily rule}, in the style of the simple strategies for BGT: every edge fixes a single bit at the start and then meets whenever it is due and both persons are free (\wref{sec:poly-daily}).
If a schedule has to be written down day by day, there is one with period $O(\Delta/\epsilon)$ at the price of an additional~$\epsilon$ (\wref{cor:poly-explicit}).

Finally, we determine how far this greedy algorithm can be pushed.

\begin{theorem}[Limit of the Greedy Algorithm]\label{thm:greedylimit}
	Let $\cs=\frac{\sqrt2-1}{2\ln2}\approx0.2988$.
	For every $c<\cs$, the greedy algorithm with sufficiently many chains of periods schedules every DPS instance with $\Dmax\le c$ whose frequencies are all at least some $F(c)=O\bigl((\cs-c)^{-2}\bigr)$.
	For every $c>\cs$, there are trees with $\Dmax\le c$ and arbitrarily large frequencies on which it gets stuck.
\end{theorem}

\wref[Propositions]{pro:poly-many} and~\ref{pro:poly-limit} contain the precise statements.
\wref{thm:word} reaches $94\,\%$ of~$\cs$ without any assumption on the frequencies.

\paragraph{Outline}
\wref{sec:related} discusses related work.
\wref{part:bgt} (\wref[Sections]{sec:overview} to~\ref{sec:limit}) is about Bamboo Garden Trimming and \wref{part:poly} (\wref[Sections]{sec:poly-overview} to~\ref{sec:poly-explicit}) about Poly Scheduling; the two parts can be read independently and start with an overview each.
\wref{app:formal} describes the formal proofs and the programs.%

\subsection{AI Disclosure and Proof Status}\label{sec:ai}

The work behind this paper was done in conversation and collaboration with AI systems.
We posed the questions and directed the project.
The proofs and code behind the computational approaches were written by AI.
Many ideas for questions and approaches originated in Dagstuhl Seminar 26412 on \emph{Recent Trends in Perpetual Scheduling}, where the \emph{``Pinwheelhouse Group''} was formed.
The paper was written jointly.
The $4$-approximation for Poly Scheduling that we improve (\wref{sec:rel-poly}) is due to \YB.
For BGT, the idea of creating idle days by local edits is due to ChatGPT Astra 5.3 (OpenAI), which combined it with the scheme of Kleinberg and Mishra~\cite{KleinbergMishra2026} and wrote the search program and the certificate.
Claude Fable 5.2 (Anthropic) simplified the proof, formalized it in Lean, wrote the checker for the certificate, and found \wref{thm:limit}.
For Poly Scheduling, the algorithms, proofs, programs, and formal proofs are due to Claude Opus~5.6.
Claude also wrote the first draft of the text and drew the figures.

\wref{tab:status} shows how each result is backed.
The formal proofs and all programs are available at \repourl.

\begin{table}[t]
	\centering\airy
	\begin{tabular}{@{}llll@{}}
		\toprule
		result & stated in & computation & Lean\\
		\midrule
		ratio $\frac54=1.25$ for BGT & \wref[Theorems]{thm:main} and~\ref{thm:gapalg} & $67$ cases, three programs & yes\\
		\quad running time, data structure & \wref{thm:main} & none & no\\
		limit of density-based tests & \wref{thm:limit} & none & no\\
		\midrule
		heat $\frac{15}4\,\Gs=3.75\,\Gs$, density $\frac4{15}\approx0.267$ & \wref[Theorems]{thm:heat} and~\ref{thm:two} & none & yes\\
		\quad running time & \wref{thm:heat} & none & no\\
		\quad explicit schedules & \wref{cor:poly-explicit} & none & no\\
		Two-Rhythm rule & \wref{pro:poly-daily} & none & no\\
		density $0.2796$ & \wref{thm:word} & essential, two programs & no\\
		limit of the greedy algorithm & \wref{thm:greedylimit} & none & no\\
		\bottomrule
	\end{tabular}
	\caption{%
		Proof status.
		All results have a proof in this paper; the third column says which computation it uses, and the last one whether the result is verified in Lean.%
	}
	\label{tab:status}
\end{table}

%% file: related-work.tex
\section{Related Work}\label{sec:related}

\subsection{Approximation Algorithms for BGT}\label{sec:rel-bgt}

\wref{tab:history} lists the polynomial-time approximation algorithms for BGT.
They all solve the gap version of Pinwheel Scheduling for the listed ratio.
The first four round the periods down to numbers that are easy to pack: to powers of two~\cite{GasieniecEtAl2017}, to the numbers $2^k$ and $3\cdot2^k$~\cite{DellaCroce2020,VanEe2021}, or to the numbers $2^k(1+j/C)$ with $0\le j<C$~\cite{GasieniecEtAl2024}.
The last system also gives the ratio $1+3\sqrt{\smash[b]{g_{\max}/\Gs}}$, which tends to~$1$ if no bamboo dominates.
Kawamura's ratio $\frac43\approx1.333$ follows from his density bound (\wref{sec:rel-density}).
Mishra~\cite[Algorithm~5]{Mishra2026} first removes the rigid sub-instances $(2)$, $(3,3)$ and $(3,6,6,6)$ and then compares the density of the rest with a threshold.
We use the same three eliminations.

\begin{table}[t]
	\centering\airy
	\begin{tabular}{@{}llll@{}}
		\toprule
		year & ratio & reference & approach\\
		\midrule
		2017 & $2$ & Gąsieniec et al.~\cite{GasieniecEtAl2017} & rounding to one chain of periods, $2^k$\\
		2020 & $\frac{32000}{16947}\approx1.888$ & Della Croce~\cite{DellaCroce2020} & rounding to two chains, $2^k$ and $3\cdot2^k$\\
		2021 & $\frac{12}7\approx1.714$ & van Ee~\cite{VanEe2021} & rounding to two chains\\
		2022 & $\frac85+o(1)\approx1.6$ & Gąsieniec et al.~\cite{GasieniecEtAl2024} & rounding to many chains\\
		2023 & $\frac{10}7\approx1.429$ & Höhne and van Stee~\cite{HoehneVanStee2023} & refined reduction to Pinwheel Scheduling\\
		2024 & $\frac43\approx1.333$ & Kawamura~\cite{Kawamura2024} & density bound $\frac56\approx0.833$\\
		2026 & $\frac97\approx1.286$ & Mishra~\cite{Mishra2026} & eliminations and a density test\\
		\midrule
		2026 & $\frac54=1.25$ & \wref{thm:main} & eliminations, capacity test, local edits\\
		\bottomrule
	\end{tabular}
	\caption{%
		Approximation ratios for BGT, relative to the optimal height of the instance.%
	}
	\label{tab:history}
\end{table}

Two known approaches do not get below $\frac54=1.25$, or even down to it.
The reason is the rounding in $\lfloor\alpha A\rfloor$: since $\lfloor\frac54a\rfloor=a$ for $a\le3$, jobs with periods $2$ and $3$ gain nothing from the relaxation.

\begin{remark}[Density tests stop at 9/7]\label{rem:density}
	The test ``accept if and only if the density is at most~$1$ after removing $(2)$, $(3,3)$ and $(3,6,6,6)$'' cannot give a ratio below~$\frac97\approx1.286$.
	For $x\ge33$, the instance $A=(3,4,7,7,10,x)$ has density below~$1$ and contains none of the three sub-instances.
	For every $\alpha<\frac97$, the first five periods of $\lfloor\alpha A\rfloor$ are at most $(3,5,8,8,12)$.
	A computer search shows that $(3,5,8,8,12)$ is feasible, but that no periodic schedule for it has an idle day.
	So $\lfloor\alpha A\rfloor$ is infeasible.
\end{remark}

\begin{remark}[Real periods]\label{rem:KM}
	Kleinberg and Mishra~\cite{KleinbergMishra2026} gave an approximation scheme for a version of the gap problem with real periods, in which the relaxed instance only requires that every $L$ consecutive days contain at least $\lfloor L/(\alpha a_i)\rfloor$ visits to job~$i$, for every~$L$.
	To make room for jobs with medium periods, they insert an additional idle day into the schedule at regular intervals.
	This delays every job by a day from time to time, which their version allows.
	For BGT it is not allowed, because a job with period $2$ or $3$ must not be late even once.

	So the scheme does not directly yield an approximation scheme for BGT.
	As a black box, it does not even give a ratio below~$\frac43\approx1.333$.
	The instance $(2,3,m)$ is infeasible for every~$m$, and so is $\lfloor\alpha\cdot(2,3,m)\rfloor$ for every $\alpha<\frac43$.
	But for every $\epsilon>0$ and all large enough~$m$, the instance $(1+\epsilon)\cdot(2,3,m)$ is schedulable in the sense of \emph{real} periods: alternate between the first two jobs, and visit the third one after every $\lceil1/(2\epsilon)\rceil$ rounds.
	\wref{rem:KM2} shows that opening the black box does not help either: for every $\epsilon>0$, the algorithm of Kleinberg and Mishra accepts instances $A$ such that $\lfloor\alpha A\rfloor$ is infeasible for all $\alpha<\frac43$.
\end{remark}

Our algorithm combines the eliminations of Mishra with the capacity test of Kleinberg and Mishra.
What is new is the way in which we create idle days (\wref{sec:overview}).

\subsection{Density Bounds for Pinwheel Scheduling}\label{sec:rel-density}

Holte et al.~\cite{HolteMokRosierTulchinskyVarvel1989} introduced Pinwheel Scheduling and showed that density $\frac12=0.5$ suffices.
Since $(2,3,m)$ is infeasible for every~$m$, no bound above $\frac56\approx0.833$ is possible.
Chan and Chin conjectured that $\frac56$ suffices.
A sequence of papers improved the result for more and more instances;
Kawamura~\cite{Kawamura2024} finally proved it in general.
\wref{tab:pinwheel} lists the history.

\begin{table}[t]
	\centering\airy
	\begin{tabular}{@{}lll@{}}
		\toprule
		instances & sufficient density & reference\\
		\midrule
		all & $\frac12=0.5$ & Holte et al.~\cite{HolteMokRosierTulchinskyVarvel1989}\\
		& $\frac23\approx0.667$, \ $\frac7{10}=0.7$ & Chan and Chin~\cite{ChanChin1993,ChanChin1992}\\
		& $\frac34=0.75$ & Fishburn and Lagarias~\cite{FishburnLagarias2002}\\
		& $\frac56\approx0.833$ (optimal) & Kawamura~\cite{Kawamura2024}\\
		\midrule
		at most $12$ jobs & $\frac56\approx0.833$ (optimal) & Gąsieniec et al.~\cite{GasieniecSmithWild2022}\\
		all periods at least $4$ & $\frac{17}{20}=0.85$ & \cite{Arisan2026,FujiwaraGutowskiOuchiWolff2026}, improving on~\cite{MishraRhoKleinberg2025}\\
		all periods at least $5$ & $\frac{13}{15}\approx0.867$ & \cite{Arisan2026,FujiwaraGutowskiOuchiWolff2026}\\
		all periods at least $a$ & $1-3/\sqrt a$ & Gąsieniec et al.~\cite{GasieniecEtAl2024}\\
		real periods & $\frac56\approx0.833$ (optimal) & Fujiwara et al.~\cite{FujiwaraGutowskiOuchiWolff2026}\\
		\bottomrule
	\end{tabular}
	\caption{%
		Densities that guarantee a schedule for Pinwheel Scheduling, the case of stars.%
	}
	\label{tab:pinwheel}
\end{table}

Several chains of periods have been used for stars before.
Chan and Chin~\cite{ChanChin1993} round to $2^k$ and $3\cdot2^k$ and serve the two groups of jobs on separate days, which works up to density~$\frac7{12}\approx0.583$; choosing the two factors depending on the instance gives $\frac23\approx0.667$ and~$\frac7{10}=0.7$.
In a star, the days can be divided between the groups as the instance requires.
In a general graph, the two ends of an edge must agree on its days.
This is the difficulty that our greedy algorithm has to deal with.

\subsection{Simple Strategies}\label{sec:rel-simple}

Another line of work studies simple rules that decide every day anew which bamboo to cut.
\emph{Reduce-Max}, the plain greedy algorithm, cuts the tallest bamboo.
\emph{Reduce-Fastest}($x$) cuts the fastest-growing one among the bamboos of height at least $x\,\Gs$.
\emph{Deadline-Driven} cuts, among the bamboos of height at least~$\Gs$, the one that would reach height $2\,\Gs$ first.
These rules are often compared with $\Gs$ instead of the optimum (\wref{tab:simple}),
since this is easier to analyze.
The best possible guarantee is $2\,\Gs$, because of the growth rates $(1-\epsilon,\epsilon)$.

\begin{table}[t]
	\centering\airy
	\begin{tabular}{@{}lll@{}}
		\toprule
		rule & height or heat at most & not better than\\
		\midrule
		\multicolumn{3}{@{}l}{\textsf{\textbf{Bamboo Garden Trimming}}}\\
		\quad Reduce-Max & $9\,\Gs$ \cite{BiloGualaLeucciProiettiScornavacca2022}, \ $4\,\Gs$ \cite{Kuszmaul2022} & $2.204\,\Gs$ \cite{KawamuraOnoShiota2026}\\
		\quad Reduce-Fastest($x$), $x=2$ & $4\,\Gs$ \cite{GasieniecEtAl2017} & $2.01\,\Gs$ for every $x$ \cite{Kuszmaul2022}\\
		\qquad $x=1+\frac1{\sqrt5}\approx1.45$ & $\frac{3+\sqrt5}2\,\Gs\approx2.62\,\Gs$ \cite{BiloGualaLeucciProiettiScornavacca2022} & \\
		\qquad any $x\ge2$ & $(x+1)\,\Gs$ \cite{Kuszmaul2022} & tight \cite{Kuszmaul2022}\\
		\quad Deadline-Driven & $2\,\Gs$ \cite{LiuLayland1973,Kuszmaul2022} & $2\,\Gs$\\
		\midrule
		\multicolumn{3}{@{}l}{\textsf{\textbf{Poly Scheduling}}}\\
		\quad Reduce-Fastest($x$), $x=4$ & $6\,\Gs$ \cite{BiktairovGasieniecJiamjitrakNamrataSmithWild2025} & \\
		\qquad $x=2+\frac2{\sqrt5}\approx2.89$ & $(3+\sqrt5)\,\Gs\approx5.24\,\Gs$ \cite{BiktairovGasieniecJiamjitrakNamrataSmithWild2025} & \\
		\quad Two-Rhythm (\wref{sec:poly-daily}) & $\max\{3.75\,\Gs,\,4\,g_{\max}\}\le4\,\Gs$ & \\
		\bottomrule
	\end{tabular}
	\caption{%
		Simple rules that decide every day anew, and their guarantees relative to $\Gs$.%
	}
	\label{tab:simple}
\end{table}

Plain greedy does not reach this guarantee.
That Reduce-Max keeps all heights below $2\,\Gs$ was conjectured on the basis of experiments~\cite{DEmidioDiStefanoNavarra2019}, but Jasińska and Kuszmaul~\cite{JasinskaKuszmaul2026} recently refuted this with an instance of $2702$ bamboos on which it reaches height $2.076\,\Gs$.
Kawamura, Ono, and Shiota~\cite{KawamuraOnoShiota2026} raised this to more than $2.204\,\Gs$ and showed that also the approximation ratio of Reduce-Max, relative to the optimal height, is at least~$2$.
It is at most~$4$~\cite{Kuszmaul2022}, and it is open whether it exceeds~$2$.

A preprint that claimed heat at most $4\,\Gs$ for a deadline-driven rule for Poly Scheduling~\cite{Agarwal2026} was withdrawn by its author; according to the note on arXiv, the algorithm has no constant bound.

\subsection{Poly Scheduling}\label{sec:rel-poly}

Poly Scheduling was introduced in~\cite{GasieniecSmithWild2024}.
\wref{tab:poly} compares all bounds that we know.

\begin{table}[t]
	\centering\airy
	\begin{tabular}{@{}lll@{}}
		\toprule
		& bound & reference\\
		\midrule
		\multicolumn{3}{@{}l}{\textsf{\textbf{Approximation ratio}, optimization version}}\\
		\quad edge coloring & $\min\bigl\{\frac{\Delta+1}\Delta\cdot\frac{g_{\max}}{g_{\min}},\,\Delta+1\bigr\}$ & \cite[Theorem~1.5]{GasieniecSmithWild2024}\\
		\quad layering & $3\lg(\Delta+1)$ & \cite[Theorem~1.6]{GasieniecSmithWild2024}\\
		\quad Reduce-Fastest & $6$, \ $3+\sqrt5\approx5.24$ & \cite[Corollaries~3.11, 3.12]{BiktairovGasieniecJiamjitrakNamrataSmithWild2025}\\
		\quad rounding to powers of two & $4$ & implicit in \cite{BiktairovGasieniecJiamjitrakNamrataSmithWild2025}, see below\\
		\quad simple graphs, rates at most $\eta\,\Gs$ & $1+O(\eta^{1/3})$ & announced in~\cite{OmegaInstitute2026}\\
		\quad greedy algorithm with two chains & $\frac{15}4=3.75$ & \wref{thm:heat}\\
		\midrule
		\multicolumn{3}{@{}l}{\textsf{\textbf{Hardness of approximation}, unless $\mathrm P=\mathrm{NP}$}}\\
		\quad general graphs & no ratio below $\frac43\approx1.333$ & \cite[Theorem~1.4]{GasieniecSmithWild2024}\\
		\quad bipartite graphs & no ratio below $\frac{13}{12}\approx1.083$ & \cite[Theorem~1.3]{BiktairovGasieniecJiamjitrakNamrataSmithWild2025}\\
		\quad bipartite graphs & no ratio below $\frac32=1.5$ & \cite[Corollary~41]{NakajimaSmithWild2026}\\
		\midrule
		\multicolumn{3}{@{}l}{\textsf{\textbf{Sufficient density}, decision version}}\\
		\quad all multigraphs & $\Dmax\le\frac14=0.25$ & proof of \cite[Theorem~1.2]{BiktairovGasieniecJiamjitrakNamrataSmithWild2025}\\
		\quad trees of maximum degree $3$ & $\Dmax<\frac56\approx0.833$ (optimal) & \cite{dIHlHIb2026}\\
		\quad all multigraphs & $\Dmax\le\frac4{15}\approx0.267$ & \wref{thm:two}\\
		& $\Dmax\le0.2796$ & \wref{thm:word}\\
		\midrule
		\multicolumn{3}{@{}l}{\textsf{\textbf{Infeasible instances}, decision version}}\\
		\quad five edges & poly density $\frac34+\epsilon\approx0.75$ & \cite{Mack2026}, see below\\
		\quad three vertices, parallel edges & $\Dmax=\frac23+\epsilon\approx0.667$ & see below\\
		\bottomrule
	\end{tabular}
	\caption{%
		Known bounds for Poly Scheduling.
		Here $\Delta$ is the maximum degree, $g_{\min}$ and $g_{\max}$ are the smallest and the largest growth rate, and $\lg=\log_2$.%
	}
	\label{tab:poly}
\end{table}

The ratio $4$ in the table has not been published before, but it is implicit in the proof of~\cite[Theorem~1.2]{BiktairovGasieniecJiamjitrakNamrataSmithWild2025}.
That proof rounds all frequencies down to powers of two and inserts the edges in the order of nondecreasing frequency.
An edge with the rounded frequency $2^k$ takes the first day $s<2^k$ on which both ends are still free, and meets on the days $s$, $s+2^k$, $s+2\cdot2^k$, and so on (see also \wref{sec:poly-overview}).
If we start with the numbers $4\Gs/g(e)$ instead of frequencies, we get a schedule of heat at most $4\,\Gs$.
The algorithm in~\cite{BiktairovGasieniecJiamjitrakNamrataSmithWild2025} returns a table with one entry per day.
The length of this table is the largest power of two that occurs, and this can be exponential in the size of the input.
But the table is not needed: the offset $s$ and the period $2^k$ of every edge describe the schedule completely, and they can be computed in polynomial time (\wref{sec:poly-time}).
(\YB{} had this observation at least since early 2026).
Our algorithms describe their schedules similarly, by one class of days for every edge.

Infeasible instances of poly density $\frac34+\epsilon\approx0.75$ were found around the same time by \YB, but not published, and independently discovered in October 2026 by Mack~\cite{Mack2026}, who gives an example with five edges and a proof in Lean.
For the last line of the table, take three vertices and join any two of them by $m$ parallel edges of frequency $3m-1$.
Any two of these $3m$ edges have a common end, so only one of them can meet per day, and in any $3m-1$ consecutive days one of them does not meet.
With $m\to\infty$, the local density $\frac{2m}{3m-1}$ tends to~$\frac23\approx0.667$.
In the same way, a triangle with three equal growth rates shows that heat below $\frac32\,\Gs=1.5\,\Gs$ is not always possible.

The \emph{poly density} of \cite{GasieniecSmithWild2024} results from dualizing the fractional
relaxation of poly scheduling; it coincides with the fractional chromatic index of the multigraph with edge weights $1/f(e)$, 
\ie, the smallest total weight of matchings that cover every edge $e$ with weight at least $1/f(e)$.
With the growth rates $g(e)$ as weights, we get a lower bound for the optimal heat, which lies between $\Gs$ and $\frac32\,\Gs$~\cite[Theorem~1.1]{BiktairovGasieniecJiamjitrakNamrataSmithWild2025}.
Our bounds are in terms of $\Gs$ and $\Dmax$, which are at most the poly density, so they hold for the poly density, too.

Every schedule can be turned into one with a period of polynomial length and at most four times the heat~\cite[Lemma~3.13]{BiktairovGasieniecJiamjitrakNamrataSmithWild2025}.
For the schedules of our greedy algorithm, a factor of $1+\epsilon$ suffices (\wref{cor:poly-explicit}).

\subsection{Hardness and Further Variants}\label{sec:rel-hard}

\paragraph{Hardness}
Holte et al.~\cite{HolteMokRosierTulchinskyVarvel1989} showed that Pinwheel Scheduling is in PSPACE.
NP-hardness was open for a long time and was proved by Kleinberg and Mishra~\cite{KleinbergMishra2026}, also for BGT, after hardness results under stronger assumptions~\cite{KobayashiLinSwernofsky2026a}.
Strong NP-hardness~\cite{KobayashiLinSwernofsky2026b} and, for periods in binary, PSPACE-completeness~\cite{FotakisEtAl2026} followed in the same year.
The latter implies that BGT and Poly Scheduling are PSPACE-complete, too (\wref{sec:previous}).

The strong NP-hardness of Pinwheel Scheduling implies that BGT has no FPTAS unless $\mathrm P=\mathrm{NP}$.
To see this, let $A$ be an instance with periods at most~$N$, let $L$ be the least common multiple of the periods, and let $g_i=L/a_i$.
These numbers have polynomial length.
If $A$ is feasible, then $\OPT(g)\le L$.
Otherwise, every schedule leaves some job $i$ without a visit on $a_i$ consecutive days, so $\OPT(g)\ge(a_i+1)g_i\ge(1+\frac1N)L$.
Hence an approximation ratio below $1+\frac1N$ would decide feasibility.

\paragraph{Variants}
Pinwheel Scheduling with real periods is studied in~\cite{FujiwaraMiyagiOuchi2026,FujiwaraGutowskiOuchiWolff2026}.
For the complementary covering problem~\cite{KawamuraKobayashiKusano2025}, the optimal density bound was found by Mishra~\cite{Mishra2026}, whose paper also contains the ratio $\frac97\approx1.286$ for BGT, and independently by Kawamura and Kobayashi~\cite{KawamuraKobayashi2026}.
In the \emph{continuous} version of BGT, the gardener has to walk between the bamboos~\cite{GasieniecEtAl2024,HoehneVanStee2023}.
Mendoza-Cadena et al.~\cite{MendozaCadenaMerinoNielsenSchewior2026} replace the matchings of Poly Scheduling by the independent sets of any independence system and assume that the growth rates are a convex combination of (incidence vectors of) independent sets.
If the system is a matroid, there is always a schedule of heat at most~$2$; for general systems, the best possible bound is $\Theta(\log|E|)$.
The matchings of a graph do not form a matroid in general, so these bounds do not imply ours.

%% file: bamboo-garden.tex
\section{Overview}\label{sec:overview}

This part only deals with stars.
We use the language of Pinwheel Scheduling: the edges are \emph{jobs}, and the frequencies are \emph{periods}.
This section describes the algorithm and the ideas of its proof; the formal treatment starts in \wref{sec:prelim}.

\paragraph{The algorithm}
Given an instance~$A$, we first remove the sub-instances $(2)$, $(3,3)$ and $(3,6,6,6)$ as long as possible.
Every schedule for one of them leaves at most one of $2$, $3$ or $6$ consecutive days, respectively, for the other jobs.
So we lose nothing if we divide the other periods by $2$, $3$ or~$6$.
To what remains we apply the \emph{capacity test} of Kleinberg and Mishra~\cite{KleinbergMishra2026}.
Let the \emph{capacity} $\capa(B)$ of an instance $B$ be the largest fraction of idle days in a periodic schedule for~$B$.
For a constant~$\Lambda$, we accept if and only if
\[
	D(A_{>\Lambda})\;\le\;\capa(A_{\le\Lambda})\,.
\]
The number of possible lists $A_{\le\Lambda}$ is bounded by a constant, so their capacities can be stored in a table.

\begin{figure}[t]
	\centering
	\adjustbox{max width=\linewidth}{\includegraphics{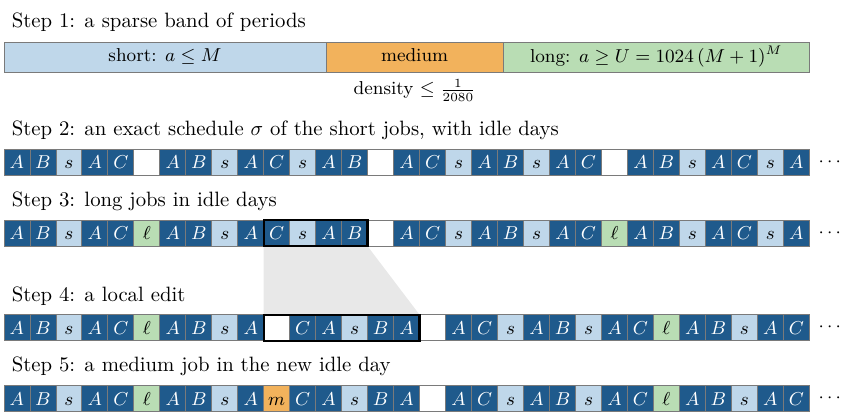}}
	\caption{%
		The construction for an instance with the core $(3,6,6)$, whose jobs are called $A$, $B$ and~$C$.
		The letters $s$, $\ell$ and $m$ stand for other short jobs, long jobs and medium jobs; empty cells are idle days.
		The marked stretch of four days is rewritten as six days, so all later days move by two.
		In the proof, there is one such edit in every $256$ days.%
	}
	\label{fig:overview}
\end{figure}

\paragraph{The proof}
It is easy to see that feasible instances pass the test.
For the converse, suppose that $A$ passes.
We construct a schedule for $\lfloor\frac54A\rfloor$ in five steps (\wref{fig:overview}).
Steps 1 to 3 and~5 follow the ideas of Kleinberg and Mishra.
Step~4 is new.
\begin{enumerate}
	\item \emph{A sparse band.}
		By the pigeonhole principle, there is a wide band of periods between two constants $M$ and~$U$ in which $A$ has density at most $\frac1{2080}$.
		Jobs below, in and above the band are called \emph{short}, \emph{medium} and \emph{long}.
	\item \emph{Short jobs.}
		The test provides an exact periodic schedule of the short jobs that has enough idle days for all other jobs.
		Its cycle is much shorter than the periods of the long jobs.
	\item \emph{Long jobs} are placed in the idle days.
		Their periods are so long that only the fraction of idle days matters.
		We use up at most half of their slack.
	\item \emph{Local edits.}
		Once every $256$ days, we rewrite a short stretch of the schedule so that it contains one more idle day.
		The jobs with the shortest periods, the \emph{core}, are rearranged inside the stretch.
		All other visits are delayed by at most four days.
	\item \emph{Medium jobs} are placed in the new idle days.
		This is possible because their density is so small.
\end{enumerate}

\paragraph{Why we need local edits}
Jobs with period $3$ gain nothing from the relaxation, so we cannot create an idle day by just waiting for a day.
The simplest example is a core with a single job $A$ of period~$3$.
Suppose that $A$ is visited on some day and that the next day is idle.
After this idle day, we insert \emph{two} days: a new idle day and an additional visit to~$A$.
In other words, we pay for the new idle day with an extra visit to the job that must not be late.
All later days move by two, which is harmless for jobs with periods at least~$8$.
If there are other jobs with periods between $4$ and~$7$, they have to be rearranged as well, and it is not clear that this is always possible.
But it is a finite question: it concerns $67$ cores with periods up to~$15$ and all their schedules.
We answer it with an exhaustive computer check, based on a certificate with $13{,}066$ rewriting rules (\wref{sec:finite}).

\section{Preliminaries}\label{sec:prelim}

\subsection{Schedules and Capacity}

Let $J$ be a finite set of jobs.
In this part, a \emph{schedule} is a map $\sigma\colon\N_0\to J\cup\{\none\}$.
It \emph{visits} job $\sigma(d)$ on day~$d$; if $\sigma(d)=\none$, day $d$ is \emph{idle}.
We say that $\sigma$ serves job $i$ \emph{within}~$b$ if every $b$ consecutive days contain a visit to~$i$, i.e., if its recurrence time is at most~$b$.
No job is served within~$0$.

An \emph{instance} $A=(a_i)_{i\in J}$ assigns a period $a_i$ to each job.
It is convenient to allow the period~$0$ as well, which makes an instance infeasible.
A schedule \emph{for} $A$ serves every job $i$ within~$a_i$, and $A$ is \emph{feasible} if there is one.
Decreasing a period or adding a job never makes an infeasible instance feasible.
Only the multiset of periods matters, so we write instances as lists.
We write $A\sqcup B$ for the union of two instances with disjoint job sets, and $A_{\le M}$ and $A_{>M}$ for the sub-instances of the jobs with period at most~$M$ and larger than~$M$.
Recall that $D(A)=\sum_i1/a_i$ is the density and that $\lfloor\alpha A\rfloor=(\lfloor\alpha a_i\rfloor)_{i\in J}$.

A schedule $\sigma$ is \emph{cyclic} with \emph{cycle length} $p\ge1$ if $\sigma(d+p)=\sigma(d)$ for all~$d$.
In a cyclic schedule for~$A$, consecutive visits to job $i$ are at most $a_i$ days apart, so each cycle contains at least $p/a_i$ of them.
Hence
\begin{equation}\label{eq:density}
	D(A)+\frac{\text{number of idle days per cycle}}p\;\le\;1\,.
\end{equation}
The \emph{capacity} $\capa(A)$ is the largest fraction of idle days in a cyclic schedule for~$A$, and $\capa(A)=-\infty$ if $A$ is infeasible.
By \wref{lem:short} below, the maximum exists.
By~\wref{eq:density}, $\capa(A)\le1-D(A)$.
The inequality is often strict: for example, $\capa(3,4)=\frac38<\frac5{12}$.

\begin{lemma}[Height and Periods]\label{lem:reduction}
	A schedule keeps bamboo $i$ at height at most $H$ on every day if and only if it serves $i$ within $\lfloor H/g_i\rfloor$.
\end{lemma}
\begin{proof}
	Let $b=\lfloor H/g_i\rfloor$.
	If $i$ is not cut on the days $P,\dots,P+b-1$, then its height on day $P+b$ is at least $(b+1)g_i>H$.
	Conversely, suppose that every $b$ consecutive days contain a cut of~$i$.
	On a day $d\ge b$, the last cut before $d$ was at most $b$ days ago, so the height is at most $bg_i\le H$.
	On a day $d<b$, it is at most $(d+1)g_i\le bg_i\le H$.
\end{proof}

\begin{lemma}[Gap Test to Approximation]\label{lem:gap}
	Let $T$ be a test for instances such that every feasible instance passes, and such that $\lfloor\alpha A\rfloor$ is feasible whenever $A$ passes.
	Let $g$ be growth rates and $A(H)=(\lfloor H/g_i\rfloor)_i$.
	Then there is an $H\ge1$ such that $A(H)$ passes and $A(H-1)$ does not.
	For every such $H$, we have $\OPT(g)\ge H$, and there is a schedule of height at most $\lfloor\alpha H\rfloor\le\alpha\,\OPT(g)$.
\end{lemma}
\begin{proof}
	All periods of $A(0)$ are $0$, so neither $A(0)$ nor its relaxation is feasible, and $A(0)$ does not pass.
	All periods of $A(n\max_ig_i)$ are at least $n$, so visiting the jobs in turn is a schedule, and the instance passes.
	Hence $H$ exists.
	The instance $A(H-1)$ is infeasible, so $\OPT(g)>H-1$ by \wref{lem:reduction}.
	Finally, $\bigl\lfloor\alpha\lfloor H/g_i\rfloor\bigr\rfloor\le\bigl\lfloor\lfloor\alpha H\rfloor/g_i\bigr\rfloor$, so a schedule for $\lfloor\alpha A(H)\rfloor$ has height at most $\lfloor\alpha H\rfloor$ by \wref{lem:reduction}.
\end{proof}

We find such an $H$ by bisection between $0$ and $n\max_ig_i$ with $O(\log(n\max_ig_i))$ tests.
This does not need monotonicity of the test: we only keep one height that fails and a larger one that passes.

\subsection{Short Cycles}

The following two lemmas are standard~\cite{HolteMokRosierTulchinskyVarvel1989,KleinbergMishra2026}.
We include the proofs because they are short.

\begin{lemma}[Closing a Cycle]\label{lem:loop}
	Let $\sigma$ be a schedule for an instance $A$ with all periods at most~$h$.
	Suppose that two days $P<Q$ see the same next $h$ days, i.e., $\sigma(P+k)=\sigma(Q+k)$ for $0\le k<h$.
	Then repeating the days $P,\dots,Q-1$ forever gives a cyclic schedule for $A$ with cycle length $Q-P$.
\end{lemma}
\begin{proof}
	Let $\rho$ be the resulting schedule.
	By assumption, the days $P,\dots,Q+h-1$ of $\sigma$ agree with the days $0,\dots,Q-P+h-1$ of~$\rho$.
	Every window of at most $h$ days of~$\rho$ can be shifted by a multiple of $Q-P$ so that it starts on one of the days $0,\dots,Q-P-1$.
	So it has the same content as some window of~$\sigma$.
\end{proof}

\begin{lemma}[Short Cycles]\label{lem:short}
	Let $A$ be an instance with $n$ jobs and all periods at most~$h$.
	\begin{thmenumerate}{lem:short}
		\item \label{lem:short-a} If $A$ is feasible, it has a cyclic schedule.
		\item \label{lem:short-b} If $A$ has a cyclic schedule in which a fraction $c$ of the days is idle, then it has one in which at least a fraction $c$ is idle and whose cycle length is at most $(n+1)^h$.
	\end{thmenumerate}
\end{lemma}
\begin{proof}
	There are at most $(n+1)^h$ possibilities for the content of $h$ consecutive days.
	(a)~So in a schedule for~$A$, two of the days $0,\dots,(n+1)^h$ see the same next $h$ days, and \wref{lem:loop} applies.
	(b)~Let the cycle length be $p>(n+1)^h$.
	Two of the days $0,\dots,p-1$ see the same next $h$ days, say $P<Q$.
	So do $Q$ and $P+p$.
	By \wref{lem:loop}, we can repeat the days $P,\dots,Q-1$, or the days $Q,\dots,P+p-1$.
	Together these are the $p$ days of one cycle, so in one of the two parts the fraction of idle days is at least~$c$.
	Its length is less than $p$, and we continue by induction.
\end{proof}

\subsection{Filling and Compressing}

\begin{figure}[t]
	\centering
	\adjustbox{max width=\linewidth}{\includegraphics{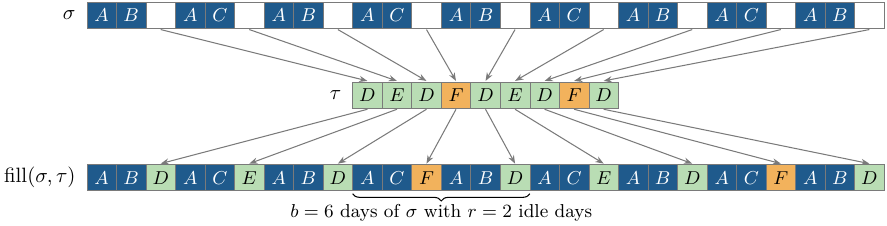}}
	\caption{%
		Filling the idle days of a schedule $\sigma$ for $(3,6,6)$ with a schedule $\tau$.
		Since $\tau$ serves $D$ within~$2$, and any $6$ consecutive days of $\sigma$ contain $2$ idle days, the result serves $D$ within~$6$ (\wref{lem:fill}).%
	}
	\label{fig:fill}
\end{figure}

Let $\idle_\sigma(d)$ be the number of idle days of $\sigma$ before day~$d$.
If $\sigma$ and $\tau$ are schedules for disjoint sets of jobs, we can put $\tau$ into the idle days of $\sigma$, in order: the schedule $\operatorname{fill}(\sigma,\tau)$ visits $\sigma(d)$ on every day $d$ that is not idle in~$\sigma$, and $\tau(\idle_\sigma(d))$ on every day $d$ that is idle in~$\sigma$; see \wref{fig:fill}.

\begin{lemma}[Filling]\label{lem:fill}
	Suppose that every $b$ consecutive days of $\sigma$ contain at least $r$ idle days, and that $\tau$ serves job $j$ within~$r$.
	Then $\operatorname{fill}(\sigma,\tau)$ serves $j$ within~$b$.
\end{lemma}
\begin{proof}
	The idle days among $b$ consecutive days of $\sigma$ receive at least $r$ consecutive days of~$\tau$.
\end{proof}

The next lemma goes in the other direction.
We say that a day of a schedule is \emph{free} of $K$ if no job of $K$ is visited on it.

\begin{lemma}[Compressing]\label{lem:compress}
	Let $K$ be an instance and $q\ge1$ such that, in every schedule for~$K$, any two days that are free of $K$ are at least $q$ days apart.
	If $K\sqcup B$ is feasible, then $\lfloor B/q\rfloor$ is feasible.
\end{lemma}
\begin{proof}
	Let $\sigma$ be a schedule for $K\sqcup B$, and let $d_0<d_1<\cdots$ be the days free of~$K$.
	(If there are only finitely many, then $B$ is empty.)
	Let $\sigma'(k)=\sigma(d_{k+1})$.
	Consider a job of $B$ with period~$b$, and a day $k_0$ of~$\sigma'$.
	The $b$ days after $d_{k_0}$ contain a visit to the job, on some day $d_k$ with $k>k_0$.
	Then $d_{k_0}+(k-k_0)q\le d_k\le d_{k_0}+b$, so $k-k_0\le\lfloor b/q\rfloor$.
	Hence $\sigma'$ visits the job on day $k-1$, which is one of the $\lfloor b/q\rfloor$ days starting with~$k_0$.
\end{proof}

\subsection{Packing}

We need three sufficient conditions for feasibility.
The first two are well known~\cite{HolteMokRosierTulchinskyVarvel1989}.
Results like the third are known, too, with better constants~\cite{ChanChin1993,KawamuraKobayashiKusano2025}, but the version below has a short proof that is easy to formalize.

\begin{figure}[t]
	\centering
	\adjustbox{max width=\linewidth}{\includegraphics{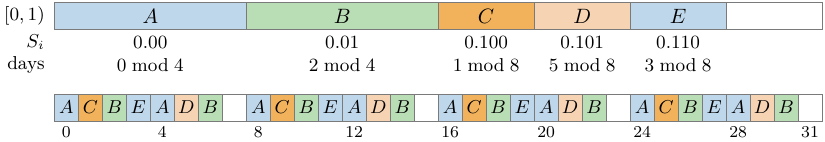}}
	\caption{%
		\wref{lem:powers} for the periods $(4,4,8,8,8)$ of the jobs $A,\dots,E$.
		The jobs occupy consecutive intervals of length $1/\text{period}$ in $[0,1)$.
		The binary digits of the left ends $S_i$, in reversed order, are the residue classes of the days.
		Below: the days $0$ to~$31$ of the schedule.%
	}
	\label{fig:packing}
\end{figure}

\begin{lemma}[Powers of Two]\label{lem:powers}
	If all periods are powers of two and the density is at most~$1$, the instance is feasible.
\end{lemma}
\begin{proof}
	Let the periods be $2^{e_1},\dots,2^{e_n}$ with $e_1\le\cdots\le e_n$, and let $S_i=\sum_{h<i}2^{-e_h}$.
	Then $S_i\le1-2^{-e_i}$ is a multiple of $2^{-e_i}$, so it has a binary expansion $0.b_1b_2\dots b_{e_i}$.
	Visit job $i$ on all days $d\equiv b_1+2b_2+\cdots+2^{e_i-1}b_{e_i}\pmod{2^{e_i}}$, i.e., on the days whose last $e_i$ binary digits, read from right to left, are $b_1\dots b_{e_i}$ (\wref{fig:packing}).
	If job $i$ and an earlier job $h<i$ were visited on the same day, then the first $e_h$ digits of $S_h$ and $S_i$ would agree.
	This contradicts $S_i\ge S_h+2^{-e_h}$.
\end{proof}

\begin{lemma}[Density 1/2]\label{lem:half}
	If the density is at most $\frac12$, the instance is feasible.
\end{lemma}
\begin{proof}
	Round every period down to a power of two.
	This at most doubles the density.
\end{proof}

\begin{figure}[t]
	\centering
	\adjustbox{max width=\linewidth}{\includegraphics{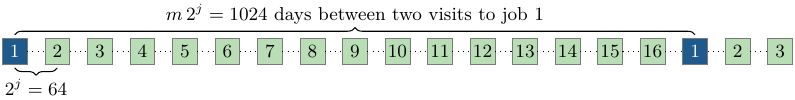}}
	\caption{%
		A virtual job in the proof of \wref{lem:large}: a job with period $64$ hands its visits in turn to $16$ jobs with periods at least $1024$.%
	}
	\label{fig:groups}
\end{figure}

\begin{lemma}[Large Periods]\label{lem:large}
	If all periods are at least $1024$ and the density is at most $\frac9{10}$, the instance is feasible.
\end{lemma}
\begin{proof}
	We replace groups of jobs by single \emph{virtual} jobs whose periods are powers of two (\wref{fig:groups}).
	Let $L$ be the list of remaining jobs, sorted by period, let $X$ be the list of virtual jobs created so far, and let $R$ be a lower bound for the periods in~$L$.
	We maintain
	\begin{equation}\label{eq:potential}
		D(X)+\tfrac{17}{16}\Bigl(D(L)+\frac{32}R\Bigr)\;\le\;1
	\end{equation}
	as long as $L$ is not empty, and $D(X)\le1$ at the end.
	Initially $X$ is empty and $R=1024$, and $\frac{17}{16}(\frac9{10}+\frac1{32})<1$.

	In each step, let $r$ be the smallest period in~$L$, let $j$ be the integer with $16\cdot2^j\le r<32\cdot2^j$, and let $m=\lfloor r/2^j\rfloor\in\{16,\dots,31\}$.
	Move the first $m$ jobs of $L$ (all of them, if there are fewer) into a group, and add a virtual job with period $2^j$ to~$X$.
	If the virtual job is served within~$2^j$, then we can hand its visits to the jobs of the group in turn.
	This serves each of them within $m2^j\le r$, which is at most its period.

	To see that \wref{eq:potential} is maintained, note that $2^{-j}<\frac{m+1}r\le\frac{17}{16}\cdot\frac mr$.
	If $L$ is empty after the step, then $D(X)$ has increased by $2^{-j}<\frac{m+1}r\le\frac{32}R$, so $D(X)\le1$ by \wref{eq:potential}.
	Otherwise, let $R'\ge r$ be the smallest remaining period.
	We removed $m$ jobs with periods at most~$R'$, so $D(L)+\frac{32}R$ decreases by at least
	\[
		\frac m{R'}+\frac{32}r-\frac{32}{R'}\;=\;\frac{32}r-\frac{32-m}{R'}\;\ge\;\frac mr\,,
	\]
	and the left-hand side of~\wref{eq:potential} does not increase.

	At the end, $D(X)\le1$, and \wref{lem:powers} gives a schedule for the virtual jobs.
\end{proof}

\section{The Algorithm for Pinwheel Scheduling}\label{sec:algorithm}

\begin{figure}[t]
	\centering
	\adjustbox{max width=\linewidth}{\includegraphics{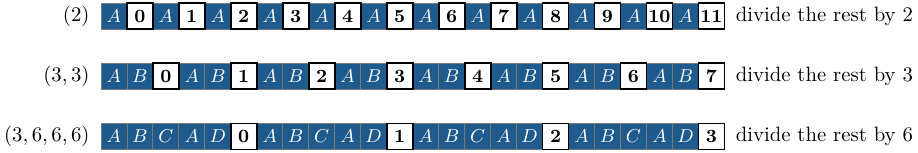}}
	\caption{%
		The three eliminations.
		The jobs of the removed sub-instance follow a fixed pattern; the numbered days form the calendar of the remaining jobs, which is slower by a factor of $2$, $3$ or~$6$.%
	}
	\label{fig:eliminations}
\end{figure}

Let $\Lambda$ be a constant.
The following test is applied to an instance~$A$.
\begin{enumerate}[label=\textbf{T\arabic*.},leftmargin=3em]
	\item If $A$ contains the period $2$, remove one job with period $2$, replace each remaining period $a$ by $\lfloor a/2\rfloor$, and start again.
	\item Otherwise, if $A$ contains $(3,3)$, remove these two jobs, replace each remaining period $a$ by $\lfloor a/3\rfloor$, and start again.
	\item Otherwise, if $A$ contains $(3,6,6,6)$, remove these four jobs, replace each remaining period $a$ by $\lfloor a/6\rfloor$, and start again.
	\item Otherwise, accept if and only if $D(A_{>\Lambda})\le\capa(A_{\le\Lambda})$.
\end{enumerate}
We call T1 to T3 \emph{eliminations} (\wref{fig:eliminations}) and T4 the \emph{capacity test} with cutoff~$\Lambda$.
An instance is \emph{reduced} if no elimination applies.
So a reduced instance has no period~$2$ and at most one period~$3$, and if it has a period~$3$, it has at most two periods~$6$.
The test terminates because every elimination removes a job.

\begin{figure}[t]
	\centering
	\adjustbox{max width=\linewidth}{\includegraphics{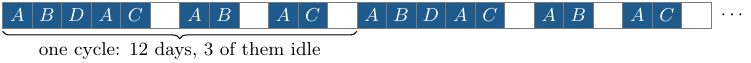}}
	\caption{%
		The capacity test for \wref{exm:algorithm}.
		This cyclic schedule for $(3,6,6,12)$ has the largest possible fraction of idle days, $\frac3{12}=\frac14$.
		The density of all other jobs must not be larger.%
	}
	\label{fig:capacity}
\end{figure}

\begin{example}\label{exm:algorithm}
	Let $A=(2,6,12,12,24,100)$.
	T1 removes the job with period $2$ and leaves $(3,6,6,12,50)$, which is reduced.
	With the cutoff~$12$, for illustration, the capacity test compares $D(50)=\frac1{50}$ with $\capa(3,6,6,12)=\frac14$ (\wref{fig:capacity}) and accepts.
	So $\rx A=(2,7,15,15,30,125)$ should be feasible, and it is.

	For $A=(2,3,m)$, T1 leaves $(1,\lfloor m/2\rfloor)$.
	A job with period~$1$ leaves no idle days, so its capacity is~$0$, and the test rejects for every~$m$.
	The density of~$A$ tends to $\frac56\approx0.833$ for $m\to\infty$ and does not reveal that $A$ is infeasible.
\end{example}

To fix the cutoff, let $M_0=520$, $M_{j+1}=1024\,(M_j+1)^{M_j}$, and $\Lambda=M_{2080}$.

\begin{theorem}[Gap Theorem]\label{thm:gap}
	Let $A$ be an instance.
	\begin{thmenumerate}{thm:gap}
		\item \label{thm:gap-a} If $A$ is feasible, the test accepts $A$.
			This holds for every cutoff.
		\item \label{thm:gap-b} If the test with cutoff $\Lambda=M_{2080}$ accepts $A$, then $\lfloor\frac54A\rfloor$ is feasible.
	\end{thmenumerate}
\end{theorem}

We prove part~(a) in \wref{sec:accepted} and part~(b) in \wref[Sections]{sec:relaxed} to~\ref{sec:finite}.
By the following lemma, \wref{thm:gap} implies \wref{thm:gapalg}.
Together with \wref{lem:gap}, it also implies the part of \wref{thm:main} about the value $H'=\lfloor\frac54H\rfloor$.
We discuss the computation of the schedule in \wref{sec:online}.

\begin{lemma}[Running Time]\label{lem:time}
	For periods in binary, the test runs in polynomial time.
\end{lemma}
\begin{proof}
	There are at most $n$ eliminations, each with $O(n)$ arithmetic operations.
	For the capacity test, the constant $\Lambda$ fixes a table of all feasible instances with periods at most~$\Lambda$, together with their capacities.
	This table is finite, because such an instance has at most $\Lambda$ jobs by~\wref{eq:density}, and it can be computed because of \wref{lem:short}.
	So the capacity test looks up $A_{\le\Lambda}$ in the table, rejects if it is not there, and otherwise compares a sum of at most $n$ fractions with a constant.
\end{proof}

\section{Feasible Instances Are Accepted}\label{sec:accepted}

\begin{lemma}[Rigid Sub-Instances]\label{lem:rigid}
	Let $(K,q)$ be one of $((2),2)$, $((3,3),3)$ and $((3,6,6,6),6)$.
	In every schedule for~$K$, any two days that are free of $K$ are at least $q$ days apart.
\end{lemma}
\begin{proof}
	All periods in $K$ divide~$q$, so every $q$ consecutive days contain at least $q\cdot D(K)=q-1$ visits to jobs of~$K$.
	This leaves at most one free day.
\end{proof}

\begin{lemma}[Monotonicity of the Capacity]\label{lem:mono}
	For $M\le L$, we have $\capa(A_{\le M})\ge\capa(A_{\le L})+\sum_{M<a_i\le L}\frac1{a_i}$.
\end{lemma}
\begin{proof}
	Take a cyclic schedule for $A_{\le L}$ with $\capa(A_{\le L})\cdot p$ idle days per cycle of length~$p$, and make all visits to jobs with periods larger than $M$ idle.
	Each of these jobs had at least $p/a_i$ visits per cycle.
\end{proof}

\begin{proofof}{\wref{thm:gap-a}}
	By \wref[Lemmas]{lem:rigid} and~\ref{lem:compress}, the eliminations preserve feasibility.
	So we may assume that $A$ is reduced and feasible.
	Let $L\ge\Lambda$ be at least as large as all periods.
	By \wref{lem:short-a}, $\capa(A_{\le L})=\capa(A)\ge0$, and \wref{lem:mono} with $M=\Lambda$ gives $\capa(A_{\le\Lambda})\ge D(A_{>\Lambda})$.
\end{proofof}

\section{Accepted Instances Are Feasible After Relaxation}\label{sec:relaxed}

\subsection{Undoing the Eliminations}

\begin{lemma}[Undoing an Elimination]\label{lem:undo}
	Let $(K,q)$ be as in \wref{lem:rigid}.
	If $\rx{\lfloor B/q\rfloor}$ is feasible, then so is $\rx{(K\sqcup B)}$.
\end{lemma}
\begin{proof}
	Let $\tau$ be a schedule for $\rx{\lfloor B/q\rfloor}$.
	We put $\tau$ on the days $q-1,2q-1,3q-1,\dots$ and repeat a fixed pattern on the other days (\wref{fig:eliminations}).
	The patterns are \texttt{A*}, \texttt{AB*} and \texttt{ABCAD*}, where \texttt{*} is a day of~$\tau$.
	They serve the jobs of $K$ within 2, within 3, and within 3 and 6, respectively.
	A job of $B$ with period $b$ is served within $q\rx{\lfloor b/q\rfloor}\le\rx b$.
\end{proof}

By \wref{lem:undo} and induction, it suffices to prove \wref{thm:gap-b} for reduced instances.
So for the rest of this section, let $A$ be a reduced instance with
\begin{equation}\label{eq:test}
	D(A_{>\Lambda})\;\le\;\capa(A_{\le\Lambda})\,.
\end{equation}
In particular, $D(A)\le1$ by~\wref{eq:density}.
We construct a schedule for $\rx A$.

\subsection{The Construction}\label{sec:construction}

\paragraph{Step 1: a sparse band}
The $2080$ open intervals $(M_j,M_{j+1})$ with $0\le j<2080$ are disjoint, and $D(A)\le1$.
So there is a $j$ such that the periods $a_i$ with $M_j<a_i<M_{j+1}$ have density at most $\frac1{2080}$.
Fix this~$j$, and let $M=M_j$ and $U=M_{j+1}=1024(M+1)^M$.
We call a job \emph{short} if its period is at most~$M$, \emph{long} if its period is at least~$U$, and \emph{medium} otherwise.

\paragraph{Step 2: an exact schedule of the short jobs}
By \wref{eq:test} and \wref{lem:mono}, $D(A_{>M})\le\capa(A_{\le M})$.
There are at most $M$ short jobs, because each has density at least~$\frac1M$.
So by \wref{lem:short-b}, there is a cyclic schedule $\sigma$ for the short jobs with a cycle length $p\le(M+1)^M$ and $s$ idle days per cycle, such that
\begin{equation}\label{eq:s}
	s\;\ge\;p\cdot D(A_{>M})\,.
\end{equation}
Note that $U\ge1024p$.
If $s=0$, there are no medium and no long jobs, and $\sigma$ is a schedule for $A$ and thus for $\rx A$.
So let $s\ge1$.
Then no job has period~$1$, because $\sigma$ has idle days.
No job has period~$2$, because $A$ is reduced.
So all periods are at least~$3$.

\paragraph{Step 3: the long jobs}
For a long job $i$, let $k_i=\lfloor\frac{9a_i}{8p}\rfloor$ and $r_i=k_is$.
From $a_i\ge1024p$ we get $k_i\ge1152$, so $r_i\ge1024$.
Moreover, $9a_i<8p(k_i+1)$ implies $a_i\le\frac9{10}k_ip$, since $80(k_i+1)\le81k_i$.
With \wref{eq:s}, we obtain
\[
	\sum_{i\text{ long}}\frac1{r_i}\;\le\;\frac9{10}\cdot\frac ps\sum_{i\text{ long}}\frac1{a_i}\;\le\;\frac9{10}\,.
\]
By \wref{lem:large}, there is a schedule $\tau$ that serves every long job $i$ within~$r_i$.
Let $y=\operatorname{fill}(\sigma,\tau)$.
Every $k_ip$ consecutive days contain exactly $k_is=r_i$ idle days of~$\sigma$.
So by \wref{lem:fill}, $y$ serves the long job $i$ within $k_ip\le\frac98a_i$.
The short jobs are served exactly as in~$\sigma$.

\paragraph{Step 4: local edits}
We choose a set $C$ of short jobs, the \emph{core}, and a number $t$, the \emph{budget}.
If there is no period~$3$, we choose $C=\varnothing$ and $t=1$.
Otherwise, there is exactly one period~$3$, and we proceed as follows.
\begin{center}
	\small
	\begin{tabular}{@{}lll@{}}
		\toprule
		condition & core $C$ & $t$\\
		\midrule
		the periods at most $7$ are not exactly $(3,6,6)$ & all jobs with periods at most $7$ & $2$\\
		otherwise, if some period is in $\{8,\dots,11\}$ & all jobs with periods at most $11$ & $3$\\
		otherwise, if some period is in $\{12,\dots,15\}$ & $(3,6,6)$ and one such job & $3$\\
		otherwise & $(3,6,6)$ & $4$\\
		\bottomrule
	\end{tabular}
\end{center}
All core jobs are short, because $M\ge520$.
In every case, all jobs outside of the core have periods at least~$4t$, so they can afford a delay of $t$ days.
The following proposition summarizes the effect of the edits.
We prove it in \wref{sec:edits}.

\begin{proposition}[Local Edits]\label{pro:edits}
	There is a schedule $y'$ of the short and long jobs with the following properties.
	\begin{enumerate}[label=(\roman*)]
		\item Every core job with period $c$ is served within $\rx c$.
		\item If $y$ serves a non-core job within $b\le60$, then $y'$ serves it within $b+t$.
		\item If $y$ serves a non-core job within $b$, then $y'$ serves it within $b+\lfloor b/64\rfloor+12$.
		\item There is a sequence $z_0<z_1<\cdots$ of idle days of $y'$ such that every $520$ consecutive days contain at least one of them.
	\end{enumerate}
\end{proposition}

\paragraph{Step 5: the medium jobs}
For a medium job~$i$, let $r_i=\lfloor a_i/520\rfloor$.
Since $a_i>M\ge520$, we have $r_i\ge1$ and $a_i<520(r_i+1)\le1040r_i$.
So
\[
	\sum_{i\text{ medium}}\frac1{r_i}\;\le\;1040\sum_{i\text{ medium}}\frac1{a_i}\;\le\;\frac{1040}{2080}\;=\;\frac12\,,
\]
and \wref{lem:half} gives a schedule $\tau'$ that serves every medium job $i$ within~$r_i$.
The final schedule visits $\tau'(f)$ on day $z_f$, for every $f\ge0$, and agrees with $y'$ on all other days.
By property~(iv), every $520r_i$ consecutive days contain at least $r_i$ consecutive elements of the sequence $z_0,z_1,\dots$ So the medium job $i$ is served within $520r_i\le a_i$.

\paragraph{Conclusion}
It remains to check that every job is served within its relaxed period.
\begin{itemize}
	\item Core jobs: by property~(i).
	\item Other short jobs with period $a\le60$: they are served within $a+t\le a+\lfloor\frac a4\rfloor=\rx a$ by property~(ii), since $a\ge4t$.
	\item Short jobs with period $a\ge61$: they are served within $a+\lfloor\frac a{64}\rfloor+12$ by property~(iii).
		This is at most $\rx a$, since $\frac a4-\frac a{64}=\frac{15}{64}a\ge13$.
	\item Medium jobs: they are served within $a$.
	\item Long jobs: $y$ serves them within $b\le\frac98a$, so $y'$ serves them within $\frac{65}{64}\cdot\frac98a+12=\frac{585}{512}a+12$ by property~(iii).
		This is at most $\rx a$, since $\frac54a-\frac{585}{512}a=\frac{55}{512}a\ge13$ for $a\ge1024$.
\end{itemize}
This proves \wref{thm:gap-b}, except for \wref{pro:edits}.\proofend

\section{Local Edits}\label{sec:edits}

\subsection{Rewriting a Stretch of a Core Schedule}

Let $C$ be the core and $t$ the budget from Step~4.
Let $x$ be the schedule that we obtain from $\sigma$ by making all visits to jobs outside of the core idle.
It is a cyclic schedule for~$C$ with at least one idle day.

We rewrite a stretch of $x$ as a word of \emph{cells}.
A cell is either a job of~$C$, or $\old_u$ for some number~$u$, or $\free$.
The cell $\old_u$ stands for whatever happens on day $u$ of the stretch, and $\free$ stands for a new idle day.

\begin{definition}[Edit]\label{def:edit}
	Let $q,l\ge0$.
	An \thmemph{edit} of the days $q,\dots,q+l-1$ of $x$ with budget $t$ is a word $w=w_0\dots w_{l'-1}$ of cells, where all $\old_u$ in $w$ have $0\le u<l$ and $x(q+u)=\none$, such that the following holds.
	\begin{enumerate}[label=(E\arabic*)]
		\item $l\le l'\le l+t$.
		\item $w$ contains $\free$.
		\item For every $u<l$ with $x(q+u)=\none$, the cell $\old_u$ occurs in $w$ at one of the positions $u,\dots,u+t$.
		\item Consider the schedule that we obtain from $x$ by replacing the days $q,\dots,q+l-1$ by $w$, where $\old_u$ and $\free$ are idle days.
			It serves every job of $C$ with period $c$ within $\rx c$.
	\end{enumerate}
\end{definition}

If $C=\varnothing$ and $t=1$, we can insert the word $\free$ with $l=0$ anywhere.
In the other cases, we use the following statement, which is the finite part of our proof.
The pairs $(C,t)$ that can occur in Step~4 are listed in \wref{app:cores}.
There are $67$ of them.

\begin{proposition}[Finite Statement]\label{pro:finite}
	Let $(C,t)$ be one of the pairs in \wref{app:cores}, and let $x$ be a cyclic schedule for $C$ with at least one idle day.
	Every $192$ consecutive days of $x$ contain a stretch that has an edit with budget~$t$.
\end{proposition}

\begin{figure}[t]
	\centering
	\adjustbox{max width=\linewidth}{\includegraphics{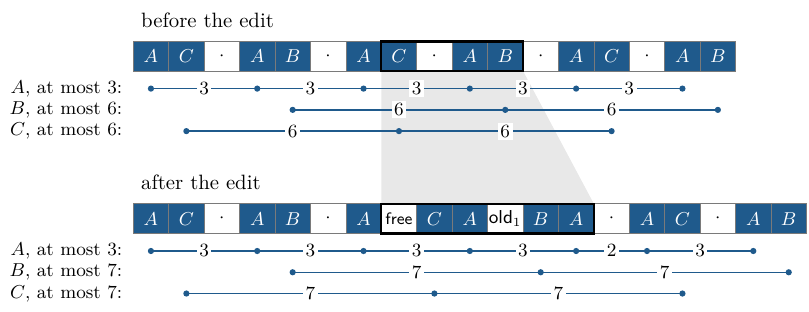}}
	\caption{%
		An edit for the core $(3,6,6)$ with jobs $A$, $B$, $C$.
		The relaxed periods are $3$, $7$ and~$7$.
		Dots are days that are idle in the core schedule; they may carry other jobs.
		Below each schedule, the numbers give the distances between consecutive visits.
		The stretch $C\,\cdot\,A\,B$ is replaced by $\free\,C\,A\,\old_1\,B\,A$.%
	}
	\label{fig:edit}
\end{figure}

\begin{example}\label{exm:edits}
	Let $C=(3)$ and $t=2$.
	Suppose that $A$ is visited on day $q-1$, and that day $q$ is idle in~$x$.
	Then $\old_0\,\free\,A$ is an edit of day~$q$: it is longer by two days, the gap before the new visit has length~$3$, and the next visit in $x$ is at most two days after day~$q$.
	\wref{fig:edit} shows an edit for the core $(3,6,6)$.
	The visits to job $A$ cannot be moved apart, so there is one visit more.
	The jobs $B$ and $C$ use their slack of one day.
\end{example}

We now transfer an edit from $x$ to the schedule $y$ of Step~3.
On the days when $x$ visits a core job, $y$ visits the same job.
On all other days, $y$ visits a non-core job or is idle.
Given an edit $w$ of the days $q,\dots,q+l-1$ of~$x$, let $e$ be the schedule that we obtain from $y$ by replacing the days $q,\dots,q+l-1$ by the following days: a core job in $w$ stands for a visit to this job, $\old_u$ stands for a copy of day $q+u$ of~$y$, and $\free$ stands for an idle day.
We say that $e$ is obtained from $y$ by a \emph{local edit}.

\begin{lemma}[Effect of a Local Edit]\label{lem:transfer}
	Let $e$ be obtained from $y$ by a local edit of the days $q,\dots,q+l-1$ with budget~$t$.
	\begin{thmenumerate}{lem:transfer}
		\item \label{lem:transfer-a} The schedule $e$ serves every core job with period $c$ within $\rx c$.
		\item \label{lem:transfer-b} If $y$ visits a non-core job on day~$d$, then $e$ visits it on one of the days $d,\dots,d+t$.
		\item \label{lem:transfer-c} If $y$ serves a non-core job within $b$, then $e$ serves it within $b+t$.
	\end{thmenumerate}
\end{lemma}
\begin{proof}
	(a) holds by (E4), because the visits to core jobs in $e$ are the same as in the edited version of~$x$.
	For (b), note that days before $q$ stay where they are.
	Days $d\ge q+l$ move by $l'-l\in\{0,\dots,t\}$ by (E1).
	A visit on day $d=q+u$ with $u<l$ to a non-core job is copied to one of the days $q+u,\dots,q+u+t$ by (E3), since $x(q+u)=\none$.
	(c)~follows from~(b).
\end{proof}

\subsection{One Edit per Frame}

\begin{figure}[t]
	\centering
	\adjustbox{max width=\linewidth}{\includegraphics{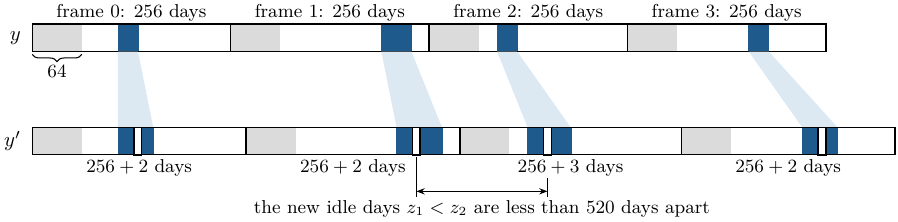}}
	\caption{%
		One local edit per frame.
		The dark stretch lies in the last $192$ days of its frame, so the gray days, the first $64$ of every frame, are never edited.
		A block is up to four days longer than its frame, and the delays add up.
		The widths of the edits are exaggerated.%
	}
	\label{fig:frames}
\end{figure}

\begin{proofof}{\wref{pro:edits}}
	We divide $y$ into \emph{frames} of $256$ days (\wref{fig:frames}): frame $f$ consists of the days $256f,\dots,256f+255$.
	By \wref{pro:finite}, we can choose, for every~$f$, a local edit whose stretch lies in the last $192$ days of frame~$f$.
	Let $e_f$ be the schedule that we obtain from $y$ by performing only this edit.
	The frame with the edit becomes a \emph{block} of length $\lambda_f\in\{256,\dots,256+t\}$, which consists of the days $256f,\dots,256f+\lambda_f-1$ of~$e_f$.
	Let $y'$ be the concatenation of the blocks $0,1,2,\dots$ Block $f$ starts on day $T_f=\sum_{h<f}\lambda_h$ of~$y'$.

	The first $64$ days of a frame are not edited.
	So after the end of block~$f$, the schedules $e_f$ and $y'$ both continue with the same $64$ days, namely the days $256(f+1),\dots,256(f+1)+63$ of~$y$.
	Hence
	\begin{equation}\label{eq:key}
		y'(T_f+k)\;=\;e_f(256f+k)\qquad\text{for all }0\le k<\lambda_f+64\,.
	\end{equation}

	\emph{Properties (i) and (ii).}
	Consider a window of at most $64$ days of $y'$ that starts in block~$f$.
	By \wref{eq:key}, it is also a window of~$e_f$.
	By \wref{lem:transfer}, $e_f$ serves core jobs within $\rx c\le\rx{15}=18$ days, and non-core jobs that $y$ serves within $b\le60$ within $b+t\le64$ days.

	\emph{Property (iii).}
	Let $P$ be a day in block $f$ of~$y'$, and let $Q=256f+(P-T_f)$.
	Suppose that $y$ serves a non-core job within~$b$.
	Then $y$ visits this job on some day $d\in\{Q,\dots,Q+b-1\}$.
	Let $f+h$ be the frame that contains~$d$; then $h\ge0$.
	By \wref{lem:transfer-b}, $e_{f+h}$ visits the job on a day $d'\in\{d,\dots,d+t\}$, and by \wref{eq:key}, $y'$ visits it on day
	\[
		T_{f+h}+d'-256(f+h)\;=\;P+(d'-Q)+\bigl(T_{f+h}-T_f-256h\bigr)\,.
	\]
	The last term is between $0$ and $4h$, because blocks have between $256$ and $260$ days.
	From $256h\le d-256f\le(P-T_f)+b-1\le258+b$ we get $4h\le\lfloor(258+b)/64\rfloor\le\lfloor b/64\rfloor+5$.
	So $y'$ visits the job on one of the days $P,\dots,P+b+\lfloor b/64\rfloor+8$.

	\emph{Property (iv).}
	Let $z_f$ be the day of $y'$ that corresponds to the first cell $\free$ in the edit of frame~$f$.
	Let $P$ be a day in block~$f$.
	Then $z_{f+1}$ lies in block $f+1$, so $P<z_{f+1}<T_{f+2}\le T_f+520\le P+520$.
\end{proofof}

\section{The Finite Statement}\label{sec:finite}

We now describe how we proved \wref{pro:finite} by computer.

\subsection{States and Rules}

Let $C$ be a core with periods $c_1,\dots,c_k$, and let $x$ be a cyclic schedule for~$C$.
Since $x$ is cyclic, we may extend it to negative days.
The \emph{state} of $x$ before day $d$ is the vector $v=(v_1,\dots,v_k)$ of \emph{ages}, where $d-1-v_j$ is the last day before day $d$ on which job $j$ is visited.
A day increases all ages by one, except that the age of the visited job becomes~$0$.
The schedule $x$ serves every job within its period if and only if $v_j<c_j$ holds for all $j$ before every day.
So we can view $x$ as a closed walk in a finite directed graph, whose vertices are the vectors $v$ with $0\le v_j<c_j$ and whose edges are labeled with a core job or with an idle day.
Let $G_C$ be the graph that remains if we repeatedly remove vertices without incoming or without outgoing edges.
Since a closed walk can be continued forever in both directions, all states of $x$ are vertices of~$G_C$.
The largest of these graphs for our $67$ cores has $1{,}128$ vertices.

The following lemma allows us to check condition (E4) by looking at the stretch only.
For a word $w$ of cells and a state~$v$, let $v\cdot w$ be the vector of ages that we reach from $v$ by reading~$w$, where $\old_u$ and $\free$ count as idle days.

\begin{lemma}[Checking an Edit]\label{lem:local}
	Suppose that $x$ is in state $v$ before day~$q$ and in state $v'$ before day $q+l$.
	Let $w$ be a word of cells that satisfies (E1) to~(E3) for the days $q,\dots,q+l-1$.
	If
	\begin{thmenumerate}{lem:local}
		\item \label{lem:local-a} while we read $w$ from state~$v$, the age of every core job $j$ stays below $\rx{c_j}$, and
		\item \label{lem:local-b} the final ages $v''=v\cdot w$ satisfy $v''_j+c_j\le v'_j+\rx{c_j}$ for every core job~$j$,
	\end{thmenumerate}
	then $w$ is an edit of the days $q,\dots,q+l-1$ with budget~$t$.
\end{lemma}
\begin{proof}
	As above, we extend $x$ to negative days.
	We have to show that consecutive visits to core job $j$ in the edited schedule are at most $\rx{c_j}$ days apart.
	This holds before the stretch, because $x$ is a schedule for~$C$.
	It holds up to the last visit in the stretch by~(a).
	In~$x$, let day $q+l+\delta$ be the first visit to $j$ after the stretch.
	The previous visit was $v'_j+1+\delta$ days earlier, so $v'_j+1+\delta\le c_j$.
	In the edited schedule, the distance is $v''_j+1+\delta\le v''_j+c_j-v'_j\le\rx{c_j}$ by~(b).
\end{proof}

\begin{figure}[t]
	\centering
	\adjustbox{max width=\linewidth}{\includegraphics{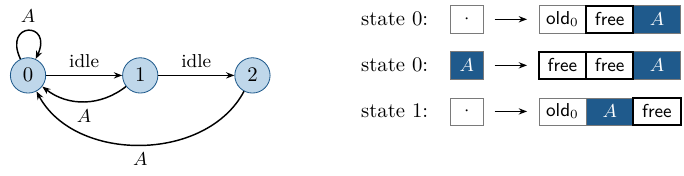}}
	\caption{%
		The core $(3)$.
		Left: the graph of states; the state is the number of days since the last visit to~$A$.
		Right: the three rules of the certificate.
		A dot is an idle day.%
	}
	\label{fig:core3}
\end{figure}

\begin{example}[The core $(3)$]\label{exm:core3}
	\wref{fig:core3} shows the graph $G_C$ for $C=(3)$.
	The certificate has three rules for this core.
	In state~$0$, both possible days have a rule.
	In state~$1$, only the idle day has one; if $A$ is visited instead, the next state is~$0$.
	In state~$2$, $A$ must be visited, and again the next state is~$0$.
	So any two consecutive days contain the left-hand side of a rule.
\end{example}

\subsection{The Certificate}

In general, the certificate consists of a finite set $\mathcal R(v)$ of \emph{rules} for every core $C$ and every vertex $v$ of~$G_C$.
A rule $u\to w$ consists of the labels $u$ of a walk that starts in~$v$, and of a word $w$ of cells.
The checking program does the following for every core.
\begin{enumerate}
	\item It computes $G_C$.
		If no edge of $G_C$ is labeled as idle, then no cyclic schedule for $C$ has an idle day, and there is nothing to show.
		This is the case for $32$ of the $67$ cores.
	\item Otherwise, it checks for every vertex $v$ and every rule $u\to w$ in $\mathcal R(v)$ that $w$ satisfies the conditions (E1) to~(E3) and those of \wref{lem:local}, where $v'$ is the state that we reach from $v$ by reading~$u$.
	\item It checks for every vertex $v$ that every walk of $131$ steps from $v$ contains the left-hand side of a rule, i.e., that there are a vertex $v_1$ on the walk and a rule $u\to w$ in $\mathcal R(v_1)$ such that the walk continues from $v_1$ with~$u$ and completes $u$ within the $131$ steps.
\end{enumerate}
The certificate has $13{,}066$ rules, whose left-hand sides have at most $32$ days.
If the program accepts, then every $131$ consecutive days of a cyclic schedule with an idle day contain a stretch that has an edit.
This is slightly stronger than \wref{pro:finite}.

We verified the finite statement in three ways that share at most the certificate: with the program just described, with a search program that does not use the certificate, and inside of Lean (\wref{app:formal}).
The first two programs take a few seconds and less than two minutes.
A fourth program, which belongs to the separate proof by ChatGPT Astra (\wref{sec:ai}) and searches for edits without a certificate, finds the same $67$ cases, $32$ of them without idle days, and the same largest graph among the other~$35$.
\wref{app:cores} lists all cores and the size of the check for each of them.

\section{Computing the Schedule}\label{sec:online}

\begin{figure}[t]
	\centering
	\adjustbox{max width=\linewidth}{\includegraphics{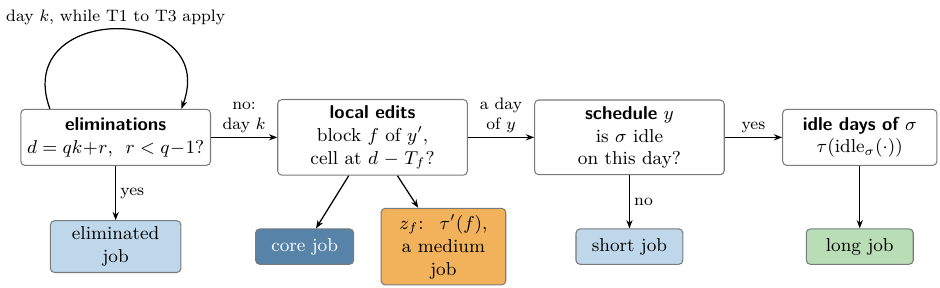}}
	\caption{%
		Which bamboo is cut on day $d$?
		Every step computes a day of a simpler schedule from a day of the previous one.
		The symbols are those of \wref[Sections]{sec:relaxed} and~\ref{sec:edits}.%
	}
	\label{fig:lookup}
\end{figure}

We now complete the proof of \wref{thm:main}.
Let $H$ be the height found by bisection, so that the test accepts $A(H)$ and rejects $A(H-1)$, and let $H'=\lfloor\frac54H\rfloor$.
By \wref{lem:gap}, a schedule for $\rx{A(H)}$ has height at most~$H'$.
We show that the schedule that we constructed in \wref[Sections]{sec:relaxed} and~\ref{sec:edits} can be evaluated quickly on any given day~$d$ (\wref{fig:lookup}).
By ``constant'' we mean a quantity that depends only on~$\Lambda$.

\paragraph{Eliminations}
If the test eliminates a sub-instance, the proof of \wref{lem:undo} combines a fixed pattern of length $q\in\{2,3,6\}$ with the schedule for the smaller instance.
To evaluate day~$d$, write $d=qk+r$ with $0\le r<q$.
If $r<q-1$, the pattern gives the answer.
Otherwise we evaluate day $k$ of the schedule for the smaller instance.
There are at most $n$ such steps.

\paragraph{Short jobs}
For a reduced instance, we determine the band of Step~1 from the $2080$ densities.
The table that belongs to the constant $\Lambda$ contains, for every possible list $A_{\le M}$, the cyclic schedule $\sigma$ of Step~2.
So we can evaluate $\sigma(d)$ and
\[
	\idle_\sigma(d)\;=\;\lfloor d/p\rfloor\cdot s+\idle_\sigma(d\bmod p)
\]
with a constant number of arithmetic operations.

\paragraph{Long and medium jobs}
The proof of \wref{lem:large} is a greedy algorithm that forms at most $n$ groups.
For each group we store its members and the residue class modulo a power of two that \wref{lem:powers} assigns to its virtual job.
This residue is the reversed binary expansion of a partial sum, so it can be computed in polynomial time.
To evaluate $\tau(k)$, we find the group whose residue class contains~$k$, if there is one.
If the class is $c$ modulo $2^e$, the visit goes to the member with index $\frac{k-c}{2^e}$ modulo the size of the group.
The schedule $\tau'$ of Step~5 is evaluated in the same way.
Together with $\sigma$ and $\idle_\sigma$, this gives us $y(d)=\operatorname{fill}(\sigma,\tau)(d)$.

\paragraph{Local edits}
The core schedule $x$ has the cycle length~$p$, so it looks the same in the frames $f$ and $f+p$.
We choose the same edits in these two frames.
Then the edits of the frames $0,\dots,p-1$ can be stored in the table, and the block lengths satisfy $\lambda_{f+p}=\lambda_f$.
So $T_f=\lfloor f/p\rfloor\cdot T_p+T_{f\bmod p}$, and we can find the block $f$ and the position $k=d-T_f$ of any day $d$ of $y'$ with a constant number of arithmetic operations.
The cell at this position tells us that day $d$ visits a given core job, or is a copy of a given day of~$y$, or is idle, or is the new idle day $z_f$.
In the last case, the final schedule visits $\tau'(f)$.

\medskip\noindent
All numbers that occur have polynomial length in the input length and $\log d$.
This proves \wref{thm:main}.\proofend

\section{The Limit of Density-Based Tests}\label{sec:limit}

In this section we prove \wref{thm:limit}, in a slightly more general form.
The reason for the limit is that there are instances in which the jobs with short periods occupy all days but one in every $p$ days, no matter how large $p$ is, and in which this is still so after the relaxation.

\begin{theorem}[Limit of Density-Based Tests, General Form]\label{thm:limit2}
	Let $\Lambda\ge8$ be an integer.
	For every real number $1\le\alpha<\frac43$, there are instances $A$ and $A'$ such that $A_{\le\Lambda}=A'_{\le\Lambda}$ and $D(A_{>\Lambda})=D(A'_{>\Lambda})=\capa(A_{\le\Lambda})$, but $A'$ is feasible and $\lfloor\alpha A\rfloor$ is infeasible.
	If $\alpha<\frac54$, we can choose $A$ and $A'$ without periods $2$ and~$3$.
\end{theorem}
\begin{proof}
	We call an instance $K$ a \emph{grid} of width $p$ for the ratio $\alpha$ if the following two conditions hold.
	\begin{enumerate}[label=(G\arabic*)]
		\item $K$ has a cyclic schedule with cycle length $p$ and exactly one idle day per cycle.
		\item In every cyclic schedule for $\lfloor\alpha K\rfloor$, any two days that are free of $K$ are at least $p$ days apart.
	\end{enumerate}
	Let $K$ be a grid of width~$p$, and consider a cyclic schedule for $\lfloor\alpha(K\sqcup B)\rfloor$ for some instance~$B$.
	If we make all visits to jobs of $B$ idle, we obtain a cyclic schedule for $\lfloor\alpha K\rfloor$.
	So the days that are free of $K$ are at least $p$ days apart.
	Let $\cdots<d_1<d_2<\cdots$ be these days.
	Consecutive visits to a job of $B$ with original period $b$ are at most $\alpha b$ days apart, so if they happen on the days $d_k$ and $d_{k'}$, then $k'-k\le\lfloor\alpha b/p\rfloor$.
	Hence
	\begin{equation}\label{eq:grid}
		\text{the job is visited at least once on every $\lfloor\alpha b/p\rfloor$ consecutive free days $d_k,d_{k+1},\dots$}
	\end{equation}

	We use three facts about grids.
	\begin{enumerate}[label=(\arabic*)]
		\item $(2)$ is a grid of width $2$ for $\alpha<\frac32$, and $(4,4,4)$ is a grid of width $4$ for $\alpha<\frac54$.
			Indeed, the relaxation does not change these instances, and at most one of every $2$ or $4$ consecutive days, respectively, is free.
		\item If $K$ is a grid of width $p$ for $\alpha<\frac32$, then $K\sqcup(2p)$ is a grid of width~$2p$.
		\item If $K$ is a grid of width $p$ for $\alpha<\frac43$, then $K\sqcup(3p,3p)$ is a grid of width~$3p$.
	\end{enumerate}
	To prove (2) and~(3), let $j=2$ or $j=3$, respectively.
	For~(G1), we take the schedule for $K$ and give the $j-1$ new jobs $j-1$ of every $j$ idle days.
	For~(G2), we apply \wref{eq:grid} with $b=jp$.
	Since $\lfloor\alpha j\rfloor=j$, each of the $j-1$ new jobs is visited at least once on every $j$ consecutive days $d_k$.
	So at most one of these $j$ days is free of the new jobs, too, and two such days are at least $jp$ days apart.

	Let $p_0=4$ if $\alpha<\frac54$ and $p_0=2$ otherwise.
	By (1) to~(3), there is a grid $K$ of width $p$ for all $p\in\mathcal P=\{p_0\cdot2^i:i\ge0\}\cup\{3p_0\cdot2^i:i\ge0\}$.
	All its periods are at most~$p$.
	Let $p$ be the largest element of $\mathcal P$ with $p\le\Lambda$.
	Since $\Lambda\ge8$, we have $p\ge8$.
	Consecutive elements of $\mathcal P$ from $8$ on differ by a factor of at most~$\frac32$, so $\Lambda<\frac32p$.
	Note that $p$ is even.
	Let
	\[
		A\;=\;K\sqcup\bigl(\tfrac32p,\,3p\bigr)\qquad\text{and}\qquad A'\;=\;K\sqcup(2p,\,2p)\,.
	\]
	In both cases, the periods larger than $\Lambda$ are the two new ones, and their density is~$\frac1p$.
	We have $\capa(K)=\frac1p$: the schedule in (G1) has this fraction of idle days, and no cyclic schedule for $K$ has a larger one, because it is also a schedule for $\lfloor\alpha K\rfloor$.
	The instance $A'$ is feasible: give the idle days of the grid alternately to the two new jobs.

	Suppose that $\lfloor\alpha A\rfloor$ is feasible.
	Then it has a cyclic schedule by \wref{lem:short}.
	We apply \wref{eq:grid} to the job with the original period $b=\frac32p$.
	Since $\lfloor\frac32\alpha\rfloor=1$, this job is visited on every day that is free of~$K$.
	So no day is left for the job with the original period $3p$, a contradiction.
\end{proof}

\begin{figure}[t]
	\centering
	\adjustbox{max width=\linewidth}{\includegraphics{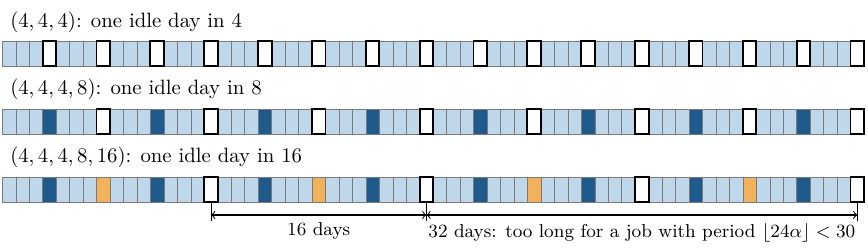}}
	\caption{%
		The grids of width $4$, $8$ and $16$ in the proof of \wref{thm:limit2}, for $\alpha<\frac54$.
		White days are idle.
		In the last one, a long job with period $24$ must be visited on every idle day even after the relaxation, so no idle day is left for a second long job.%
	}
	\label{fig:grid}
\end{figure}

\begin{example}\label{exm:grid}
	For $\alpha<\frac54$ and $16\le\Lambda<24$, we obtain $A=(4,4,4,8,16,24,48)$ and $A'=(4,4,4,8,16,32,32)$; see \wref{fig:grid}.
	The capacity test accepts both.
	With $\alpha=\frac54$, the relaxation $(5,5,5,10,20,30,60)$ of $A$ is feasible.
\end{example}

\begin{corollary}[No Ratio below 5/4]\label{cor:limit}
	Consider a test that solves the gap problem for some ratio $\alpha$, such that the answer depends only on $A_{\le\Lambda}$ and $D(A_{>\Lambda})$ for a constant~$\Lambda$.
	Then $\alpha\ge\frac43\approx1.333$.
	If the eliminations T1 to T3 are applied before, then $\alpha\ge\frac54=1.25$.
\end{corollary}

\begin{remark}[The scheme of Kleinberg and Mishra]\label{rem:KM2}
	Their algorithm~\cite[Algorithm~2]{KleinbergMishra2026} rejects instances of density larger than~$1$ and otherwise performs the capacity test at a cutoff $\ell$ that depends on the instance, but is bounded by a constant $\Lambda_\epsilon$.
	Let $A$ be the instance that we constructed for $\Lambda=\max(8,\Lambda_\epsilon)$ and $p_0=2$.
	It does not depend on~$\alpha$.
	It has density~$1$ and passes the capacity test at the cutoff~$\Lambda$.
	By \wref{lem:mono}, it passes the test at every smaller cutoff, too.
	So their algorithm accepts~$A$, although $\lfloor\alpha A\rfloor$ is infeasible for all $\alpha<\frac43$.
	This does not contradict their theorem, which only asserts that $(1+\epsilon)A$ is schedulable in the sense of real periods.
\end{remark}

%% file: poly-scheduling.tex
\section{Overview}\label{sec:poly-overview}

This part is about general multigraphs and does not depend on \wref{part:bgt}.

\paragraph{One chain}
Rounding to powers of two~\cite{HolteMokRosierTulchinskyVarvel1989} also works on graphs.
We go through the edges in the order of nondecreasing frequency, round every frequency down to a power of two, $2^k$, and serve the edge on a residue class of days modulo~$2^k$ on which both ends are still free.
Since the periods divide each other, a new class is contained in or disjoint from every earlier one.
So a class that is not free consists of busy days only, and there is a free class as long as the \emph{loads} of the two ends, i.e., the fractions of their days that are taken, add up to less than~$1$.
Rounding can make the load of an edge almost twice as large as its density.
This gives the density $\frac14=0.25$ and the heat~$4\,\Gs$~\cite{BiktairovGasieniecJiamjitrakNamrataSmithWild2025}, and a polynomial-time $4$-approximation if we store one residue class for every edge instead of a list of days (\wref{sec:rel-poly}).

\paragraph{Several chains}
We use several chains of periods side by side, on disjoint sets of days.
An edge that fits badly into one chain fits well into another one.
For stars this is well known (\wref{sec:rel-density}).
On a graph, we fix the days of every chain in advance, and then a good chain can be blocked because one of the two ends has already used it.
The question is how often this happens.
The key observation is that an edge that is forced into a bad chain tells us something about its ends: they have already used up a good part of the better chain, and the edges there have wasted little.
With two chains, periods $2^k$ on the even days and $3\cdot2^k$ on the odd days, this gives the bound $\frac4{15}\approx0.267$ (\wref{sec:poly-two}).
With $13$ chains, derived from a word over nine letters, a computer search has to follow the worst case, and we get $0.2796$ (\wref{sec:poly-word}).
With many chains and assuming all frequencies are large, the bound tends to $\cs\approx0.2988$, so this approach meets a barrier at this density (\wref{sec:poly-many}).

\begin{figure}[t]
	\centering
	\adjustbox{max width=\linewidth}{\includegraphics{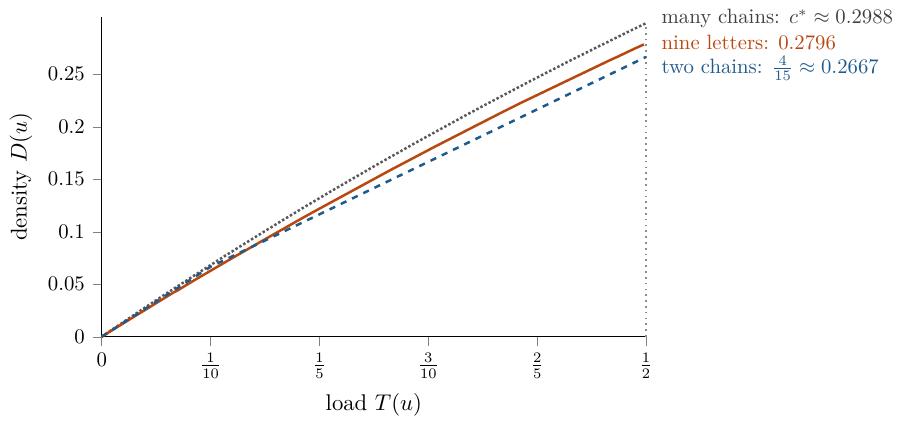}}
	\caption{%
		The three systems of classes in one picture: the smallest density $D(u)$, according to our proofs, with which a vertex can reach the load $T(u)$.
		The values at load $\frac12$ are the densities in \wref[Theorems]{thm:two}, \ref{thm:word}, and~\ref{thm:greedylimit}.
		The curve for nine letters is the result of the computation in \wref{sec:poly-computation}, just before the last phase.%
	}
	\label{fig:densityload}
\end{figure}

\wref{fig:densityload} compares the three systems.
The algorithm cannot get stuck as long as all loads stay below~$\frac12$, so the density with which a vertex reaches load $\frac12$ is the density that we can handle.

\paragraph{Heat}
For the heat bound we need real frequencies, and we have to deal with edges whose growth rate is more than $\frac{15}{16}\,\Gs\approx0.94\,\Gs$.
They have to meet in every three days.
Such edges are pairwise disjoint, and the other edges at their ends are rare.
We let them meet whenever both ends are free and make sure that the other edges at their ends never use two days at distance two (\wref{sec:poly-heat}).

\section{The Greedy Algorithm}\label{sec:poly-greedy}

\subsection{Classes}

Let $G=(V,E)$ be a multigraph without loops.
From now on, days range over all integers, so a schedule chooses a matching $S(t)$ for every $t\in\Z$, and we only consider schedules in which every edge meets on arbitrarily early and arbitrarily late days.
A \emph{gap} of an edge $e$ is the distance between two consecutive days on which $e$ meets, so the recurrence time $r_S(e)$ is its largest gap.
The restriction to the days $0,1,2,\dots$ is a schedule in the sense of \wref{def:schedule}, and no recurrence time increases.

A \emph{class} $C\subseteq\Z$ is a nonempty periodic set of days.
Its \emph{load} $|C|$ is the fraction of days that it contains, and its \emph{gap} is the largest distance between two consecutive days in $C$.
If the gap is at most $f(e)$, we can serve $e$ exactly on the days of $C$.
The \emph{loss} of $C$ for a frequency $f$ is $f\cdot|C|$, the quotient of the load $|C|$ and the density $1/f$.

For every frequency $f$, let $\cC_f$ be a finite family of classes with gap at most $f$ such that the following holds.
\begin{itemize}
	\item[(N1)] The classes in $\cC_f$ are pairwise disjoint.
	\item[(N2)] If $f\le f'$, $C\in\cC_f$ and $C'\in\cC_{f'}$, then $C'\subseteq C$ or $C'\cap C=\emptyset$.
\end{itemize}

\begin{center}
	\fbox{\parbox{0.93\textwidth}{%
		\textsf{\textbf{Greedy algorithm.}}
		Go through the edges in the order of nondecreasing frequency.
		Give the edge $uv$ the lightest class in $\cC_{f(uv)}$ that contains no day on which $u$ or $v$ is already busy.
		Break ties in a fixed order.
		If there is no such class, the algorithm is stuck.%
	}}
\end{center}

If the algorithm does not get stuck, we have a schedule: every edge is served exactly on the days of its class.
At any time during the algorithm, let $T(u)$ be the total load of the classes at $u$, and let $D(u)$ be the density of the edges that have been inserted at $u$.
A class is \emph{blocked} for $uv$ if it contains a day on which $u$ or $v$ is busy.
The following lemma is the core of all our proofs.

\begin{lemma}[Blocked Classes]\label{lem:poly-block}
	Let $uv$ be the next edge, and let $\mathcal A\subseteq\cC_{f(uv)}$ be a set of blocked classes.
	Then every class in $\mathcal A$ consists only of days on which $u$ or $v$ is busy.
	In particular, $\sum_{C\in\mathcal A}|C|\le T(u)+T(v)$.
	If all classes in $\mathcal A$ lie in a set $Y$ of days, the same holds for the loads of $u$ and $v$ inside $Y$.
\end{lemma}
\begin{proof}
	Let $C\in\mathcal A$ contain the day $t$ on which $u$ or $v$ is busy, and let $B\ni t$ be the class of the corresponding edge.
	This edge was inserted before $uv$, so its frequency is at most $f(uv)$, and (N2) gives $C\subseteq B$.
	The classes in $\mathcal A$ are disjoint by (N1), so their loads add up to the load of a set of busy days.
\end{proof}

\subsection{Two Chains and an Example}\label{sec:poly-twochains}

Our simplest system consists of two \emph{chains} of residue classes on disjoint sets of days:
\begin{itemize}
	\item on the even days the residue classes with periods $2,4,8,\dots$,
	\item on the odd days the residue classes with periods $6,12,24,\dots$
\end{itemize}
For a frequency $f\ge6$, the family $\cC_f$ consists of the classes with the largest period $\le f$ in each of the two chains.
For $4\le f<6$, only the even chain is used.
(N1) and (N2) hold, because the periods within a chain divide each other.
For $f\ge6$, the classes in $\cC_f$ cover all days.

\begin{figure}[t]
	\centering
	\adjustbox{max width=\linewidth}{\includegraphics{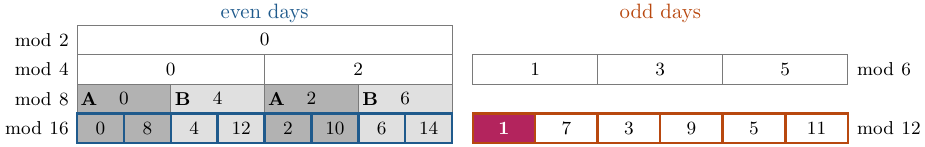}}
	\caption{%
		The two chains when the edge $A$--$B$ with frequency $20$ is inserted (\wref{exm:greedy}).
		Each cell is a residue class; its width is its load, and the classes below a cell are contained in it.
		Gray classes are busy at $A$ or at $B$, and everything below them is blocked.
		Thick frames mark the classes that $A$--$B$ can choose from.
		All lighter ones, modulo~$16$, are blocked, so it gets the class $1\bmod12$.%
	}
	\label{fig:forest}
\end{figure}

\begin{example}[Running example]\label{exm:greedy}
	Take the polycule of \wref{fig:polycule} with the frequencies $F(e)=\frac{15}4\,\Gs/g(e)=60/g(e)$, for which $\Dmax=\frac4{15}$.
	The four edges with $F(e)=10$ can choose between period~$8$ on the even days and period~$6$ on the odd days, and they get classes modulo~$8$.
	The edge $C$--$E$ with $F(e)=15$ gets period $12$ on the odd days.
	Next comes $A$--$B$ with $F(e)=20$.
	It would prefer period~$16$ on the even days to period $12$ on the odd days.
	Suppose that ties were broken such that $A$ is busy on the days $0$ and $2$ modulo~$8$, and $B$ on the days $4$ and $6$ modulo~$8$.
	Then all even days are blocked, and $A$--$B$ has to take a class modulo~$12$; see \wref{fig:forest}.
	The last two edges get the periods $24$ and~$48$.
	The heat of the schedule is~$48$, compared to the guarantee $\frac{15}4\,\Gs=60$.
\end{example}

\subsection{Running Time}\label{sec:poly-time}

In the systems of this paper, $\cC_f$ can have a number of classes that is proportional to $f$, so we cannot try them one by one if the frequencies are given in binary.
But by (N2), the classes of all families together form a forest: the classes of one chain are nested like the nodes of a tree, in which the children of a class are the two classes of the next period inside it (in \wref{sec:poly-word}, a class can also have three or five children).
For the edge $uv$ and one of these trees, we look for a free class of the wanted period as follows.
A class that contains no busy day of $u$ and $v$ is free, and so is every class inside it.
A class that is contained in a busy class is blocked, together with every class inside it.
We start at the roots and only descend into classes that are neither, that is, into classes that properly contain a busy class of $u$ or~$v$.
Each of the at most $\deg u+\deg v$ busy classes has $O(\log f(uv))$ classes above it, and every class that we look at is a root or a child of such a class.

So the edge $uv$ is inserted after $O((\deg u+\deg v)\log f(uv))$ steps, and the algorithm runs in polynomial time even if the frequencies are given in binary.
Its output is one class per edge.
For the single chain of periods $1,2,4,\dots$, this is the $4$-approximation of \wref{sec:rel-poly}.
We come back to the output in \wref{sec:poly-explicit}.

\section{Two Chains: Density 4/15}\label{sec:poly-two}

In this section we prove \wref{thm:two}: the greedy algorithm with two chains does not get stuck if $\Dmax\le\frac4{15}\approx0.267$.
How ties are broken does not matter.

\begin{figure}[t]
	\centering
	\adjustbox{max width=\linewidth}{\includegraphics{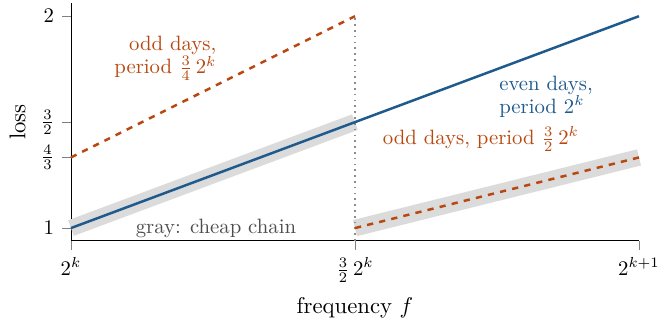}}
	\caption{%
		Loss of the two chains for frequencies $2^k\le f<2^{k+1}$.
		One of the chains always has loss less than~$\frac32$.%
	}
	\label{fig:poly-two}
\end{figure}

\wref{fig:poly-two} shows the loss of the two chains.
For $2^k\le f<\frac32\,2^k$, the even chain has period $2^k$ and loss less than $\frac32$, and the odd chain has period $\frac34\,2^k$.
For $\frac32\,2^k\le f<2^{k+1}$, the odd chain has period $\frac32\,2^k$ and loss less than $\frac43$, and the even chain has period $2^k$.
We call the lighter chain \emph{cheap} for $f$.
In both chains, the loss is always less than $2$.
An edge is \emph{cheap} if its class lies in its cheap chain, otherwise it is \emph{expensive}.

Since $\Dmax\le\frac4{15}<\frac13$, all frequencies are at least $4$.

\paragraph{Frequencies 4 and 5}
Let $f(e)\in\{4,5\}$.
All other edges at the ends of $e$ have total density at most $\frac4{15}-\frac15=\frac1{15}$ and hence frequency at least $15$.
So $e$ is the first edge at both ends, and it gets a class of period $4$.
We call it cheap; its loss is at most $\frac54$.

\paragraph{Invariant}
Let $x_0(u)$ and $x_1(u)$ be the loads of $u$ on the even and on the odd days, so $T(u)=x_0(u)+x_1(u)$.
We claim that after every step, all vertices $u$ satisfy
\begin{itemize}
	\item[(a)] $T(u)<\frac12$,
	\item[(b)] $x_0(u)\le\frac25$ and $x_1(u)\le\frac25$.
\end{itemize}
Assume that this holds and that the edge $e=uv$ with $f(e)\ge6$ is next.

\paragraph{There is a free class}
The classes in $\cC_{f(e)}$ cover all days, and by \wref{lem:poly-block}, the blocked ones have total load at most $T(u)+T(v)<1$.

\paragraph{What an expensive edge tells us}
If $e$ becomes expensive, all classes of its cheap chain $i\in\{0,1\}$ are blocked.
They have total load $\frac12$, so $x_i(u)+x_i(v)\ge\frac12$ by \wref{lem:poly-block}.
Now (b) shows that both summands are at least $\frac12-\frac25=\frac1{10}$:
\begin{equation}\label{eq:poly-exp}
	\parbox{0.8\textwidth}{%
		\centering
		when an expensive edge enters one chain at $u$, the load of $u$\\
		in the other chain is already at least $\frac1{10}$.%
	}
\end{equation}

\begin{figure}[t]
	\centering
	\adjustbox{max width=\linewidth}{\includegraphics{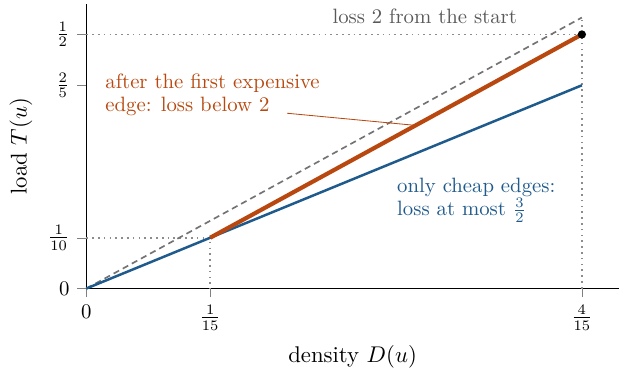}}
	\caption{%
		Why the load of a vertex stays below $\frac12$.
		With loss~$2$ from the start, it would reach $\frac8{15}>\frac12$.
		But before the first expensive edge comes, cheap edges have already produced load $\frac1{10}$, and this saves $\frac1{30}$.%
	}
	\label{fig:budget}
\end{figure}

\paragraph{(a) holds after the step}
If $u$ has no expensive edge, then $T(u)\le\frac32D(u)\le\frac25$.
Otherwise consider the first expensive edge at $u$; see \wref{fig:budget}.

Suppose that it went into the odd chain.
Just before, all edges at $u$ were cheap, and by \wref{eq:poly-exp} the even load of $u$ was some $y\ge\frac1{10}$.
The even edges at $u$ at that time have density at least $\frac23y$, and all other edges at $u$ have loss less than $2$.
Hence
\[
	T(u)\;<\;y+2\Bigl(D(u)-\tfrac23y\Bigr)\;=\;2D(u)-\tfrac13y\;\le\;\tfrac8{15}-\tfrac1{30}\;=\;\tfrac12\,.
\]
Suppose that it went into the even chain.
Then the odd load of $u$ was some $y\ge\frac1{10}$ with density at least $\frac34y$, and
\[
	T(u)\;<\;y+2\Bigl(D(u)-\tfrac34y\Bigr)\;=\;2D(u)-\tfrac12y\;\le\;\tfrac8{15}-\tfrac1{20}\;<\;\tfrac12\,.
\]

\paragraph{(b) holds after the step}
If $u$ has no expensive edge in the even chain, then $x_0(u)\le\frac32D(u)\le\frac25$.
If it has one, then $x_1(u)\ge\frac1{10}$ by \wref{eq:poly-exp}, and (a) gives $x_0(u)<\frac12-\frac1{10}=\frac25$.
For the odd chain, replace $\frac32$ by $\frac43$.
This completes the proof of \wref{thm:two}.\proofend

\begin{remark}[Real frequencies]\label{rem:poly-real}
	The proof also works for real frequencies $f(e)\ge4$.
	Only the first step changes: if $4\le f(e)<6$, the other edges at the ends of $e$ have total density less than $\frac4{15}-\frac16=\frac1{10}$, so $e$ is again the first edge at both ends.
	It gets a class of period $4$ and has loss less than $\frac32$.
\end{remark}

\section{Heavy Edges: Heat 15/4 \texorpdfstring{$\Gs$}{G*}}\label{sec:poly-heat}

In this section we prove \wref{thm:heat}.
Let $F(e)=\frac{15}4\,\Gs/g(e)$.
Then $F(e)\ge\frac{15}4$, and $\sum_{e\ni v}1/F(e)\le\frac4{15}$ for every vertex $v$.
We construct a schedule in which all gaps of $e$ are at most $F(e)$.
Its heat is at most $\frac{15}4\,\Gs=3.75\,\Gs$.

If $F(e)\ge4$ for all edges, we are done by \wref{rem:poly-real}.
In general, call an edge \emph{heavy} if $F(e)<4$.
All other edges at the ends of a heavy edge have total density less than $\frac4{15}-\frac14=\frac1{60}$, so their values of $F$ are larger than $60$.
In particular, the heavy edges form a matching.

\begin{figure}[t]
	\centering
	\adjustbox{max width=\linewidth}{\includegraphics{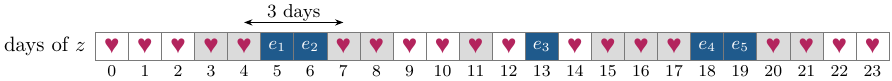}}
	\caption{%
		A heavy edge and the calendar of its contracted vertex $z$.
		The other edges $e_1,\dots,e_5$ at its two ends must not use the gray days at distance two from another one of these edges.
		So the heavy edge, marked by hearts, never waits for more than three days.%
	}
	\label{fig:heavy}
\end{figure}

\paragraph{Construction}
Contract every heavy edge into a single vertex $z$.
(An edge parallel to a heavy edge becomes a loop.
For a loop, only the vertex $z$ matters below.)
Run the greedy algorithm of \wref{sec:poly-two} on all edges that are not heavy, with one additional rule:
\begin{equation}\label{eq:poly-rule}
	\parbox{0.8\textwidth}{%
		\centering
		a class counts as blocked at a contracted vertex $z$ also if it contains\\
		a day at distance exactly two from a day on which $z$ is busy.%
	}
\end{equation}
Finally, serve every heavy edge on all days on which its vertex $z$ is not busy (\wref{fig:heavy}).

\paragraph{The greedy algorithm does not get stuck}
The density at $z$ is less than $2\cdot\frac1{60}=\frac1{30}$.
All edges at $z$ have loss less than $2$, so $T(z)<\frac1{15}$.
Shifting a class by two days gives a class of the same chain with the same period.
So if a class $C$ contains a day at distance two from a busy day, then $C+2$ or $C-2$ belongs to the same family and contains a busy day, and \wref{lem:poly-block} applies to it.
Hence the classes that are blocked at $z$ consist of days that are busy at $z$ or lie at distance two from such a day.
Their total load is less than $3\cdot\frac1{15}=\frac15$.

So $z$ blocks less than an ordinary vertex may block according to the invariant, namely $\frac25$ in each chain and less than $\frac12$ in total.
Therefore the proof of the invariant for the ordinary vertices goes through unchanged, and there is always a free class: at most $\frac12+\frac15<1$ is blocked for an edge with a contracted end, and less than $\frac25$ for an edge with two contracted ends or a loop.

\paragraph{The heavy edges have small gaps}
We claim that among any three consecutive days $t-1$, $t$, $t+1$ there is one on which $z$ is not busy.
Otherwise $z$ is busy on the days $t-1$ and $t+1$.
These two days belong to different edges, because all edges at $z$ have period at least $32$.
When the second of these edges was inserted, its class contained a day at distance two from a busy day of $z$, contrary to \wref{eq:poly-rule}.
So the gaps of a heavy edge $e$ are at most $3<\frac{15}4\le F(e)$.

\paragraph{Description and running time}
The schedule is described by the classes of the edges that are not heavy; a heavy edge meets on all days on which no other edge at its two ends meets.
From this description, the meetings of any given day can be computed in polynomial time.
The rule \wref{eq:poly-rule} replaces every busy class at $z$ by three classes, so the running time of the greedy algorithm changes only by a constant factor.
The restriction of the schedule to the days $0,1,2,\dots$ has heat at most $\frac{15}4\,\Gs$, and $\Gs$ is a lower bound for the heat of every schedule.
This completes the proof of \wref{thm:heat}.\proofend

\section{A Daily Rule}\label{sec:poly-daily}

The greedy algorithm fixes all days of an edge in advance.
The simple strategies of \wref{sec:rel-simple} decide every day anew.
The two chains also give such a strategy: every edge fixes a single bit at the start, the type of its days, and after that, a simple rule decides every day who meets.

Let $c\ge\frac{15}4$ and $F(e)=c\,\Gs/g(e)$.
We call the periods of the two chains \emph{rhythms}: the even days carry the rhythms $2,4,8,\dots$, and the odd days carry the rhythms $6,12,24,\dots$ The \emph{home type} of an edge $e$ is the type of days, even or odd, whose longest rhythm $\le F(e)$ is longer.
This is the cheap chain of \wref{sec:poly-two}.
If $F(e)<6$, there is no odd rhythm, and the home type is even.

\begin{center}
	\fbox{\parbox{0.93\textwidth}{%
		\textsf{\textbf{Two-Rhythm rule.}}
		\emph{Start:} Go through the edges in the order of nondecreasing $F(e)$, that is, fastest first.
		The load of a vertex on a type is the sum of $1/p(e')$ over its edges $e'$ that have already chosen this type.
		The edge $e=uv$ chooses its home type if the loads of $u$ and $v$ on this type add up to less than $\frac12$, and the other type otherwise.
		Let $p(e)$ be the longest rhythm $\le F(e)$ of the chosen type.

		\smallskip
		\emph{Every day $t=0,1,2,\dots$:} Go through the edges whose type is the type of day $t$, in the same order.
		The edge $e$ meets today if both of its ends are still free today, and if $e$ has never met or has met last at least $p(e)$ days ago.%
	}}
\end{center}

\begin{proposition}[Two-Rhythm Rule]\label{pro:poly-daily}
	Let $c=\max\{\frac{15}4,\,4g_{\max}/\Gs\}$, where $g_{\max}$ is the largest growth rate.
	With the Two-Rhythm rule, every edge $e$ meets for the first time on one of the days $0,\dots,p(e)-1$ and from then on exactly every $p(e)$ days.
	So the heat is at most $c\,\Gs=\max\{\frac{15}4\,\Gs,\,4g_{\max}\}$.
\end{proposition}

If no growth rate is larger than $\frac{15}{16}\,\Gs$, this is the bound $\frac{15}4\,\Gs=3.75\,\Gs$ of \wref{thm:heat}.
In general it is at most $4\,\Gs$.
For the bound $\frac{15}4\,\Gs$ in all cases, the heavy edges need the treatment of \wref{sec:poly-heat}, in which the other edges at their ends avoid days at distance two; for this, these edges fix their days in advance.

\begin{figure}[t]
	\centering
	\adjustbox{max width=\linewidth}{\includegraphics{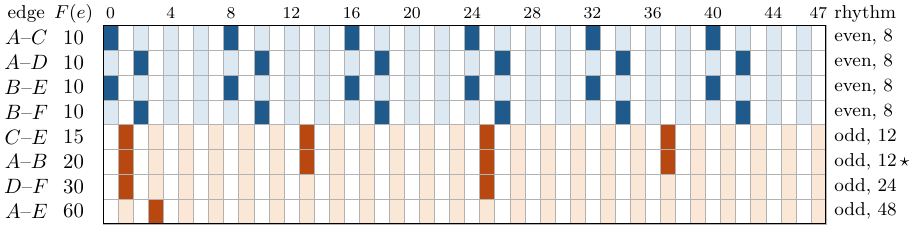}}
	\caption{%
		The first $48$ days of the Two-Rhythm rule on the running example.
		Dark cells are meetings; light cells are the days of the type that the edge has chosen.
		The star marks the edge that does not have its home type.%
	}
	\label{fig:daily}
\end{figure}

\begin{example}[Running example]\label{exm:daily}
	\wref{fig:daily} shows the rule on our running example with $c=\frac{15}4$.
	When $A$--$B$ chooses its type, $A$ and $B$ both have load $\frac14$ on the even days, so $A$--$B$ has to leave home.
	All other edges stay at home.
	(The greedy algorithm would look at the classes and could still find a free one modulo~$16$, because $A$ and $B$ are busy on the same even days.)
\end{example}

\begin{proofof}{\wref{pro:poly-daily}}
	By the choice of $c$, all edges have $F(e)\ge4$, and $\sum_{e\ni v}1/F(e)\le\frac1c\le\frac4{15}$ holds for all vertices~$v$.
	As in \wref{sec:poly-two}, an edge of rhythm $p$ has load $\frac1p$.
	Its loss $F(e)/p(e)$ is less than $\frac32$ if the edge has chosen its home type (we say that it is \emph{at home}) and less than $2$ otherwise.
	An edge $e$ with $F(e)<6$ has no odd rhythm.
	But it is the first edge at both of its ends, since an earlier edge at one of them would give a density of more than $\frac16+\frac16>\frac4{15}$ there.
	So both loads are $0$, and $e$ chooses its home type.

	\emph{The start.}
	We claim that at any time during the start, every vertex has a load of at most $\frac25$ on each type and of less than $\frac12$ in total.
	Suppose that this holds, and let $e=uv$ be the next edge.
	If the loads of $u$ and $v$ on the home type of $e$ add up to at least $\frac12$, then their loads on the other type add up to less than $1-\frac12$.
	So in both cases
	\begin{equation}\label{eq:poly-room}
		\parbox{0.8\textwidth}{%
			\centering
			the loads of $u$ and $v$ on the type that $e$ chooses\\
			add up to less than $\tfrac12$ before $e$ is added.%
		}
	\end{equation}
	The claim still holds after $e$ has chosen.
	To see this, consider the vertex $u$.
	If all edges at $u$ are at home, the total load of $u$ is less than $\frac32\cdot\frac4{15}=\frac25$.
	Otherwise let $e'=uw$ be any edge at $u$ that is not at home, and let $X$ be its home type.
	When $e'$ chose, the loads of $u$ and $w$ on $X$ added up to at least $\frac12$, and the load of $w$ was at most $\frac25$.
	So the load of $u$ on $X$ was at least $\frac1{10}$, and it is at least $\frac1{10}$ ever after.
	Now let $e'$ be the first edge at $u$ that is not at home, and let $L\ge\frac1{10}$ be the load of $u$ on its home type at that time.
	This load came from edges at home, whose densities add up to more than $\frac23L$.
	All other edges at $u$ have loss less than $2$.
	So the total load of $u$ is less than
	\[
		L+2\Bigl(\tfrac4{15}-\tfrac23L\Bigr)\;=\;\tfrac8{15}-\tfrac13L\;\le\;\tfrac12\,.
	\]
	Finally, consider the load of $u$ on one type $Y$.
	If all edges of $u$ that have chosen $Y$ are at home, this load is less than $\frac32\cdot\frac4{15}=\frac25$.
	Otherwise the load of $u$ on the other type is at least $\frac1{10}$, as we have seen, and the load on $Y$ is less than $\frac12-\frac1{10}=\frac25$.

	\emph{The daily rule.}
	Edges of different types never compete, so fix a type $X$.
	The rhythms of this type divide each other.
	We show by induction over the edges of type $X$, in the order of the rule, that the edge $e$ meets exactly on the days $s(e)+j\,p(e)$ with $j\ge0$, for some day $s(e)<p(e)$.
	Let $e=uv$ be an edge of type $X$ with rhythm $p$, and assume that this holds for all edges of type $X$ that come before $e$.
	We call them the earlier edges.
	Their rhythms divide $p$.

	Half of the days $0,\dots,p-1$ have type $X$.
	An earlier edge $e'$ meets on exactly $p/p(e')$ of them.
	By \wref{eq:poly-room}, the earlier edges at $u$ and at $v$ together meet on fewer than $\frac p2$ of them.
	Let $s<p$ be the first day of type $X$ on which no earlier edge at $u$ or $v$ meets.
	On this day both ends of $e$ are free when the rule comes to $e$, because all other edges of type $X$ at $u$ and $v$ come after $e$ in the order of the rule.
	On the days of type $X$ before $s$, one of the ends is not free.
	So $e$ meets for the first time on day $s$.

	Now suppose that $e$ has met last on day $s+(j-1)p$ for some $j\ge1$.
	By the rule, $e$ does not meet on the next $p-1$ days.
	If an earlier edge $e'$ at $u$ or $v$ met on day $s+jp$, then $s+jp\equiv s(e')\pmod{p(e')}$.
	Since $p(e')$ divides $p$ and $0\le s(e')<p(e')$, the edge $e'$ would also meet on day $s$, contrary to the choice of $s$.
	So on day $s+jp$ both ends are free when the rule comes to $e$, and $e$ meets.

	\emph{Heat.}
	The edge $e$ meets for the first time on day $s(e)\le p(e)-1$, so its heat before this meeting is at most $g(e)\,p(e)$.
	All later gaps are equal to $p(e)$.
	Since $p(e)\le F(e)$, the heat never exceeds $g(e)\,F(e)=c\,\Gs$.
\end{proofof}

\section{Many Chains and the Limit of the Greedy Algorithm}\label{sec:poly-many}

Two chains already gain something over one.
What happens with more?
In this section, all frequencies are large, so that we can choose the chains freely.
We prove \wref{thm:greedylimit}, with
\[
	\cs\;=\;\int_{1/2}^{1}2^{-y}\dd y\;=\;\frac{\sqrt2-1}{2\ln2}\;\approx\;0.2988\,.
\]

\begin{figure}[t]
	\centering
	\begin{minipage}[b]{0.46\textwidth}
		\centering
		\adjustbox{max width=\linewidth}{\includegraphics{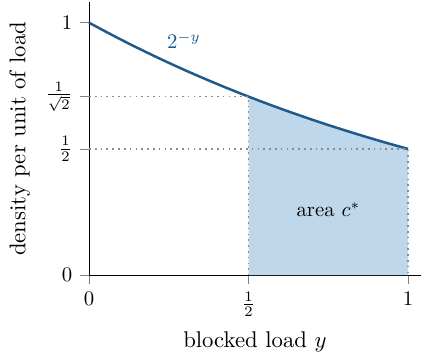}}\\[1ex]
		{\small\sffamily (a) Upper bound for the loss}
	\end{minipage}\hfill
	\begin{minipage}[b]{0.53\textwidth}
		\centering
		\adjustbox{max width=\linewidth}{\includegraphics{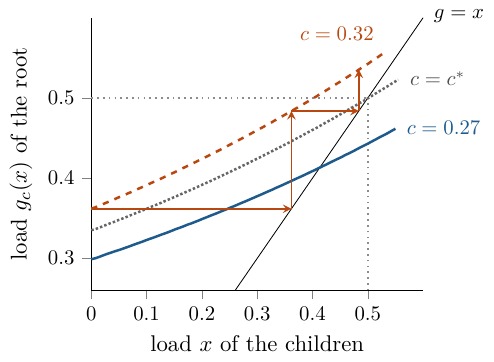}}\\[1ex]
		{\small\sffamily (b) Worst case on trees}
	\end{minipage}
	\caption{%
		The constant $\cs$.
		(a) If a load of $y$ is blocked, the next class brings density at least $2^{-y}$ per unit of load; a vertex needs density $\cs$ to reach load $\frac12$.
		(b) A vertex of density $c$ whose children block the lightest chains of total load $x$ reaches load $g_c(x)$, where $\int_x^{x+g_c(x)}2^{-y}\,\mathrm dy=c$.
		For $c>\cs$, iterating $g_c$ leads beyond $\frac12$.%
	}
	\label{fig:cstar}
\end{figure}

\paragraph{The idea}
Suppose that there are so many chains that the possible losses for a given frequency are spread evenly over $[1,2)$ on a logarithmic scale: the lightest chains with total load $y$ have loss at most~$2^y$.
If the ends of an edge have loads $T$ and at most~$\frac12$, then at most a load of $y=T+\frac12$ is blocked, so the edge gets a class of loss at most $2^y$ and brings a density of at least $2^{-y}$ per unit of load.
While $T$ grows from $0$ to $\frac12$, this adds up to the area~$\cs$ in \wref{fig:cstar}\,(a).

\paragraph{The system}
Fix $m\ge2$ and an integer $B\ge m/\ln2$, and let $b_j=\lceil B\,2^{j/m}\rceil$ for $j=0,\dots,m-1$.
Then $b_0<b_1<\dots<b_{m-1}<2b_0$.
Chain $j$ lives on the days $\equiv j\pmod m$ and consists of the residue classes with periods $m\,b_j2^i$, $i=0,1,2,\dots$ For $f\ge2mB$, the family $\cC_f$ consists of the classes with the largest period $\le f$ in each chain.
(N1) and (N2) hold, and $\cC_f$ covers all days.
All chains have loss in $[1,2)$, and each chain has total load $\frac1m$.

\begin{proposition}[Many Chains]\label{pro:poly-many}
	For every $c<\cs$ there is an $F(c)=O((\cs-c)^{-2})$ such that every DPS instance with $\Dmax\le c$ and all frequencies at least $F(c)$ is feasible.
	The greedy algorithm finds a schedule, for suitable $m$ and~$B$.
\end{proposition}
\begin{proof}
	For a frequency $f\ge2mB$, let $\lambda_1\le\dots\le\lambda_m$ be the losses of the $m$ chains in increasing order.
	We first show that
	\begin{equation}\label{eq:poly-rank}
		\lambda_r\;\le\;2^{(r+1)/m}\qquad\text{for all }r\,.
	\end{equation}
	For $r=m$ this is clear.
	Let $r<m$.
	The loss of chain $j$ is $2^y$, where $y\in[0,1)$ is the fractional part of $\log_2(f/m)-\log_2b_j$.
	Now $\log_2b_j=\log_2B+\frac jm+\eta_j$ with $0\le\eta_j<\frac1{B\ln2}\le\frac1m$.
	So on the circle $\R/\Z$, the $m$ points $\log_2b_j$ lie in $m$ consecutive arcs of length $\frac1m$, one in each arc.
	The chains with loss at most $2^{(r+1)/m}$ belong to the points in an arc of length $\frac{r+1}m$, which ends at $\log_2(f/m)$.
	It contains at least $r$ of the $m$ arcs, and hence at least $r$ points.
	This proves \wref{eq:poly-rank}.

	Let $m$ be so large that $2^{-2/m}\cs>c$.
	We claim that $T(u)<\frac12$ for all vertices $u$ at all times.
	Then there is always a free class, since $T(u)+T(v)<1$.

	Assume the claim holds so far, and let the edge $uv$ of frequency $f$ get a class of load $a$ from the chain with rank $r$.
	The $r-1$ lighter chains are blocked, so $\frac{r-1}m\le T(u)+T(v)<T(u)+\frac12$.
	By \wref{eq:poly-rank}, the loss $af$ is less than $2^{T(u)+1/2+2/m}$.
	So while $T(u)$ grows from $\tau$ to $\tau+a$, the density $D(u)$ grows by
	\[
		\frac1f\;>\;a\,2^{-(\tau+1/2+2/m)}\;\ge\;\int_\tau^{\tau+a}2^{-(x+1/2+2/m)}\dd x\,.
	\]
	If $T(u)\ge\frac12$ after this step, then $D(u)\ge2^{-2/m}\int_0^{1/2}2^{-(x+1/2)}\dd x=2^{-2/m}\cs>c$, a contradiction.
	The same holds for $v$.

	It suffices to take $m=O(1/(\cs-c))$ and $B=O(m)$, so $F(c)=2mB=O((\cs-c)^{-2})$.
\end{proof}

For example, $m=22$ and $B=32$ give $F(0.28)\le1408$.
The density $\cs$ is exactly the limit of this greedy algorithm.

\begin{proposition}[Trees above the Limit]\label{pro:poly-limit}
	Let $c>\cs$.
	If $m$ is large enough and $B$ is large enough for $m$, then there is a tree with $\Dmax\le c$ and all frequencies at least $2mB$ on which the greedy algorithm with this system gets stuck.
\end{proposition}

\begin{figure}[t]
	\centering
	\adjustbox{max width=\linewidth}{\includegraphics{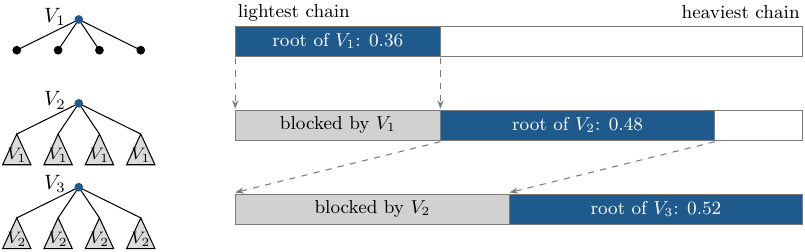}}
	\caption{%
		The trees of \wref{pro:poly-limit} for $c=0.32$ and $m\to\infty$.
		Each bar shows the $m$ chains, sorted by weight, at the moment when the root of $V_n$ gets its edges.
		The children block the lightest chains, and the root fills the next ones.
		Until the next moment, these chains are halved and become the lightest ones.
		The root of $V_3$ fills all chains that $V_2$ leaves; one more child gets it stuck.%
	}
	\label{fig:trees}
\end{figure}

\begin{proof}
	\emph{Moments.}
	We only use frequencies of the form $f=m\,b_j2^i-1$ with $i\ge2$, and call them moments of index $j$.
	At such a moment, chain $j$ is about to be halved.
	It has the largest loss, and chain $j-1$ has just been halved.
	So the chains $j-1,j-2,\dots,j-m$ (indices modulo $m$) have the ranks $1,2,\dots,m$.
	For fixed $m$ and $B\to\infty$, the loss of rank $r$ converges to $2^{r/m}$, uniformly in $j$ and $i$.
	All classes of one rank together have density $\frac1{m\lambda_r}$ as edges of frequency $f$.
	Put $\eta=\frac13(c-\cs)$.
	Let $m\ge2/\eta$.
	If $B$ is large enough for this $m$, then for all moments $f$ and all $0\le a\le a+b\le m$
	\begin{equation}\label{eq:poly-sum}
		\frac1f+\sum_{r=a+1}^{a+b}\frac1{m\lambda_r}\;\le\;\int_{a/m}^{(a+b)/m}2^{-y}\dd y+\eta\,.
	\end{equation}

	\emph{Construction.}
	Call a vertex \emph{$k$-full} at a moment if it is busy exactly on the days of the $k$ lightest chains at this moment.
	We build rooted trees $V_0,V_1,V_2,\dots$ and moments $f_1<f_2<\cdots$ such that the root of $V_n$ is $k_n$-full at moment $f_{n+1}$ (\wref{fig:trees}).
	The tree $V_0$ is a single vertex, $k_0=0$, and $f_1$ is any moment.

	Given $V_{n-1}$ and $f_n$, let $k_n\le m-k_{n-1}$ be the largest number such that the left side of \wref{eq:poly-sum} with $f=f_n$, $a=k_{n-1}$ and $b=k_n$ is at most $c$.
	The root of $V_n$ is joined to disjoint copies of $V_{n-1}$ by edges of frequency $f_n$.
	Their number is the number of classes in the chains of rank $k_{n-1}+1,\dots,k_{n-1}+k_n$.
	All edges inside these copies have smaller frequencies, so they are inserted earlier.
	When the edges at the new root are inserted, the $k_{n-1}$ lightest chains are blocked by the children, and nothing else is.
	So the new root fills the chains of the next $k_n$ ranks, one after the other.
	Let $j$ be the index of $f_n$, and let $f_{n+1}>f_n$ be a moment of index $j-k_{n-1}$.
	The chains used by the root of $V_n$ have the ranks $1,\dots,k_n$ at moment $f_{n+1}$, as desired.
	By the choice of $k_n$, every vertex has density at most $c$, also with one more edge of frequency $f_n$ or larger at the root of $V_n$.

	\emph{Growth.}
	Let $x_n=k_n/m$.
	For $0\le x\le\frac12$ we have
	\[
		\int_x^{2x+\eta}2^{-y}\dd y\;\le\;\frac{2^{-x}-2^{-2x}}{\ln2}+\eta\;\le\;\cs+\eta\,,
	\]
	because $z-z^2$ is decreasing for $z=2^{-x}\ge\frac1{\sqrt2}$.
	Hence, if $x_{n-1}\le\frac12$, then \wref{eq:poly-sum} shows that $k_n\ge m(x_{n-1}+\eta)-1$ or $k_n=m-k_{n-1}$.
	The first case gives $x_n\ge x_{n-1}+\eta-\frac1m\ge x_{n-1}+\frac\eta2$.
	So after finitely many steps either $k_n=m-k_{n-1}$, or $x_n>\frac12$ for the first time.
	In the second case $\int_{x_n}^12^{-y}\dd y<\cs$, and \wref{eq:poly-sum} gives $k_{n+1}=m-k_n$.

	\emph{The end.}
	So there is an $n$ with $k_n=m-k_{n-1}$.
	Join the root of $V_n$ to one more copy of $V_{n-1}$ by an edge of frequency $f_n$.
	Whichever of its edges comes last, the $k_{n-1}$ lightest chains are blocked by the child, and all other chains are blocked by the root of $V_n$.
	The greedy algorithm is stuck, and $\Dmax\le c$.
\end{proof}

We also ran the greedy algorithm on such trees.
For example, $m=4$ and $B=6$ give a tree with $667{,}345$ edges and $\Dmax=0.321$, and the algorithm gets stuck at the last edge of the root.
For $m=192$ and $B=30{,}000$, the construction works from density $0.2995$ on.

\section{Nine Letters: Density 0.2796}\label{sec:poly-word}

For small frequencies we cannot choose the chains freely.
If all periods are powers of two times a constant, a class changes its chain only when it is split into three or five parts, and small frequencies cannot wait for that.
We solve this with a better starting point, a word, and with a fixed plan for the splits.
In this section we prove \wref{thm:word}.

\subsection{Classes from a Word}

Let $w$ be a word of length $M$ over the letters $1,\dots,N$, repeated periodically, so that every day has a letter.
Let $c_j$ be the number of occurrences of the letter $j$ in $w$, and $\mu_j=c_j/M$.
Number the days with letter $j$ in increasing order by the integers.
For $s\ge1$ and $0\le a<s$, let $C_j(a,s)$ be the set of the days whose number is $\equiv a\pmod s$.
This class has load $\mu_j/s$; it takes every $s$-th day with letter $j$.
Let $G_j(s)$ be the largest distance between a day with letter $j$ and the $s$-th next day with letter $j$.
Then the gap of $C_j(a,s)$ is at most $G_j(s)$.
Note that $G_j$ is increasing and $G_j(s+c_j)=G_j(s)+M$.

\begin{figure}[t]
	\centering
	\adjustbox{max width=\linewidth}{\includegraphics{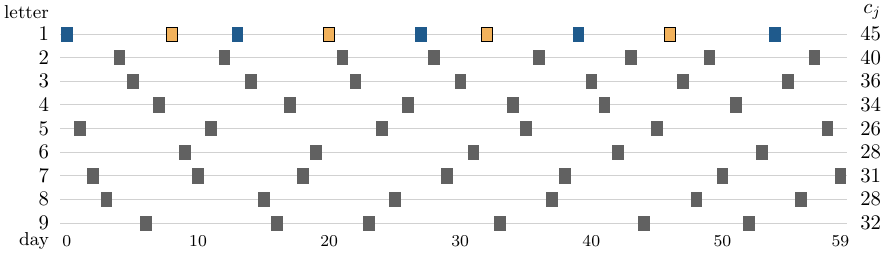}}
	\caption{%
		The first $60$ of the $300$ days of the word.
		Row $j$ marks the days with letter $j$.
		In the first row, the two colors show the two classes $C_1(0,2)$ and $C_1(1,2)$: every second day with letter~$1$.%
	}
	\label{fig:poly-word}
\end{figure}

We use $M=300$ and $N=9$.
The word is listed in \wref{app:poly-system}; \wref{fig:poly-word} shows its beginning.
The numbers $c_j$ lie between $26$ and $45$, and the letters are spread well: a single letter has gap $G_j(1)\le14$.

\subsection{The Split Plan}\label{sec:poly-plan}

Fix a rooted tree for every letter $j$.
Its nodes are pairs $(a,s)$ and stand for the classes $C_j(a,s)$.
The root is $(0,1)$, and every node $(a,s)$ has a \emph{factor} $z\in\{2,3,5\}$ and the $z$ children $(a+\beta s,\,zs)$ with $\beta\in\{0,\dots,z-1\}$.
So a class is the disjoint union of its children.
Our factors are listed in \wref{app:poly-system}.
Only eight nodes have a factor other than $2$, so for large frequencies there are only halvings.

\begin{figure}[t]
	\centering
	\adjustbox{max width=\linewidth}{\includegraphics{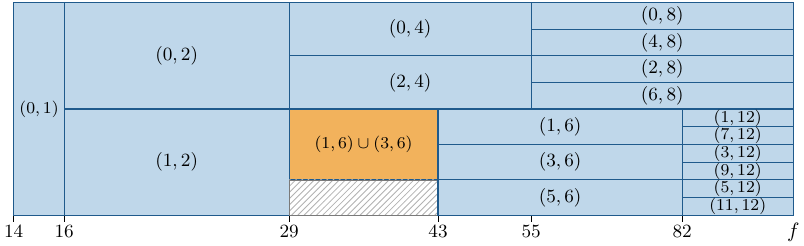}}
	\caption{%
		The classes of letter $1$ that are offered to edges of frequency $f$, for $14\le f\le110$ (logarithmic scale).
		The height of a cell is the load of the class.
		The node $(1,2)$ has factor~$3$.
		From $f=G_1(4)=29$ on, two of its children can be used together; from $f=G_1(6)=43$ on, all three are used separately.
		In between, the hatched days are not offered.%
	}
	\label{fig:splitplan}
\end{figure}

For $f\ge14$ we define $\cC_f$ as follows; see \wref{fig:splitplan}.
Start with the nine roots and replace a node $(a,s)$ with factor $z$ by its children whenever $G_j(zs)\le f$.
Let $(a,s)$ be a node that is not replaced, and let $k<z$ be maximal with $G_j(ks)\le f$.
For $k=1$ we put $C_j(a,s)$ into $\cC_f$.
For $k\ge2$ we can already use unions of children.
We put the unions over $\beta\in P$ into $\cC_f$, where $P$ runs through the sets
\[
	\{0,1\}\ \text{ for } z=3,\,k=2;\qquad
	\{0,2,4\}\ \text{ for } z=5,\,k=2;\qquad
	\{0,2\},\,\{1,3\}\ \text{ for } z=5,\,k\in\{3,4\}.
\]
Cyclically, two consecutive elements of such a set $P\subseteq\Z_z$ have distance at most $k$, so the union has gap at most $G_j(ks)\le f$.

For $4\le f<14$ we use unions of whole letters.
Go through all unions of at most four letters in the order of increasing load, unions of equal load in the order of the numbers $\sum_{j\in S}2^{j}$ for the set $S$ of their letters, and select a union if its gap is at most $f$ and if it contains no union that was selected before.
The selected unions form $\cC_f$.
They may overlap, so (N1) fails here.

Ties between classes of equal load are broken by the order of selection for $f<14$.
For $f\ge14$, a class that came into use at the larger frequency comes first, that is, the class with the larger bound $G_j(ks)$ or $G_j(s)$ for its gap, and then the class of the smaller letter.
(All classes of one letter with the same load and the same bound are equivalent for the proof below.)

\begin{lemma}[Nesting]\label{lem:poly-nested}
	\textup{(N1)} holds for all $f\ge14$, and \textup{(N2)} holds for all $f\le f'$ with $f'\ge14$.
	So \wref{lem:poly-block} applies to every edge of frequency at least $14$.
\end{lemma}
\begin{proof}
	For $f'\ge14$, every class in $\cC_{f'}$ lies within a letter.
	This settles $f<14$.
	For $f\ge14$, the claims follow from the tree structure, together with the fact that $\{0,2\}$ and $\{1,3\}$ are contained in or disjoint from $\{0,2,4\}$.
\end{proof}

\subsection{The Worst Case up to Frequency 5606}\label{sec:poly-phases}

Let $c=0.2796$, and consider the greedy algorithm on an arbitrary instance with $\Dmax\le c$.
All frequencies are at least $4$.
We compute what an adversary can achieve.

When the edge $uv$ of frequency $f$ is inserted, both ends have density at most $c-1/f$ from edges of frequency at most $f$.
We let the adversary combine any two vertices that are possible at this time, no matter whether they fit together in one graph.
For each vertex we only remember a coarse \emph{state}, and for every state $\sigma$ we maintain a lower bound $E(\sigma)$ for the density of a vertex in this state.
Between two changes of the family $\cC_f$ we only consider the largest $f$, because it has the smallest density $1/f$.
All this helps the adversary.
Whenever $E$ changes, we repeat the step for the same $f$ until nothing changes.
There are three phases with different states.

\paragraph{Phase 1: $4\le f\le13$}
The state is the set $S$ of letters in use.
For all states $S$, $S'$ with $E(S),E(S')\le c-1/f$, we determine the choice of the greedy algorithm, that is, the first union $U\in\cC_f$ that is disjoint from $S\cup S'$, and we lower $E(S\cup U)$ to $E(S)+1/f$ if this is smaller.
If there is no such $U$, the proof fails.

\paragraph{Phase 2: $14\le f\le28$}
In this range, no child of a root is split.
Let $z_j$ be the factor of the root of letter $j$.
The state is the vector $x$, where $x_j\in\{0,\dots,z_j\}$ is the number of children of root $j$ in use.
At frequency $f$, all classes of letter $j$ consist of the same number $a_j$ of children.
They are the whole letter ($a_j=z_j$), one union of two children ($a_j=2$, $z_j=3$), or single children ($a_j=1$).
A letter in use after phase~1 has $x_j=z_j$.
Put $n_j=2$ in the second case and $n_j=z_j$ otherwise.
If all classes of letter $j$ are blocked for $uv$, then $x_j(u)+x_j(v)\ge n_j$.
(For the whole letter, note that up to this time $x_j\in\{0,z_j\}$.)

The greedy algorithm tries the letters in the order of the load of their classes.
So $uv$ can get a class of letter $j$ only if $x_i(u)+x_i(v)\ge n_i$ for all letters $i$ that come before $j$.
For given $x=x(u)$, this requires a state $y$ with $E(y)\le c-1/f$ and $y_i\ge n_i-x_i$ for all these $i$.
If there is such a state, we lower $E(x+a_je_j)$ to $E(x)+1/f$, provided that $x_j+a_j\le z_j$ and $E(x)\le c-1/f$; here $e_j$ is the $j$-th unit vector.
If the adversary can block all letters, the proof fails.

\paragraph{Phase 3: $29\le f\le5606$}
The state is the load $T$, which we first compute from the states of phase~2.
Now $E(T)$ is a lower bound for the density of a vertex with load \emph{at least} $T$.
Let $\ell_1\le\dots\le\ell_q$ be the loads of the classes in $\cC_f$, let $L_k=\ell_1+\dots+\ell_k$, and let $t_f=\max\{T:E(T)\le c-1/f\}$ be the largest possible load of a neighbor.
By \wref{lem:poly-block}, $uv$ gets the $(k+1)$-st class only if $L_k\le T(u)+T(v)\le T(u)+t_f$.
So for all $k<q$ and all $T\ge L_k-t_f$ with $E(T)\le c-1/f$, we lower $E(T+\ell_{k+1})$ to $E(T)+1/f$ if this is smaller, and we keep $E$ monotone.
If $L_q\le2t_f$, the proof fails.
The loads are kept as multiples of $1/400{,}000$, rounded up.

\subsection{Large Frequencies}\label{sec:poly-tail}

For $f>5606$, all splits into three or five parts have been made, so $\cC_f$ covers all days and every class is only halved from now on.
The gaps are close to ideal.
Let
\[
	\delta\;=\;\max_{j,s}\bigl(G_j(s)-s/\mu_j\bigr)\;=\;\tfrac{72}{17}\;\approx\;4.24\,,\qquad \epsilon\;=\;\delta/5600\;<\;0.0008\,.
\]
(It suffices to consider $s\le c_j$.)
We claim that
\begin{equation}\label{eq:poly-gap}
	G_j(s)\le f\qquad\text{whenever}\qquad s/\mu_j\le f/(1+\epsilon)\quad\text{and}\quad f>5606\,.
\end{equation}
If $s/\mu_j\ge5600$, then $G_j(s)\le s/\mu_j+\delta\le(1+\epsilon)s/\mu_j\le f$.
Otherwise $G_j(s)\le5600+\delta<f$.

A class $C_j(a,s)\in\cC_f$ has $G_j(2s)>f$, since it is not halved yet.
By \wref{eq:poly-gap}, this means $2s/\mu_j>f/(1+\epsilon)$, so its loss $f\mu_j/s$ is less than $2(1+\epsilon)$.
For $x\ge0$, let $\Lo(x)$ be the smallest number such that for all $f>5606$ the classes in $\cC_f$ of loss at most $\Lo(x)$ have total load more than $x$; for $x\ge1$, put $\Lo(x)=2(1+\epsilon)$.
This is a nondecreasing step function.
We get an upper bound for it from the $13$ chains of our system (\wref{app:poly-system}): the losses are largest just before one of the chains is halved, so $13$ moments have to be compared.

\begin{lemma}[Large Frequencies]\label{lem:poly-tail}
	Assume that for all vertices $u$, after all edges of frequency at most $5606$,
	\[
		\Phi(u)\;:=\;D(u)+\int_{T(u)}^{1/2}\frac{\dd\tau}{\Lo(\tau+\frac12)}\;>\;c\,.
	\]
	Then the greedy algorithm does not get stuck.
\end{lemma}
\begin{proof}
	We show that $\Phi(u)>c$ stays true for all vertices.
	This implies $T(u)<\frac12$, since otherwise $D(u)\ge\Phi(u)>c$.
	So $T(u)+T(v)<1$ for the next edge $uv$, and there is a free class.

	Let $f$ be the frequency of $uv$ and $a$ the load of the class it gets.
	The lighter classes are blocked and have total load at most $T(u)+T(v)<T(u)+\frac12$.
	Hence $af\le\Lo(T(u)+\frac12)$, and $D(u)$ grows by $\frac1f\ge a/\Lo(T(u)+\frac12)$.
	The integral decreases by at most the same amount, because $T(u)$ grows by $a$ and $\Lo$ is nondecreasing.
	So $\Phi(u)$ does not decrease, and neither does $\Phi(v)$.
\end{proof}

This is the argument of \wref{pro:poly-many} with the measured losses $\Lo$ in place of~$2^y$ and with a head start: the density that a vertex must have collected before the last phase.

\subsection{The Computation}\label{sec:poly-computation}

The program \texttt{verify.py} carries out the three phases and checks the assumption of \wref{lem:poly-tail}, that is,
\begin{equation}\label{eq:poly-final}
	E(T)+\int_T^{1/2}\frac{\dd\tau}{\Lo(\tau+\frac12)}\;>\;c\qquad\text{for all }T\in[0,\tfrac12]\,.
\end{equation}
It uses integer arithmetic only and always rounds in favor of the adversary: loads up, densities and the integral down.
It is a Python program of about $300$ lines and needs a few seconds.
Phase~2 ends with $7183$ states of density at most $c$.
Phase~3 treats $104$ frequencies.
For $c=0.2796$, no phase fails, and the left side of \wref{eq:poly-final} is always at least $c+0.00003$.
This completes the proof of \wref{thm:word}.\proofend

\medskip
For $c=0.2797$, the check fails.
A second program, \texttt{independent\_density.py}, was written from the text of this section alone, with other data structures and a finer grid.
It confirms the result and finds the same numbers of states and frequencies.
We found word and plan by local search, with a floating-point version of the same computation as objective.
The computation uses that the frequencies are integers: between two changes of the family $\cC_f$, the largest integer frequency is the worst case.
So it says nothing about the real numbers $F(e)$ of \wref{sec:poly-heat}, and \wref{thm:word} does not improve \wref{thm:heat}.

\section{Compact and Explicit Schedules}\label{sec:poly-explicit}

The greedy algorithm returns one class per edge.
This is a compact description of the schedule, with $O(\log f(e))$ bits for every edge~$e$.
From it we can compute all meetings of a given day, or the next meeting of a given edge, in polynomial time.

An explicit schedule lists the matchings of all days until the schedule repeats.
For the classes above, this can take a number of days proportional to the largest frequency, which is exponential in the size of the input if the frequencies are given in binary.
But we can avoid large frequencies altogether.

\begin{corollary}[Explicit Schedules]\label{cor:poly-explicit}
	Let $\Delta$ be the maximum degree of $G$ (counting parallel edges), let $0<\epsilon\le1$ and $K=\lceil\Delta/\epsilon\rceil$.
	\begin{thmenumerate}{cor:poly-explicit}
		\item \label{cor:poly-explicit-a} If $\Dmax\le\frac4{15}-\epsilon$, there is a schedule that repeats after at most $3K$ days.
		\item \label{cor:poly-explicit-b} If $\Dmax\le0.2796-\epsilon$, there is a schedule that repeats after at most $405K$ days.
		\item \label{cor:poly-explicit-c} If $\Dmax\le0.2796$, there is a schedule that repeats after $O(\Delta)$ days.
		\item \label{cor:poly-explicit-d} Every OPS instance has a schedule of heat at most $\frac{15}4(1+\epsilon)\,\Gs$ that repeats after at most $\frac{45}4(1+\epsilon)\Delta/\epsilon$ days.
	\end{thmenumerate}
	All these schedules can be computed and written down day by day in time polynomial in the size of the input and $1/\epsilon$.
\end{corollary}
\begin{proof}
	We cap the frequencies at $K$: let $f'(e)=\min\{f(e),K\}$.
	Since $\frac1{f'(e)}\le\frac1{f(e)}+\frac1K$, every local density grows by at most $\Delta/K\le\epsilon$.
	A schedule for $f'$ is also a schedule for $f$.
	So in (a) and (b), we can run the greedy algorithms of \wref[Theorems]{thm:two} and~\ref{thm:word} on $f'$, and it remains to bound the period of their schedules if all frequencies are at most~$K$.

	(a) Let $2^i$ be the largest power of two with $2^i\le K$.
	All periods in the even chain divide $2^i$.
	A period $3\cdot2^k\le K$ in the odd chain has $k<i$, so it divides $3\cdot2^i$.
	Hence the schedule repeats after $3\cdot2^i\le3K$ days.

	(b) For $f<14$, the classes are unions of letters, which repeat after $300$ days.
	In general, the class $C_j(a,s)$ repeats after $300k$ days if $s$ divides $kc_j$, for example for $k=s/\gcd(s,c_j)$.
	Let $s=2^i\,o$ with $o$ odd.
	By \wref{tab:poly-plan}, $o$ divides $c_j$ for $j\le3$, and $o\in\{1,3,9\}$ for $j\ge4$.
	So $s/\gcd(s,c_j)$ always divides $9\cdot2^i$.
	If the greedy algorithm uses the node $(a,s)$ for a frequency at most $K$, then $s/\mu_j\le G_j(s)\le K$, because $s/\mu_j$ is the average distance between a day with letter $j$ and the $s$-th next one.
	This gives $2^i\le s\le\mu_jK\le0.15\,K$.
	If it uses a union of children of $(a,s)$, the same holds for $(a,s)$, and the children have the same $2^i$.
	So if $2^i$ is the largest power of two that occurs, the schedule repeats after $300\cdot9\cdot2^i\le2700\cdot0.15\,K=405K$ days.

	(c) The computation of \wref{sec:poly-computation} also succeeds for $c=0.27962$.
	So \wref{thm:word} holds with this value, and we can argue as in (b) with $\epsilon=0.00002$.

	(d) Raise all growth rates below $\epsilon\Gs/\Delta$ to this value.
	Then $\Gs$ grows by a factor of at most $1+\epsilon$.
	So the schedule of \wref{thm:heat} for the new rates has heat at most $\frac{15}4(1+\epsilon)\,\Gs$, and this also holds for the old rates.
	For the new rates, all values $F(e)$ in \wref{sec:poly-heat} are at most $\frac{15}4(1+\epsilon)\Delta/\epsilon$.
	As in (a), the classes of all edges that are not heavy repeat after at most three times as many days.
	The heavy edges use all remaining days, so they do not change the period.

	In all four cases the number of days is polynomial, and every day has at most $|V|/2$ meetings.
\end{proof}

A vertex of degree $\Delta$ needs $\Delta$ different days in every period.
So up to the constant factor, the period in (c) is as short as possible.
Our constant is huge, about $2\cdot10^7$.

%% file: appendix.tex
\section{Notation Index}
\label{app:notation}

We collect used notation here for reference.

\subsection{Both Problems}
\begin{notations}
	\notation{$\N$, $\N_0$, $\Z$, $\R$}
		natural numbers $\N = \{1,2,3,\ldots\}$,
		$\N_0 = \N \cup \{0\}$,
		integers $\Z$, and real numbers $\R$.
	\notation{$G=(V,E)$}
		finite multigraph without loops; the vertices are persons, and the edges are pairs of persons who want to meet.
	\notation{$S$, $S(t)$}
		schedule; $S(t)$ is the matching that meets on day~$t$.
	\notation{$r_S(e)$}
		recurrence time of the edge $e$ in $S$: the smallest $r$ such that $e$ meets at least once in any $r$ consecutive days.
	\notation{$g(e)$, $g_i$}
		growth rate of the edge~$e$, or of bamboo~$i$.
	\notation{$f(e)$}
		frequency of the edge $e$ in the decision version: we require $r_S(e)\le f(e)$.
	\notation{$h(S)$}
		heat of $S$; $h(S)=\max_{e\in E}g(e)\cdot r_S(e)$.
	\notation{$\OPT$}
		minimum heat (or height) of a schedule.
	\notation{$\Gs$}
		largest sum of growth rates at a vertex; $\Gs=\max_{v\in V}\sum_{e\ni v}g(e)$.
	\notation{$D(v)$, $\Dmax$}
		local density of the vertex $v$, $D(v)=\sum_{e\ni v}1/f(e)$, and its maximum over all vertices.
\end{notations}

\subsection{Bamboo Garden Trimming}
\begin{notations}
	\notation{$A=(a_i)_{i\in J}$}
		instance of Pinwheel Scheduling with the period $a_i$ for job~$i$; written as a list.
	\notation{$D(A)$}
		density of~$A$; $D(A)=\sum_i1/a_i$.
	\notation{$A\sqcup B$}
		union of two instances with disjoint job sets.
	\notation{$A_{\le M}$, $A_{>M}$}
		jobs of $A$ with period at most~$M$, or larger than~$M$.
	\notation{$\lfloor\alpha A\rfloor$}
		relaxed instance with the periods $\lfloor\alpha a_i\rfloor$.
	\notation{$\sigma(d)$, $\none$}
		job that the schedule $\sigma$ visits on day~$d$; $\sigma(d)=\none$ if day $d$ is idle.
	\notation{$\capa(A)$}
		capacity: largest fraction of idle days in a cyclic schedule for~$A$, and $-\infty$ if $A$ is infeasible.
	\notation{$\idle_\sigma(d)$}
		number of idle days of $\sigma$ before day~$d$.
	\notation{$\operatorname{fill}(\sigma,\tau)$}
		schedule that puts $\tau$ into the idle days of~$\sigma$, in order.
	\notation{$\Lambda$}
		cutoff of the capacity test; $\Lambda=M_{2080}$ with $M_0=520$ and $M_{j+1}=1024\,(M_j+1)^{M_j}$.
	\notation{$C$, $t$}
		core and budget of a local edit.
	\notation{$\old_u$, $\free$}
		cells of an edit: whatever happens on day $u$ of the original stretch, and a new idle day.
\end{notations}

\subsection{Poly Scheduling}
\begin{notations}
	\notation{$C$, $|C|$}
		class (nonempty periodic set of days) and its load, the fraction of days that it contains.
	\notation{$f\cdot|C|$}
		loss of the class $C$ for the frequency~$f$.
	\notation{$\cC_f$}
		family of classes that the greedy algorithm uses for the frequency~$f$.
	\notation{$T(u)$, $D(u)$}
		during the algorithm: total load of the classes at $u$, and density of the edges that have been inserted at~$u$.
	\notation{$x_0(u)$, $x_1(u)$}
		loads of $u$ on the even and on the odd days; $T(u)=x_0(u)+x_1(u)$.
	\notation{$F(e)$}
		$F(e)=\frac{15}4\,\Gs/g(e)$; in \wref{sec:poly-daily}, $F(e)=c\,\Gs/g(e)$ for some $c\ge\frac{15}4$.
	\notation{$\cs$}
		limit of the greedy algorithm for large frequencies; $\cs=(\sqrt2-1)/(2\ln2)\approx0.2988$.
	\notation{$\mu_j$}
		fraction of the days with letter~$j$.
	\notation{$C_j(a,s)$, $G_j(s)$}
		class that takes every $s$-th day with letter~$j$, and the largest distance between a day with letter $j$ and the $s$-th next one.
\end{notations}

\section{The 67 Cores}\label{app:cores}

The pairs $(C,t)$ of \wref{pro:finite} have one of the following forms, where $C$ is a list of periods with density less than~1.
\begin{enumerate}
	\item $t=2$, and $C$ consists of the period~3 and of periods in $\{4,\dots,7\}$, at most two of them equal to~6, but $C\ne(3,6,6)$.
		There are 35 such cores.
	\item $t=3$, and $C$ consists of $(3,6,6)$ and at least one period in $\{8,\dots,11\}$.
		There are 27 such cores.
	\item $t=3$, and $C=(3,6,6,c)$ with $12\le c\le15$.
		There are 4 such cores.
	\item $t=4$, and $C=(3,6,6)$.
\end{enumerate}
The core chosen in Step~4 of the construction always has one of these forms: its density is less than~1 by~\wref{eq:density}, because $x$ has idle days.

\wref{tab:edits} lists the 35 cores that have a cyclic schedule with an idle day, and \wref{tab:closed} the other~32.
In these tables, \emph{states} is the number of vertices of the graph $G_C$, \emph{rules} is the number of rules in the certificate, and \emph{window} is the largest number of days that may pass until a rule is completed.
The columns \emph{rows} and \emph{bound} refer to the check inside of Lean.

{\small
\begin{longtable}{@{}lrrrrrr@{}}
	\caption{%
		The 35 cores with edits.
		The last row contains sums, and maxima for \emph{window} and \emph{bound}.%
	}%
	\label{tab:edits}\\[1ex]
	\toprule
	& & & & & \multicolumn{2}{c}{Lean}\\
	\cmidrule(l){6-7}
	core $C$ & $t$ & states & rules & window & rows & bound\\
	\midrule
	\endfirsthead
	\toprule
	& & & & & \multicolumn{2}{c}{Lean}\\
	\cmidrule(l){6-7}
	core $C$ & $t$ & states & rules & window & rows & bound\\
	\midrule
	\endhead
	\bottomrule
	\endfoot
	$(3)$ & 2 & 3 & 3 & 2 & 3 & 2\\
	$(3,4)$ & 2 & 8 & 6 & 5 & 12 & 6\\
	$(3,5)$ & 2 & 11 & 9 & 5 & 15 & 7\\
	$(3,6)$ & 2 & 14 & 11 & 6 & 18 & 8\\
	$(3,7)$ & 2 & 17 & 13 & 8 & 21 & 9\\
	$(3,4,5)$ & 2 & 18 & 15 & 11 & 42 & 14\\
	$(3,4,6)$ & 2 & 25 & 31 & 17 & 51 & 21\\
	$(3,4,7)$ & 2 & 33 & 30 & 19 & 60 & 22\\
	$(3,5,5)$ & 2 & 28 & 30 & 13 & 54 & 16\\
	$(3,5,6)$ & 2 & 36 & 40 & 14 & 66 & 18\\
	$(3,5,7)$ & 2 & 46 & 49 & 22 & 78 & 25\\
	$(3,6,7)$ & 2 & 61 & 121 & 37 & 96 & 41\\
	$(3,7,7)$ & 2 & 78 & 189 & 26 & 114 & 30\\
	$(3,5,6,7)$ & 2 & 76 & 68 & 22 & 282 & 26\\
	$(3,5,7,7)$ & 2 & 104 & 120 & 24 & 342 & 29\\
	$(3,6,6,7)$ & 2 & 128 & 504 & 131 & 357 & 137\\
	$(3,6,7,7)$ & 2 & 168 & 405 & 45 & 432 & 50\\
	$(3,7,7,7)$ & 2 & 234 & 645 & 25 & 525 & 29\\
	$(3,6,6,8)$ & 3 & 162 & 328 & 63 & 417 & 69\\
	$(3,6,6,9)$ & 3 & 200 & 393 & 49 & 477 & 55\\
	$(3,6,6,10)$ & 3 & 246 & 558 & 37 & 537 & 42\\
	$(3,6,6,11)$ & 3 & 296 & 684 & 69 & 597 & 73\\
	$(3,6,6,8,10)$ & 3 & 348 & 295 & 32 & 2{,}099 & 39\\
	$(3,6,6,8,11)$ & 3 & 456 & 457 & 63 & 2{,}357 & 72\\
	$(3,6,6,9,9)$ & 3 & 352 & 329 & 37 & 2{,}159 & 43\\
	$(3,6,6,9,10)$ & 3 & 478 & 508 & 33 & 2{,}477 & 40\\
	$(3,6,6,9,11)$ & 3 & 612 & 735 & 49 & 2{,}795 & 58\\
	$(3,6,6,10,10)$ & 3 & 656 & 740 & 40 & 2{,}855 & 47\\
	$(3,6,6,10,11)$ & 3 & 828 & 1{,}091 & 47 & 3{,}233 & 56\\
	$(3,6,6,11,11)$ & 3 & 1{,}068 & 1{,}667 & 81 & 3{,}671 & 90\\
	$(3,6,6,12)$ & 3 & 346 & 656 & 93 & 657 & 97\\
	$(3,6,6,13)$ & 3 & 396 & 596 & 96 & 717 & 102\\
	$(3,6,6,14)$ & 3 & 446 & 814 & 96 & 777 & 102\\
	$(3,6,6,15)$ & 3 & 496 & 858 & 90 & 837 & 96\\
	$(3,6,6)$ & 4 & 50 & 68 & 39 & 81 & 41\\
	\midrule
	total & & 8{,}524 & 13{,}066 & 131 & 29{,}311 & 137\\
\end{longtable}

\begin{longtable}{@{}llrlr@{}}
	\caption{%
		The 32 cores without a cyclic schedule that has an idle day.
		Lean checks nine maximal cores.
		Each of the others has the same length as the core in the column \emph{checked as} and entrywise at most its periods.%
	}%
	\label{tab:closed}\\[1ex]
	\toprule
	core $C$ & cyclic schedules & states & checked as & Lean rows\\
	\midrule
	\endfirsthead
	\toprule
	core $C$ & cyclic schedules & states & checked as & Lean rows\\
	\midrule
	\endhead
	\bottomrule
	\endfoot
	$(3,4,4)$ & without idle days & 12 & itself & 33\\
	$(3,4,4,7)$ & none & 0 & itself & 120\\
	$(3,4,5,5)$ & none & 0 & $(3,4,7,7)$ & \\
	$(3,4,5,6)$ & none & 0 & $(3,4,7,7)$ & \\
	$(3,4,5,7)$ & none & 0 & $(3,4,7,7)$ & \\
	$(3,4,6,6)$ & without idle days & 26 & $(3,4,7,7)$ & \\
	$(3,4,6,7)$ & without idle days & 33 & $(3,4,7,7)$ & \\
	$(3,4,7,7)$ & without idle days & 54 & itself & 255\\
	$(3,5,5,5)$ & without idle days & 30 & $(3,5,5,7)$ & \\
	$(3,5,5,6)$ & without idle days & 38 & $(3,5,5,7)$ & \\
	$(3,5,5,7)$ & without idle days & 50 & itself & 222\\
	$(3,5,6,6)$ & without idle days & 56 & itself & 234\\
	$(3,5,6,7,7)$ & none & 0 & $(3,5,7,7,7)$ & \\
	$(3,5,7,7,7)$ & none & 0 & itself & 1{,}070\\
	$(3,6,6,7,7)$ & without idle days & 100 & $(3,7,7,7,7)$ & \\
	$(3,6,7,7,7)$ & without idle days & 138 & $(3,7,7,7,7)$ & \\
	$(3,7,7,7,7)$ & without idle days & 336 & itself & 1{,}778\\
	$(3,6,6,8,8)$ & without idle days & 192 & $(3,6,6,8,9)$ & \\
	$(3,6,6,8,9)$ & without idle days & 250 & itself & 1{,}841\\
	$(3,6,6,8,9,11)$ & none & 0 & $(3,6,6,11,11,11)$ & \\
	$(3,6,6,8,10,10)$ & none & 0 & $(3,6,6,11,11,11)$ & \\
	$(3,6,6,8,10,11)$ & none & 0 & $(3,6,6,11,11,11)$ & \\
	$(3,6,6,8,11,11)$ & none & 0 & $(3,6,6,11,11,11)$ & \\
	$(3,6,6,9,9,10)$ & without idle days & 72 & $(3,6,6,11,11,11)$ & \\
	$(3,6,6,9,9,11)$ & without idle days & 72 & $(3,6,6,11,11,11)$ & \\
	$(3,6,6,9,10,10)$ & without idle days & 72 & $(3,6,6,11,11,11)$ & \\
	$(3,6,6,9,10,11)$ & without idle days & 72 & $(3,6,6,11,11,11)$ & \\
	$(3,6,6,9,11,11)$ & without idle days & 72 & $(3,6,6,11,11,11)$ & \\
	$(3,6,6,10,10,10)$ & without idle days & 324 & $(3,6,6,11,11,11)$ & \\
	$(3,6,6,10,10,11)$ & without idle days & 360 & $(3,6,6,11,11,11)$ & \\
	$(3,6,6,10,11,11)$ & without idle days & 460 & $(3,6,6,11,11,11)$ & \\
	$(3,6,6,11,11,11)$ & without idle days & 1{,}128 & itself & 17{,}043\\
	\midrule
	total & & 3{,}947 & & 22{,}596\\
\end{longtable}
}

\section{Formal Proofs and Programs}\label{app:formal}

We used Lean~4~\cite{DeMouraUllrich2021}, version 4.33.1, with the library Mathlib~\cite{Mathlib2020}, version 4.33.1.
The definitions and the main statements are reproduced in \wref{app:lean}, \wref{app:map} relates the lemmas of this paper to their formal counterparts, and \wref{app:checks} lists the programs.
Everything is available at \repourl.

\subsection{Bamboo Garden Trimming}

\begin{theorem}[5/4-Approximation, verified in Lean]\label{thm:lean}
	Let $\Lambda=M_{2080}$.
	Let $g$ be a nonempty list of positive integers.
	There is an $H$ such that the test with cutoff $\Lambda$ accepts $A(H+1)$ and rejects $A(H)$.
	For every such~$H$, every schedule for the growth rates $g$ has height at least $H+1$, and there is a schedule of height at most $\lfloor\frac54(H+1)\rfloor$.
\end{theorem}

\paragraph{The argument}
The formal version of \wref[Sections]{sec:prelim} to~\ref{sec:edits} has 2{,}373 lines and follows the text closely.
A reader might notice the following differences.
The residue classes of \wref{lem:powers} are found by a counting argument instead of an explicit formula.
In Step~3, the formal proof also treats those medium jobs like long jobs whose periods are at least $1024p$.
In Step~5, it puts the medium jobs into all idle days of~$y'$, not only into the days~$z_f$.
The versions in this paper make it easier to compute the schedule.

\paragraph{The finite check}
The certificate is stored in 44 generated Lean files with 51{,}907 rows.
A checker, which is itself a Lean function, examines these rows, and a soundness theorem (727 lines) states that \wref{pro:finite} holds if the checker accepts.
The kernel of Lean evaluates the checker, in 247 separate theorems.
We do not use \lean{native\_decide}, so the compiler of Lean does not have to be trusted.
For technical reasons, the check inside of Lean works with all states that can be reached from the state in which all ages are~$0$, and obtains the bound $137$ instead of~$131$.
For the $32$ cores without idle days, it suffices to check $9$ maximal ones.

\paragraph{What has to be trusted}
The proof contains no \lean{sorry} and uses only the standard axioms \lean{propext}, \lean{Classical.choice} and \lean{Quot.sound}.
All modules were also replayed with the external checker \lean{leanchecker}.
So a reader who trusts Lean only has to check that the definitions in \wref{app:lean} express what we mean.
The gap theorem alone would also hold for the useless test that accepts exactly the feasible instances.
To show that our test is not of this kind, we also verified that, for every fixed cutoff, the capacity test is a comparison of $D(A_{>\Lambda})$ with an entry of a finite table (\lean{test\_iff\_table}).

\subsection{Poly Scheduling}

\begin{theorem}[Density 4/15 and Heat 15/4 $\Gs$, verified in Lean]\label{thm:leanpoly}
	Let $G$ be a multigraph without loops and with finitely many edges.
	\begin{thmenumerate}{thm:leanpoly}
		\item \label{thm:leanpoly-a} If $f(e)$ are positive integers with $\sum_{e\ni v}1/f(e)\le\frac4{15}$ for every vertex~$v$, there is a schedule in which every edge $e$ meets at least once in any $f(e)$ consecutive days.
		\item \label{thm:leanpoly-b} If $g(e)$ are positive real numbers with $\sum_{e\ni v}g(e)\le M$ for every vertex~$v$, there is a schedule such that, for every edge $e$ and every day~$t$, the edge $e$ meets on a day $s>t$ with $g(e)\,(s-t)\le\frac{15}4M$.
	\end{thmenumerate}
\end{theorem}

Here a schedule is a family of matchings, one for every day $t\in\Z$.
Part~(b) with $M=\Gs$ says that the heat is at most $\frac{15}4\,\Gs=3.75\,\Gs$.
The proof has about 800 lines and follows \wref[Sections]{sec:poly-two} and~\ref{sec:poly-heat}.
Both parts are derived from one statement for real frequencies.
There are two small differences to the text: frequencies in $[4,6)$ need no separate argument, and the heavy edges are not contracted; instead, the formal proof speaks of the edges at the two ends of a heavy edge.
Again, the proof uses only the three standard axioms.
To trust the two statements, it is enough to read the definitions of a multigraph, of a schedule and of its heat (37 lines) and the two theorems.

\subsection{What Is Not Formalized}

The formal proofs show that the schedules exist.
They do not cover the running times, the data structure of \wref{thm:main}, the limits in \wref[Theorems]{thm:limit} and~\ref{thm:greedylimit}, the daily rule, \wref{thm:word}, and the explicit schedules.
\wref{thm:word} is the only main result whose proof relies on a computation outside of Lean; we ran it with two separately written programs.

\section{The Statements in Lean}\label{app:lean}

The following definitions and theorems are copied from the two formal proofs.

\subsection{Bamboo Garden Trimming}

Schedules are functions from the natural numbers to \verb|Option|, where \verb|none| means that a day is idle.
Jobs are the positions of a list, and \verb|A[k]? = some b| says that the list \verb|A| has the entry \verb|b| at position~\verb|k|.
Division of natural numbers rounds down.
The number \verb|idle s p| counts the idle days among $0,\dots,p-1$.

{\small
\begin{verbatim}
def Serves (s : ℕ → Option ι) (i : ι) (b : ℕ) : Prop :=
  ∀ P, ∃ d, P ≤ d ∧ d < P + b ∧ s d = some i

def Feasible (A : List ℕ) : Prop :=
  ∃ s : ℕ → Option ℕ, ∀ k b, A[k]? = some b → Serves s k b

def relax (A : List ℕ) : List ℕ := A.map fun x => 5 * x / 4

/-- Height at the end of day d, before the cut of that day, of a bamboo i
    that grows by x per day. -/
def height (s : ℕ → Option ℕ) (i x : ℕ) : ℕ → ℕ
  | 0 => x
  | d + 1 => (if s d = some i then 0 else height s i x d) + x

def Achievable (g : List ℕ) (H : ℕ) : Prop :=
  ∃ s : ℕ → Option ℕ, ∀ i x, g[i]? = some x → ∀ d, height s i x d ≤ H

def periods (g : List ℕ) (H : ℕ) : List ℕ := g.map (H / ·)

/-- An exact periodic schedule for the jobs in S that uses no other jobs. -/
structure Cyc (S : Finset ι) (a : ι → ℕ) (s : ℕ → Option ι) (p : ℕ) : Prop where
  pos : 0 < p
  per : ∀ d, s (d + p) = s d
  mem : ∀ d i, s d = some i → i ∈ S
  srv : ∀ i ∈ S, Serves s i (a i)

/-- The capacity test at cutoff M. -/
def Test (M : ℕ) (a : ι → ℕ) : Prop :=
  ∃ s p, Cyc (Finset.univ.filter fun i => a i ≤ M) a s p ∧
    (p : ℚ) * ∑ i with M < a i, (1 : ℚ) / a i ≤ idle s p

def accept (Λ : ℕ) (A : List ℕ) : Prop :=
  if 2 ∈ A then accept Λ ((A.erase 2).map (· / 2))
  else if 2 ≤ A.count 3 then accept Λ (((A.erase 3).erase 3).map (· / 3))
  else if 3 ∈ A ∧ 3 ≤ A.count 6 then
    accept Λ ((((A.erase 3).erase 6).erase 6).erase 6 |>.map (· / 6))
  else Test Λ A.get

def cut : ℕ → ℕ
  | 0 => 520
  | n + 1 => 1024 * (cut n + 1) ^ cut n

def cutoff : ℕ := cut 2080

theorem dichotomy (A : List ℕ) :
    (Feasible A → accept cutoff A) ∧ (accept cutoff A → Feasible (relax A))

theorem bamboo_five_fourths {g : List ℕ} (hg : ∀ x ∈ g, 0 < x) (hne : g ≠ []) :
    ∃ H, accept cutoff (periods g (H + 1)) ∧ ¬ accept cutoff (periods g H) ∧
      (∀ H', Achievable g H' → H + 1 ≤ H') ∧ Achievable g (5 * (H + 1) / 4)

theorem bamboo_bisection {g : List ℕ} (hg : ∀ x ∈ g, 0 < x) {H : ℕ}
    (hacc : accept cutoff (periods g (H + 1)))
    (hrej : ¬ accept cutoff (periods g H)) :
    (∀ H', Achievable g H' → H + 1 ≤ H') ∧ Achievable g (5 * (H + 1) / 4)

theorem test_iff_table (Λ : ℕ) :
    ∃ (T : Finset (List ℕ)) (cap : List ℕ → ℚ), ∀ A : List ℕ,
      Test Λ A.get ↔ A.filter (· ≤ Λ) ∈ T ∧
        ((A.filter (Λ < ·)).map fun x : ℕ => (1 : ℚ) / x).sum
          ≤ cap (A.filter (· ≤ Λ))
\end{verbatim}
}

\subsection{Poly Scheduling}

Days are integers, and a schedule chooses a set of edges for every day.
The set of edges is finite; the set of vertices may be infinite.
In the sums, \verb|e with G.Inc e x| stands for the edges \verb|e| at the vertex \verb|x|.

{\small
\begin{verbatim}
structure Multigraph (V E : Type*) where
  fst : E → V
  snd : E → V
  ne : ∀ e, fst e ≠ snd e

def Multigraph.Inc (G : Multigraph V E) (e : E) (x : V) : Prop :=
  G.fst e = x ∨ G.snd e = x

/-- It has to be a matching: different edges of the same day have no common end. -/
def Multigraph.IsSchedule (G : Multigraph V E) (S : ℤ → Set E) : Prop :=
  ∀ t, ∀ e ∈ S t, ∀ e' ∈ S t, ∀ x, G.Inc e x → G.Inc e' x → e = e'

/-- Every edge e occurs at least once in any f e consecutive days. -/
def Respects (S : ℤ → Set E) (f : E → ℕ) : Prop :=
  ∀ e, ∀ t : ℤ, ∃ s, t ≤ s ∧ s < t + f e ∧ e ∈ S s

/-- After every day t, the next day s on which e occurs comes so early
    that g e * (s - t) ≤ H. -/
def HeatAtMost (S : ℤ → Set E) (g : E → ℝ) (H : ℝ) : Prop :=
  ∀ e, ∀ t : ℤ, ∃ s, t < s ∧ g e * ((s : ℝ) - t) ≤ H ∧ e ∈ S s

variable {V E : Type*} [Fintype E]

theorem density_four_fifteenths (G : Multigraph V E) (f : E → ℕ)
    (hf : ∀ e, 0 < f e)
    (hD : ∀ x, ∑ e with G.Inc e x, (1 / f e : ℝ) ≤ 4 / 15) :
    ∃ S, G.IsSchedule S ∧ Respects S f

theorem heat_fifteen_quarters (G : Multigraph V E) (g : E → ℝ)
    (hg : ∀ e, 0 < g e) (M : ℝ)
    (hM : ∀ x, ∑ e with G.Inc e x, g e ≤ M) :
    ∃ S, G.IsSchedule S ∧ HeatAtMost S g (15 / 4 * M)
\end{verbatim}
}

\section{Where to Find the Lemmas in the Formal Proofs}\label{app:map}

For Bamboo Garden Trimming, the files are in the directory \lean{bgt-lean/BGT54} of the repository.

{\small
\begin{longtable}{@{}>{\raggedright}p{4.0cm}>{\raggedright}p{7.3cm}p{3.6cm}@{}}
	\toprule
	paper & Lean & file\\
	\midrule
	\endhead
	\bottomrule
	\endfoot
	\wref{lem:reduction} & \lean{height\_le\_iff}, \lean{achievable\_iff} & \lean{Bamboo}\\
	\wref{lem:gap}, bisection & \lean{five\_fourths}, \lean{exists\_five\_fourths}, \lean{accept\_upper}, \lean{not\_accept\_zero} & \lean{Bamboo}\\
	\wref{lem:loop} & \lean{loop\_serves}, \lean{Cyc.loop} & \lean{Loop}\\
	\wref{lem:short} & \lean{exists\_same\_window}, \lean{exists\_cyc}, \lean{Cyc.short} & \lean{Loop}\\
	\wref{lem:fill} & \lean{fill\_old}, \lean{fill\_new} & \lean{Basic}\\
	\wref{lem:compress} & \lean{compress} & \lean{Elim}\\
	\wref{lem:powers} & \lean{exists\_residues}, \lean{pack\_pow2} & \lean{Packing}\\
	\wref{lem:half} & \lean{pack\_half} & \lean{Packing}\\
	\wref{lem:large} & \lean{serves\_split}, \lean{pack\_large\_aux}, \lean{pack\_large} & \lean{Packing}\\
	\wref{thm:gap} & \lean{accept\_of\_feasible}, \lean{feasible\_relax\_of\_accept}, \lean{dichotomy} & \lean{Algorithm}, \lean{Main}\\
	\wref{lem:time} (table) & \lean{test\_iff\_shortTest}, \lean{exists\_capacity}, \lean{test\_iff\_table} & \lean{Table}\\
	\wref{lem:rigid} & \lean{down\_two}, \lean{down\_three\_three}, \lean{down\_three\_six} & \lean{Elim}\\
	\wref{lem:mono} & \lean{Test.mono}, \lean{Test.of\_feasible} & \lean{Test}\\
	\wref{lem:undo} & \lean{weave}, \lean{elim\_up}, \lean{mul\_relax\_le}, \lean{up\_two}, \lean{up\_three\_three}, \lean{up\_three\_six} & \lean{Elim}\\
	Step 1 & \lean{exists\_sparse}, \lean{exists\_schedule} & \lean{Cutoff}\\
	Step 2 & \lean{Test.bounded}, \lean{Cyc.card\_le} & \lean{Test}\\
	Step 3 & \lean{insert\_long} & \lean{Step}\\
	Step 4, choice of the core & \lean{NonElim}, \lean{exists\_core} & \lean{Core}\\
	Step 5 and conclusion & \lean{step} & \lean{Step}\\
	\wref{pro:edits} & \lean{edit\_frames}, \lean{exists\_concat}, \lean{splice} & \lean{Edit}\\
	\wref{def:edit}, \wref{pro:finite} & \lean{Cell}, \lean{IsEdit}, \lean{Editable}, \lean{IsCore}, \lean{FiniteCheck} & \lean{FiniteCheck}\\
	\wref{lem:transfer} & \lean{LocalEdit}, \lean{LocalEdit.shift}, \lean{edit\_of\_editable} & \lean{Edit}, \lean{Core}\\
	proof of \wref{pro:finite} & \lean{finiteCheck}, \lean{mem\_cores} & \lean{Replay/Proof}\\
	\wref{lem:local} & \lean{edit}, \lean{edit\_sound} & \lean{Replay/Checker}, \lean{Replay/Sound}\\
	\wref{sec:finite}, checker & \lean{walk}, \lean{rowE}, \lean{rowC}, \lean{walk\_sound}, \lean{rows\_sound}, \lean{editable\_of\_rows}, \lean{noIdle\_of\_rows}, \lean{NoIdle.of\_le} & \lean{Replay/Checker}, \lean{Replay/Sound}\\
	\wref{thm:lean} & \lean{bamboo\_five\_fourths}, \lean{bamboo\_bisection} & \lean{Main}\\
\end{longtable}
}

For Poly Scheduling, the files are in the directory \lean{poly-lean/PolyDensity}.

\begin{center}
	\small
	\begin{tabular}{@{}>{\raggedright}p{4.0cm}>{\raggedright}p{7.3cm}p{3.6cm}@{}}
		\toprule
		paper & Lean & file\\
		\midrule
		\wref{lem:poly-block} for two chains, as a union bound & \lean{card\_modEq}, \lean{exists\_free} & \lean{Residues}\\
		invariant (a), (b) of \wref{sec:poly-two} & \lean{LoadInv}, \lean{LoadInv.bounds}, \lean{LoadInv.cheap\_even}, \lean{LoadInv.cheap\_odd}, \lean{LoadInv.expensive\_even}, \lean{LoadInv.expensive\_odd} & \lean{Invariant}\\
		state of the greedy algorithm & \lean{Good}, \lean{Near} & \lean{Greedy}\\
		what an end of the next edge blocks, with the rule \wref{eq:poly-rule} & \lean{Good.block} & \lean{Greedy}\\
		one step and the induction over the edges & \lean{Good.place\_even}, \lean{Good.place\_odd}, \lean{Good.step}, \lean{exists\_good} & \lean{Greedy}\\
		heavy edges form a matching & \lean{heavy\_unique} & \lean{Greedy}\\
		\wref[Sections]{sec:poly-two} and~\ref{sec:poly-heat} for real frequencies & \lean{exists\_schedule} & \lean{Main}\\
		\wref{thm:leanpoly} & \lean{density\_four\_fifteenths}, \lean{heat\_fifteen\_quarters} & \lean{Main}\\
		\bottomrule
	\end{tabular}
\end{center}

\section{Word and Split Plan}\label{app:poly-system}

\wref{tab:poly-w} contains the word, and \wref{tab:poly-plan} the factors of the nodes.

\begin{table}[htb]
	\centering\small
	\begin{tabular}{l}
		\texttt{157823941675213894761239584127361945287134629513827496138257}\\
		\texttt{416932817549632147829315641278395164273981524361798234156279}\\
		\texttt{138427651938421796351248719364251823794615239874162315987426}\\
		\texttt{134978521364297183512467913825496137284519367214852931674283}\\
		\texttt{915762413987251463198273416529738142569314782195632471893642}
	\end{tabular}
	\caption{%
		The word $w$ of length $300$, in rows of $60$ days.%
	}
	\label{tab:poly-w}
\end{table}

\begin{table}[htb]
	\centering
	\begin{tabular}{lccccccccc}
		\toprule
		letter $j$ & 1 & 2 & 3 & 4 & 5 & 6 & 7 & 8 & 9\\
		\midrule
		occurrences $c_j$ & 45 & 40 & 36 & 34 & 26 & 28 & 31 & 28 & 32\\
		$1/\mu_j=300/c_j$ & 6.7 & 7.5 & 8.3 & 8.8 & 11.5 & 10.7 & 9.7 & 10.7 & 9.4\\
		gap $G_j(1)$ & 8 & 9 & 10 & 10 & 14 & 12 & 12 & 12 & 11\\
		\midrule
		factor of the root & 2 & 2 & 3 & 2 & 2 & 3 & 2 & 2 & 3\\
		factors of its children & 2,3 & 2,5 & 2,2,2 & 2,2 & 2,2 & 2,2,2 & 2,3 & 2,2 & 3,2,2\\
		\bottomrule
	\end{tabular}
	\caption{%
		The nine letters and the split plan.
		The node $(0,4)$ of letter $8$ also has factor $3$.
		All other nodes have factor $2$.%
	}
	\label{tab:poly-plan}
\end{table}

After the splits into three and five parts, a node $(a,s)$ of letter $j$ belongs to a chain of classes with loads $\mu_j/(s2^i)$, $i\ge0$.
Two chains behave alike if the numbers $s/\mu_j$ differ by a power of two.
\wref{tab:poly-chains} lists these numbers, scaled into $[1,2)$, and the total loads of the corresponding classes.

\begin{table}[htb]
	\centering\small
	\setlength{\tabcolsep}{3.9pt}
	\begin{tabular}{lccccccccccccc}
		\toprule
		number $p$ & 1.004 & 1.103 & 1.172 & 1.210 & 1.250 & 1.318 & 1.339 & 1.442 & 1.562 & 1.667 & 1.758 & 1.815 & 1.875\\
		load & .117 & .113 & .067 & .052 & .075 & .036 & .070 & .087 & .120 & .075 & .071 & .052 & .067\\
		\bottomrule
	\end{tabular}
	\caption{%
		The $13$ chains.
		A chain with number $p$ is halved at the frequencies $\approx p\,2^i$.%
	}
	\label{tab:poly-chains}
\end{table}

\section{Programs}\label{app:checks}

This appendix lists the programs to which this paper refers.
All checks use exact arithmetic.

\paragraph{Bamboo Garden Trimming}
\begin{itemize}
	\item \texttt{bgt-lean/check/check\_finite.py} is the checking program of \wref{sec:finite}.
		It accepts the certificate: $67$ cores, $32$ of them without idle days, $13{,}066$ rules, and every walk of $131$ steps contains the left-hand side of a rule.
	\item \texttt{bgt-lean/check/verify\_bgt.cpp} searches for edits without the certificate.
		It was written by ChatGPT Astra together with the certificate.
		It treats one more core, $(3,6,6,6)$, which our eliminations exclude.
	\item \texttt{verifiers/bgt/claims.py} recomputes the statements of \wref[Sections]{sec:rel-bgt}, \ref{sec:prelim}, and~\ref{sec:limit} that rest on a computer search: that $(3,5,8,8,12)$ is feasible but has no cyclic schedule with an idle day, that $\capa(3,4)=\frac38$, and, for the grids of widths up to $32$ in the proof of \wref{thm:limit2}, that the capacity equals the density of the two long jobs, that $A'$ is feasible and that the relaxation of $A$ is infeasible for ratios just below $\frac54$ and $\frac43$, respectively.
	\item \texttt{verifiers/bgt/online.py} evaluates the schedule of \wref{sec:online} for an example with $1{,}647$ bamboos, also on days around $10^{40}$.
\end{itemize}

\paragraph{Poly Scheduling}
These programs are in the directory \texttt{verifiers/poly}.
\texttt{two\_chain.py} implements the greedy algorithm with two chains, for the decision version and for the optimization version, with a direct check of the schedule.
\texttt{two\_rhythm.py} implements the Two-Rhythm rule of \wref{sec:poly-daily} and checks every wait from day~$0$ on.
\texttt{verify.py} with \texttt{system.json} is the computation of \wref{sec:poly-computation}, and \texttt{independent\_density.py} is a second implementation, written from the text of \wref{sec:poly-word} alone.
\texttt{greedy.py} implements the greedy algorithm with nine letters, also with a direct check of the schedule.
These programs list all classes in $\cC_f$, so their running time grows with the frequencies.
\texttt{schedule.py} instead walks down the forest of classes as described in \wref{sec:poly-time}.
It handles frequencies of any size, for both systems and for the optimization version, and it also writes explicit schedules as in \wref{cor:poly-explicit}.
\texttt{tightness.py} builds the trees of \wref{pro:poly-limit} and runs the greedy algorithm on them.